%% file: main.tex
\documentclass[a4paper,11pt]{article}
\usepackage{silence}
\usepackage{jheppub}
\usepackage{dsfont}

\usepackage{float}
\usepackage{relsize}
\usepackage{fontenc}
\usepackage{amsmath,amsfonts,amssymb,bm}
\usepackage{tabularx}
\usepackage{tabularray}
\usepackage{array}
\usepackage{makecell}
\usepackage{fontawesome}
\usepackage{cellspace} 
\usepackage{nicematrix}
\usepackage{placeins}
\usepackage{adjustbox}
\usepackage{tikz}
\usepackage{slashed}
\usepackage{pgfplots}
\usepackage{mathtools}
\usepackage{siunitx}
\usepackage{physics}
\usepackage[compat=1.1.0]{tikz-feynman}
\usepackage[T1]{fontenc}
\usepackage{multirow}
\usepackage{bbm}
\usepackage{listings}
\usepackage{enumitem} 
\usepackage{diagbox}
\usepackage[ruled,vlined]{algorithm2e}
\usetikzlibrary{shapes.geometric} 
\usepackage{booktabs}
\usepackage{cleveref}
  \tikzfeynmanset{
  double line/.style={
    draw,
    double distance=0.7pt, 
    line width=0.4pt
  }
}

\def\({\left(} 
\def\){\right)}

\newcommand{\Lag}{\mathcal{L}}

\newcommand{\Amp}{\mathcal{M}}

\tikzset{
  dim6/.style={square dot, fill=d6red, draw=d6red, minimum size=2mm, inner sep=0pt},
  dim8square/.style={ dot, fill=d8blue, draw=d8blue, minimum size=2mm, inner sep=0pt}
}

\tikzset{graviton/.style={decorate, decoration={snake, amplitude=.6mm, segment length=1.5mm, pre length=.3mm, post length=.3mm}, double}}

\usepackage{xcolor}
\usepackage{color}
\usepackage{colortbl}
\xdefinecolor{redviolet}{RGB}{228,38,207}
\xdefinecolor{brickred}{RGB}{220,60,66}
\xdefinecolor{bluscuro}{RGB}{51,51,179}
\xdefinecolor{d6red}{RGB}{254, 92, 48}
\xdefinecolor{d8blue}{RGB}{72, 84, 251}

\usepackage{hyperref}

\title{\boldmath Electroweak corrections in the SMEFT to $e^+e^-\to\gamma \gamma$ at future colliders}

\author[a]{Pier Paolo Giardino,}
\author[b,c]{Fulvio Piccinini,}
\author[d,e,b]{and Francesco P. Ucci}
\affiliation[a]{Departamento de Física Teórica, Instituto de Física Teórica UAM/CSIC,
Universidad Autónoma de Madrid, Cantoblanco, 28049, Madrid, Spain}
\affiliation[b]{INFN, Sezione di Pavia, Via A. Bassi 6, 27100 Pavia, Italy}
\affiliation[c]{INFN, Galileo Galilei Institute for Theoretical Physics, Largo E. Fermi 2, 50125 Firenze, Italy}
\affiliation[d]{Theoretische Physik 1, Center for Particle Physics Siegen,
and Cluster of Excellence “Color meets Flavor”,
Universität Siegen, 57068 Siegen, Germany}
\affiliation[e]{Dipartimento di Fisica ``Alessandro Volta'', Universit\`a di Pavia, Via A. Bassi 6, 27100 Pavia, Italy}

\emailAdd{pier.giardino@uam.es}
\emailAdd{fulvio.piccinini@pv.infn.it}
\emailAdd{francesco.ucci@uni-siegen.de}

\abstract{We study New Physics effects in diphoton production in future colliders scenarios within the Standard Model Effective Field Theory. We simulate the process at next-to-leading order (NLO) in the electroweak coupling, including the effect of all dimension-six operators and the effect of contact dimension-eight interactions in QED. The calculation has been implemented in the Monte Carlo event generator \textsc{BabaYaga@NLO}. Phenomenological results are presented for the FCC-ee scenario at $\sqrt{s}=91,160,240,365~\rm{GeV}$, as well as a linear high-energy collider scenario at $\sqrt{s}=500,1000 ~\rm{GeV}$ featuring polarised beams. The sensitivity of $e^+e^-\to\gamma\gamma$ to New Physics interactions is shown, focusing on high-precision luminosity measurements at FCC-ee. For higher energies we constrain Wilson Coefficients by relying on beam polarisation.
}


\begin{document} 
\preprint{SI-HEP-2026-27 \hfill
IFT-UAM/CSIC-26-189}
\maketitle

\flushbottom
\section{Introduction}
\input{sections/introduction}
\section{SMEFT framework and power counting}\label{SEC:SMEFT}
\input{sections/smeft_framework}

\section{NLO calculation in the SMEFT}\label{SEC:NLO_calculation}
\input{sections/NLO_calculation}

\section{Renormalisation of the SMEFT}\label{SEC:renormalisation}
\input{sections/renormalisation}

\section{Numerical results}\label{SEC:numerical}
\input{sections/numerical}
\section{Conclusions}\label{SEC:conclusions}
\input{sections/conclusions}
\section*{Acknowledgments}
We acknowledge Guido Montagna, Mauro Chiesa and Mauro Moretti for useful discussions and interest in our work. We thank Stefan Dittmaier for insightful discussions on the renormalisation of the electric charge in the on-shell scheme. We thank Michał Ryczkowski for checks with \textsc{SmefTFR}. 
P.P.G. is supported by the Ramón y Cajal grant~RYC2022-038517-I funded by MCIN/AEI/10.13039/501100011033 and by ESF+, by the grant PID2025-172338NB-I00 funded by MICIU/AEI/
10.13039/501100011033 and by ERDF/EU,  and by the R\&D\&I Project CEX2025-001574-S, funded by MICIU/AEI/10.13039/501100011033 within the Particle Physics in the Standard Model and Beyond research line. F.P.U is supported by the Deutsche Forschungsgemeinschaft (DFG, German Research Foundation) under the Project 396021762 and under Germany’s Excellence Strategy – EXC number 3107 – Project 533766364. F.P.U. acknowledges the European Union for partial support through the Erasmus+ Traineeship program, hosted by the Instituto de Fisica Teorica UAM-CSIC which is acknowledge for its hospitality. F.P.U. is also grateful to the Galileo Galilei Institute for Theoretical Physics for hospitality. 
\appendix
\section{Dimension-eight Feynman rules}\label{APP:FeynmanRules}
\input{sections/appendixFeynman}
\section{Treatment of $\gamma_5$ in $D$ dimensions}\label{APP:Kreimer}
\input{sections/appendix_Kreimer}
\section{More numerical results}\label{APP:Numbers}
\input{sections/appendixNumbers}
\bibliographystyle{JHEP}
\bibliography{eeggNLO}

\end{document}

%% file: sections/introduction.tex
The physics program of future $e^+e^-$ colliders will aim to improve our knowledge of the Standard Model (SM) via precision measurements~\cite{deBlas:2025gyz,3158926}. In particular, the accuracy of the electroweak (EW) precision observables determination will be improved by one to three orders of magnitude~\cite{Altmann:2025feg}, representing stringent tests of physics beyond the SM (BSM), allowing to indirectly probe New Physics (NP) scales up to $10~\rm{TeV}$. Improvements will also concern the measurements of the mass and width of the $W$ boson as well as the direct measurement of the $ZH$ coupling and the exploration of the $t\bar{t}$ threshold.

In this context, the $e^+e^-\to\gamma\gamma$ process plays a central role in several aspects. Being a pure QED process at leading order (LO), it represents a golden channel for performing precise quantum electrodynamics (QED) tests~\cite{Maestre:2022cvs} as well as clean tests of positivity bounds of BSM interactions~\cite{Gu:2020ldn}. Most importantly, diphoton production has been proposed as a standard candle process to measure the machine luminosity~\cite{CarloniCalame:2019dom}~\footnote{Diphoton production plays a relevant role also in the luminosity monitor at low-energy flavour factories~\cite{WorkingGrouponRadiativeCorrections:2010bjp}.}, representing a valid alternative to small-angle Bhabha scattering (SABS) used at  LEP~\cite{ALEPH:2005ab,Montagna:1998sp}\footnote{The small-angle Bhabha scattering experimental precision can be limited by the control of the alignment of the luminosity calorimeter at the $\mu \rm m$ level, in order to reach the desired relative precision of the order of $10^{-5}$ on the SABS cross section at the $Z$-peak~\cite{FCC:2025lpp}.}. In fact, the luminosity measurement will be a relevant source of systematic uncertainty for the absolute cross sections and for  several electroweak precision observables, such as the number of light neutrino species $N_\nu$, the hadronic cross section at the $Z$-peak $\sigma_{\rm had}^0$, the $Z$ boson width $\Gamma_Z$, the mass and width of the $W$ boson, the $HZZ$ coupling and the width of the Higgs boson $\Gamma_H$. Therefore, it is crucial that the $e^+e^-\to\gamma\gamma$ process is under control with very high theoretical accuracy, in order to meet the precision goals of future colliders.

The radiative corrections to $e^+e^-\to\gamma\gamma$ are known at next-to-leading order (NLO) in QED~\cite{Berends:1973tm,Eidelman:1978rw,Berends:1980px} and in the electroweak theory~\cite{Capdequi-Peyranere:1978gkj,Bohm:1986dn,Fujimoto:1986xb} since long time, and their size for the $e^+e^-$ stage of the Future Circular Collider (FCC-ee) luminosity measurements setup has been studied in~\cite{CarloniCalame:2019dom}, showing moderate effects on the scale of the per-mille level with appropriate cuts. In order to obtain sub-per-mille precision on the SM side, the knowledge of radiative corrections should be improved by at least one order of magnitude, being the current precision at the level of $0.1\%$~\cite{Carloni:2019ejp}. A step towards higher precisions would be including the effect of next-to-next-to-leading order (NNLO) virtual and real corrections (including leptonic pairs), bringing the precision to $10^{-4}$, and then ultimately match NNLO corrections with the resummation of multiple photon emissions towards higher theoretical accuracy. A first step towards this goal, although for lower energies, has been achieved in~\cite{Engel:2025fmp} with the calculation of NNLO QED corrections and their implementation in the MC code McMule~\cite{Banerjee:2020rww,Ulrich:2020frs}.  

In recent years, the Standard Model Effective Field Theory (SMEFT), has become a standard tool to parameterise New Physics (NP) effects in collider phenomenology. In the context of future $e^+e^-$ machines, it is compelling to calculate radiative corrections to precision observables in the SMEFT, in order to capture deviations from the SM in a model-agnostic way. Several studies at NLO SMEFT have appeared in the literature, highlighting the importance of such effects in precision measurements. Electroweak Precision observables (EWPO), that will be crucial to interpret data of the $Z-$pole and $WW$-threshold runs of FCC-ee, are known in the SMEFT at NLO~\cite{Dawson:2019clf,Biekotter:2025nln}, including flavour effects~\cite{Dawson:2022bxd,Bellafronte:2023amz} and dimension-eight operators~\cite{Corbett:2021eux}.
At $\sqrt{s}=240$~GeV, the $e^+e^-\to ZH$ process is the main production channel of Higgs boson and has been as well computed in the SMEFT at NLO accuracy in the EW couplings~\cite{Asteriadis:2024xts,Asteriadis:2024xuk}. Furthermore, all the decay channels of the Higgs boson are known at NLO in the SMEFT~\cite{Dawson:2018liq,Cullen:2019nnr,Cullen:2020zof,Bellafronte:2025jbk,Bellafronte:2026mhp}. However, at present, all the efforts on the EFT side for signal processes are not accompanied by studies involving background processes as well as processes used for luminosity determination. This could potentially lead to absorbing the effect of NP in the luminosity measurements, spoiling the precision of all absolute cross sections measurements. Therefore, in order to reach the expected $10^{-4}-10^{-5}$ theoretical precision on SABS and diphoton production, it is necessary not only to compute higher order SM corrections, but also to include radiative corrections to diagrams containing effective operators. By doing so, NP interactions can be safely constrained by future collider data only if the uncertainty due to the same interactions in luminosity measurements is well below the experimental precision.  A first step in the direction of assessing the NP contribution in luminosity measurements was done in~\cite{Chiesa:2025snt}, where it has been found that the LO contribution of dimension-six operators is non-negligible for small-angle Bhabha scattering.
  
  In this paper, we focus on heavy NP contribution to diphoton production, parameterising it via an EFT approach. The constraining power of $e^+e^-\to\gamma\gamma$ for SMEFT interactions has been studied in~\cite{Maestre:2022cvs}, including the relevant dimension-eight operators at LO, finding relative deviations of the order of some $10^{-5}$ at the $Z$-peak. However, the analysis is not conclusive as the insertion of dimension-six operators at NLO can give effects of the same size. 
  Therefore, we calculate $e^+e^- \to \gamma\gamma$ at NLO in the electroweak couplings, including all dimension-six operators. The effect of dimension-eight operators is considered at NLO in QED, as the pure weak effects are suppressed.
  The calculation has been implemented in an updated version of the \textsc{BabaYaga@NLO}~\cite{CarloniCalame:2000pz,CarloniCalame:2001ny,Balossini:2006wc,Balossini:2008xr,Budassi:2024whw,Budassi:2026lmr,CarloniCalame:2026vfc,CarloniCalame:2026gdm} generator. We study such effects in the context of luminosity measurements at FCC-ee, considering all the relevant center-of-mass (c.m.) energies $\sqrt{s}=91,160,240,365$, namely the $Z$ pole, $WW$ threshold, the maximum of the $e^+e^-\to ZH$ cross section and the $t\bar t$ threshold. A higher-energy scenario is also considered, for c.m. energies of $500~\rm{GeV}$ and $1~\rm{TeV}$, for a linear collider facility (LCF), which is expected to feature beam polarization.
  
Throughout this work, calculations are carried out with the usual \textsc{FeynRules}~\cite{Degrande:2011ua,Alloul:2013jea,Alloul:2013bka} $\to$ \textsc{FeynArts}~\cite{Hahn:2000kx,Hahn:2010zi}$\to$\textsc{FeynCalc}~\cite{Mertig:1990an,Shtabovenko:2016sxi,Shtabovenko:2020gxv,Shtabovenko:2023idz} chain. We employ the Feynman rules of~\cite{Dedes:2017zog} in a modified implementation of the \textsc{SmeftFR}~\cite{Dedes:2023zws} package, where we added dim-8 operators~\footnote{We thank the authors for cross-checking the correctness of our implementation of $\psi^2X^2D$ dim-8 operators. In our version, we also corrected an error regarding the value of the vacuum expectation value present in \texttt{v3.02}.}. The amplitudes generated with \textsc{Mathematica} are then converted into \textsc{Fortran77} language by means of an automatic internal code and implemented in \textsc{BabaYaga@NLO}. Loop functions are evaluated numerically using \textsc{Collier}~\cite{Denner:2016kdg} in the Monte Carlo generator and amplitudes are checked against the Mathematica implementation with \textsc{LoopTools}~\cite{Hahn:1998yk,Hahn:1999mt,Hahn:2000jm}. Analytic manipulations of loop functions are performed by using \textsc{PackageX}~\cite{Patel:2015tea,Patel:2016fam}.  

  The work is organized as follows. In Section~\ref{SEC:SMEFT} we introduce the SMEFT and detail our notation. In Section~\ref{SEC:NLO_calculation} we describe the calculation of NLO corrections, detailing the origin of various EFT contributions. In Section~\ref{SEC:renormalisation} the renormalisation of the SMEFT is discussed, with particular attention to the electric charge renormalisation and the $\overline{\rm{MS}}$ renormalisation of WCs. Numerical results are presented in Section~\ref{SEC:numerical}, in the case of luminosity measurements at FCC-ee and on the sensitivity of digamma production to SMEFT operators at higher energies. Appendix~\ref{APP:FeynmanRules} lists the dimension-eight Feynman rules used in this work. Appendix~\ref{APP:Kreimer} details the scheme used for $\gamma_5$ in $D$-dimensional calculations.
Appendix~\ref{APP:Numbers} contains additional plots for 2D fits of Wilson coefficients.

%% file: sections/smeft_framework.tex
 The most comprehensive way to consistently cover the parameter space of ultraviolet (UV) completions of the SM is provided by the effective field theory approach~\cite{Brivio:2017vri}, based on the assumption that NP should manifest at an energy scale $\Lambda$ much higher than the electroweak scale $v$, at which the SM is a successful description of Nature. The SMEFT in fact preserves the fields and symmetries of the SM but allows every operator constructed from such building blocks to be added to the Lagrangian, being suppressed by inverse powers of the NP scale. We can write the SMEFT Lagrangian as the sum of the SM one and the $d$-dimensional EFT Lagrangian, given by the tower of effective operators $Q_i^{(d)}$
\begin{equation}
    \mathcal{L}_{\rm SMEFT}=\Lag_{\rm SM}^{(4)} + \sum_{d=6}^\infty \Lag^{(d)}_{\rm EFT}= \Lag_{\rm SM}^{(4)} + \sum_{d=6}^\infty\sum_{i}\frac{\bar{C}_i^{(d)}Q_i^{(d)}}{\Lambda^{d-4}}\, ,
    \label{EQ:SMEFT_LAG}
\end{equation}
\input{sections/FIG_generic_vertex}
\subsection{Operators and power counting}
 We choose to truncate the operator expansion of Eq.~\eqref{EQ:SMEFT_LAG} at $\order{\Lambda^{-4}}$,  working in the Warsaw basis~\cite{Grzadkowski:2010es} for dimension-six operators, while dim-8 operators are taken in the basis of~\cite{Murphy:2020rsh}. 
Therefore, the cross section results in a double expansion in the dimensionality of the operators $d$ and the loop order $n$
 \begin{equation}
     \sigma_{\rm SMEFT}^{\rm NLO}=\sum_{n\leq 1}\Bigl\{\sigma_{\rm SM}^{(4,n)}+\sum_{d}\sigma_{{\rm EFT}}^{(d,n)}\Bigr\}\,.
 \end{equation}
where the EFT cross section contains amplitudes whose sum of the dimensions of effective operators inserted and loop orders does not exceed $(d,n)$. In the process $e^+e^-\to\gamma\gamma$ effective operators can enter at tree-level shifting the $e\bar e \gamma$ vertex or introducing new contact interactions, while operators modifying EW interactions can enter at one-loop level. However, due to gauge invariance, in the chiral limit $m_e\to0$ the electron-photon vertex does not receive any effective contribution, therefore excluding all operator classes with a single tensor $X$. A generic operator of the $I$-th class behaves as
\begin{equation}
Q_I \simeq \left(\frac{\sqrt s}{\Lambda}\right)^{d-4}\left(\frac{v}{\sqrt{s}}\right)^{n_v}\left(\frac{m_e}{\sqrt{s}}\right)^{n_\chi}\,,
\end{equation}
where $n_v$ is the number of vacuum expectation values (vev) that acquires in order to contribute to the diphoton amplitude and $n_\chi$ is the number of chiral flips. The first non-chirally-suppressed LO contribution is given by the $d=8$ contact operators of the class $\psi^2 X^2 D$, that grow with the c.m. energy as $s^2/\Lambda^4$. At NLO, dimension-six operators can enter as a single insertion: operators of the classes $\phi^4 D^2, \psi^2 \phi^2 D, X^2\phi^2$ are independent of the energy, behaving as $v^2/\Lambda^2$ in order to eliminate the two dynamical Higgs fields, while $X^3$ operators grow effectively as $s/\Lambda^2$. The double dim-6 insertion is formally of the same order of the $(8,1)$ set. However the one-loop corrections to $d=8$ single insertions are dominant, as they include photonic corrections enhanced by the large logarithm $L=\log s/m_e^2$. We can therefore write the absolute value of the EFT deviation relative to the SM tree-level cross section $\left|\sigma_{\rm EFT}^{(d,n)}/\sigma_{\rm SM}^{(4,0)}\right|\equiv \delta^{(d,n)}$ as 
\begin{equation}
    \begin{alignedat}{2}
    \delta_{\rm EFT}^{(6,0)} &\sim 0 &\qquad 
    \delta_{\rm EFT}^{(6,1)} &\sim \frac{\sqrt{\alpha}}{16\pi^2}\frac{v^2}{\Lambda^2} \bar{C}_I^{(6)} \log\frac{s}{M_V^2} \\[1.5ex]
    \delta_{\rm EFT}^{(8,0)} &\sim \frac{s^2}{4\pi\alpha\Lambda^4}\bar C_I^{(8)} &\qquad  
    \delta_{\rm EFT}^{(8,1)} &\sim \begin{aligned}[t] 
        \frac{s}{16\pi^2\Lambda^4 } \bigg( & \bar C_I^{(6)}\bar C_J^{(6)}v^2\log \frac{s}{M_V^2} \\
        & + \bar C_K^{(8)}s\log\frac{s}{m_e^2} +\bar  C_K^{(8)}v^2\log\frac{s}{M_V^2} \bigg) \,.
    \end{aligned}
\end{alignedat}
\label{EQ:delta_EFT}
\end{equation}
For a given precision target, dependent on a set of kinematic cuts that we can indicate $M_{\rm cut}$~\cite{Contino:2016jqw}, we require the relative EFT deviation to be above such threshold
\begin{equation}
  \delta_{\rm EFT}^{(d,n)} \geq \delta^{\rm exp}(M_{\rm cut})
\,.
\end{equation}
The most demanding precision requirements on the diphoton production will come from luminosity measurements at future colliders, for which the relevant cuts are given by the c.m. energy and the acceptance $M_{\rm cut}= (\sqrt{s},|\cos\theta|)$. At the $Z$ peak, we have $\delta^{\rm FCC}(91~\rm{GeV},0.95)\simeq 10^{-5}$ while at higher energies $\delta^{\rm FCC}\sim\order{10^{-4}-10^{-3}}$. Plugging in the numbers for Eq.~\eqref{EQ:delta_EFT}, the contributions of double dim-6 insertions and pure weak dim-8 corrections are below the FCC precision goals. Therefore, in this work we calculate the full NLO EW corrections at dimension six in the SMEFT, while we focus on the contact dimension-eight operators and compute their contribution at NLO in the electromagnetic coupling. The truncation error of these assumptions lies safely below the foreseen precision. As a final remark, we stress that this discussion does not include the higher orders in the SM, for which the resummation of photon radiation is essential to match the $10^{-5}$ goal~\cite{CarloniCalame:2019dom}. 

\subsection{Electroweak sector}\label{SEC:EW}
Physical fields and interactions are obtained from the Lagrangian of Eq.~\eqref{EQ:SMEFT_LAG} after the Spontaneous Symmetry Breaking (SSB) triggered by a SM-like Higgs mechanism. This results in modified relations between input and Lagrangian parameters and therefore to effective EW couplings. As we are interested in calculating electroweak corrections, we can deduce the modified relations from the EW Lagrangian at dimension six
\begin{equation}
    \begin{aligned}
\Lag_{\rm EW}=&-\frac{1}{4}W_{\mu\nu}^I W^{\mu\nu}_I -\frac{1}{4}B_{\mu\nu}B^{\mu\nu} +(D_\mu\phi)^\dagger D_\mu\phi\\
        & +\left(\phi^\dagger\phi\right)\left[C_{\phi W}W_{\mu\nu}^I W^{\mu\nu}_I +C_{\phi B} B_{\mu\nu}B^{\mu\nu}\right]+C_{\phi WB}\left(\phi^\dagger\tau^I\phi\right)W^{\mu\nu}_IB_{\mu\nu}\\
        &+C_{\phi D}\left(\phi^\dagger D_\mu\phi\right)^* \left(\phi^\dagger D^\mu \phi\right)\,,
    \end{aligned}
\end{equation}
where $\tau^I$ are the Pauli Matrices. The Higgs doublet can be written in terms of the physical Higgs $h$ and Goldstone fields $G^0,G^\pm$ as 
\begin{equation}
    \begin{pmatrix}
        \phi^+\\
        \phi^0
    \end{pmatrix}=\begin{pmatrix}
        G^+\\
        \frac{1}{\sqrt{2}}\left(v+ Z_h^{-1} h +iZ_{G^0}^{-1} G^0\right)
    \end{pmatrix}\, ,
\end{equation}
containing the normalisation factors $Z_X$, whose expression can be found in~\cite{Dedes:2023zws}, along with the expression of the shifted vev $v$. In order to have canonically normalised fields and covariant derivative after SSB, the gauge fields should be rescaled by a normalisation factor $Z_{g(')}=(1-C_{\phi W(\phi B)}v^2)$, effectively eliminating the dependence of gauge masses and couplings on $C_{\phi W}$ and $C_{\phi B}$. In the mass basis, the rotation between the isospin and hypercharge fields into the neutral gauge bosons is given by
\begin{equation}
    \begin{pmatrix}
        {\bar W}_\mu^3\\
        \bar B_{\mu}
    \end{pmatrix}=
    R\begin{pmatrix}
        Z_\mu\\
        A_\mu 
    \end{pmatrix}
    \qquad R =
\begin{pmatrix}
    1 & -\frac{\epsilon}{2} \\
    -\frac{\epsilon}{2} & 1
\end{pmatrix}\begin{pmatrix}
\bar{c}_W &\bar{s}_W \\
-\bar{s}_W &\bar{c}_W \\
\end{pmatrix}\,,
\label{EQ:ZArotation}
\end{equation}
with $\epsilon =C_{\phi W B}\, v^2$ and $\bar s_W,\bar c_W$ being the sine and cosine of the weak mixing angle, where the barred notation will indicate the
SMEFT-modified quantities from now on, given by~\cite{Alonso_2014}
\begin{equation}
        \bar s_W = \frac{\bar g'}{\sqrt{\bar g^2+\bar {g}^{\prime 2}}}\left(1+\frac{v^2}{2}\frac{\bar g}{\bar g^{\prime}}\frac{\bar g^2-\bar {g}^{\prime 2}}{\bar g^2+\bar {g}^{\prime 2}}C_{\phi WB}\right)\, , \qquad \bar c_W = \sqrt{1-\bar s_W^2}\,.
\end{equation} The gauge couplings should be rescaled accordingly by a factor $Z^{-1}_{g(')}$, as to have a canonical covariant derivative that we can write as
\begin{equation}
    \bar{D}_{\rm EW}^\mu= \partial^\mu  + i \frac{\bar g }{\sqrt{2}}\left(T^+W^{+\mu} +T^- W^{-\mu}\right) + i \bar{g}_Z (T^3-\bar{s}_W^2\, Q_f) Z_\mu + i \bar{e}\, Q_f A_\mu\,.
    \label{EQ:CovDevEW}
\end{equation}
In order to relate the Lagrangian parameters $  \bar g , \bar g', \bar v $ with physical quantities, we choose as inputs the electromagnetic coupling and the weak boson masses
\begin{equation}
    \{\alpha(0), M_Z, M_W\}\,.
\end{equation}
This choice is motivated by $e^+e^-\to\gamma\gamma$ being a pure QED process at LO, therefore minimising the size of radiative corrections, as well as not to introduce shifts in the electromagnetic charge at $\order{\Lambda^{-2}}$.
The barred couplings that enter the covariant derivative are therefore given in terms of the EW inputs by the relations
\begin{equation}
\begin{aligned}
\bar e &=\frac{\bar g \bar g ^\prime}{\sqrt{\bar g^2+\bar {g}^{\prime 2}}}\left(1-\epsilon 
     \displaystyle\frac{\bar g \bar g^\prime}{\bar g^2 + \bar g^{\prime 2}}\right)\coloneq \sqrt{4\pi \alpha(0)}\,,\\
      \bar g_Z &= \sqrt{\bar g^2+\bar {g}^{\prime 2}}\left(1+\epsilon 
     \displaystyle\frac{\bar g \bar g^\prime}{\bar g^2 + \bar g^{\prime 2}}\right)\,,\\
M_W&=\frac{1}{2}\bar g\, v\,,\\
     M_Z&=\frac{1}{2}\bar g_Z\, Z_{G^0} \, v\,,
\end{aligned}
\end{equation}
where the couplings can be written as the sum of a SM-like relation plus the pure EFT terms $\bar g=\bar g_{\rm SM} + \bar g_{\rm EFT}$, whose expressions in the $\alpha$-scheme, up to dimension eight, can be found in~\cite{Dedes:2023zws}. The normalisation factor of the neutral Goldstone is given by
\begin{equation}
    Z_{G^0}= 1+\frac{1}{4}C_{\phi D}v^2\,.
\end{equation}
Therefore, shifts of the gauge couplings and masses depend only on the coefficients $C_{\phi WB}$ and $C_{\phi D}$, which are expected to give the most sizeable contributions to the NLO weak corrections at dimension six.

%% file: sections/FIG_generic_vertex.tex
\begin{figure}[h]
\centering
$\begin{array}{ccccccc}
\vcenter{\hbox{
  \begin{tikzpicture}
   \useasboundingbox (-1, -2) rectangle (1, 0);\begin{feynman}[baseline==1,small]
   \vertex (e1) at (1.5, 0) ;
   \vertex (e2) at (1.5,-2);
   \vertex (v1) at (-1,-1);
   \vertex (g1) at (-1.5, 0);
   \vertex (g2) at (-1.5,-2);
   \vertex(l1) at (0.75,-0.25);
   \vertex(l2) at (0.75,-1.75);
   \vertex(l3) at (0,-1);
   \diagram* {
     (l1) -- (l3) -- (l2),
     (v1)-- (l3),
   };
 \end{feynman}
 \end{tikzpicture}
}} 
& = & 
\vcenter{\hbox{
  \begin{tikzpicture}
   \useasboundingbox (-1, -2) rectangle (1, 0);\begin{feynman}[baseline==1,small]
   \vertex (e1) at (1.5, 0) ;
   \vertex (e2) at (1.5,-2);
   \vertex (v1) at (-1,-1);
   \vertex (g1) at (-1.5, 0);
   \vertex (g2) at (-1.5,-2);
   \vertex(l1) at (0.75,-0.25);
   \vertex(l2) at (0.75,-1.75);
   \vertex[dot] (l3) at (0,-1) {};
   \diagram* {
     (l1) -- (l3) -- (l2),
     (v1)-- (l3),
   };
 \end{feynman}
 \end{tikzpicture}
}} 
& + & 
\vcenter{\hbox{
  \begin{tikzpicture}
   \useasboundingbox (-1, -2) rectangle (1, 0);\begin{feynman}[baseline==1,small]
   \vertex (e1) at (1.5, 0) ;
   \vertex (e2) at (1.5,-2);
   \vertex (v1) at (-1,-1);
   \vertex (g1) at (-1.5, 0);
   \vertex (g2) at (-1.5,-2);
   \vertex(l1) at (0.75,-0.25);
   \vertex(l2) at (0.75,-1.75);
   \vertex[dim6] (l3) at (0,-1) {};
   \diagram* {
     (l1) -- (l3) -- (l2),
     (v1)-- (l3),
   };
 \end{feynman}
 \end{tikzpicture}
}} 
& + & 
\vcenter{\hbox{
  \begin{tikzpicture}
   \useasboundingbox (-1, -2) rectangle (1, 0);\begin{feynman}[baseline==1,small]
   \vertex (e1) at (1.5, 0) ;
   \vertex (e2) at (1.5,-2);
   \vertex (v1) at (-1,-1);
   \vertex (g1) at (-1.5, 0);
   \vertex (g2) at (-1.5,-2);
   \vertex(l1) at (0.75,-0.25);
   \vertex(l2) at (0.75,-1.75);
   \vertex[dim8square] (l3) at (0,-1) {};
   \diagram* {
     (l1) -- (l3) --(l2),
     (v1)-- (l3),
   };
 \end{feynman}
 \end{tikzpicture}
}} 
\\[15pt]
V_{\rm SMEFT} & & V^{(4)}_{\rm SM} & & V^{(6)}_{\rm{EFT}} & & V^{(8)}_{\rm EFT}
\end{array}$
\caption{Generic SMEFT vertex $V_{\rm SMEFT}$ given by the sum of vertices with a black full dot, denoting a SM interaction, an orange square marks $d=6$ EFT interactions and a blue full dot indicates a $d=8$ operator.}
\label{FIG:GENERIC_VERTEX}
\end{figure}
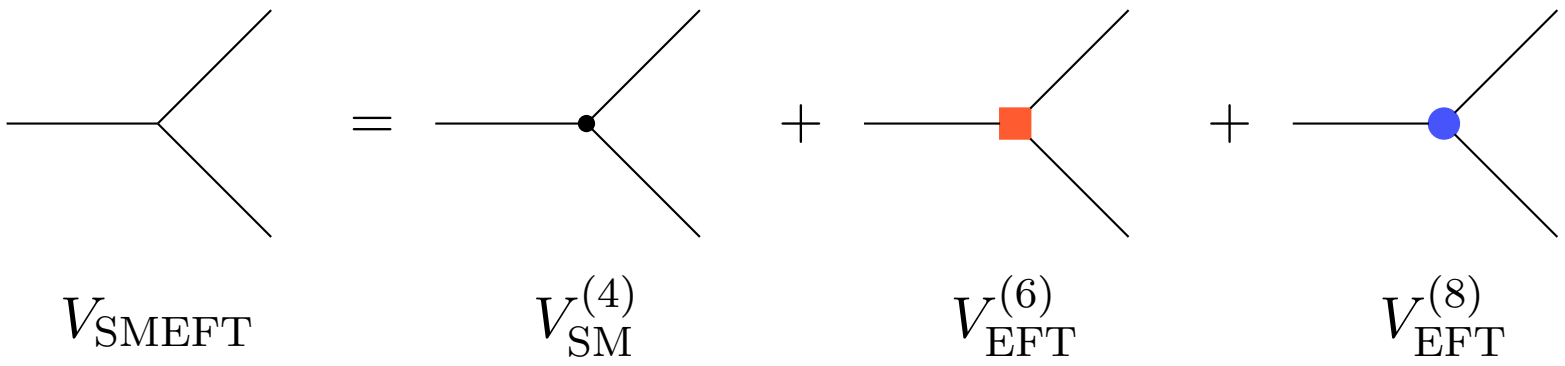
Operators can be classified at a given dimension $d$ by requiring that sum of the mass dimensions $d_i$ of fields and derivatives entering each $Q_i^{(d)}$ satisfies $\sum_i d_i = d$. Since the building blocks are the same of the SM, we can have Higgs fields $\phi$ with $d_\phi=1$, fermionic fields $\psi_f$ with $d_\psi=3/2$, covariant derivatives $D$ that have mass dimension $d_D=1$ and field strength tensors $X_{\mu\nu} = \partial_\mu X_\nu -\partial_\nu X_\mu$ having $d_X=2$, with $X=W,B,G$ standing for a generic gauge field.

%% file: sections/NLO_calculation.tex
In this Section we detail the calculation of $e^+e^-\to\gamma\gamma$ at NLO in the electroweak coupling within the SMEFT. We organise the calculation in the $(d,n)$ expansion by discussing separately the tree-level ($n=0$) and one-loop ($n=1$) amplitudes. Within each order, we detail separately the SM and $d$-dimensional contributions. In order to fix the notation, we define 
\begin{equation}
X^{(d)}=\sum_n X^{(d,n)}\,, \qquad X^{(n)}=\sum_d X^{(d,n)}\,,
\end{equation}
where $X^{(d,n)}$ is a generic quantity, $i.e.$ a matrix element, cross section or relative correction, at the dimension $d$ and loop order $n$. Similarly, the superscripts LO and NLO will refer to $(d,0)$ and $(d,0+1)$ respectively. In our calculation setup, we can write the full NLO cross section in the SMEFT as
\begin{equation}
    \sigma_{\rm SMEFT}^{\rm NLO} = \sigma^{(4,0)}+\sigma^{(8,0)}+\sigma^{(4,1)}_{\rm QED}+ \sigma^{(4,1)}_{\rm weak}+ \sigma^{(6,1)}_{\rm weak} +\sigma^{(8,1)}_{\rm QED}\,,
\end{equation}
where $\sigma^{(d,n)}_J$ is the $d-$dimensional contribution at $n$-th loop order in the $J$ coupling. We define the integrated and differential ratios, w.r.t. the SM leading order, as
\begin{equation}
    \Delta^{(d,n)}_J=\frac{\sigma^{(d,n)}_J}{\sigma^{(4,0)}}\, , \qquad \qquad \delta^{(d,n)}_J=\frac{\mathrm{d}\sigma^{(d,n)}_J}{\mathrm{d}\sigma^{(4,0)}}\,.
\end{equation}
\subsection{Leading order}
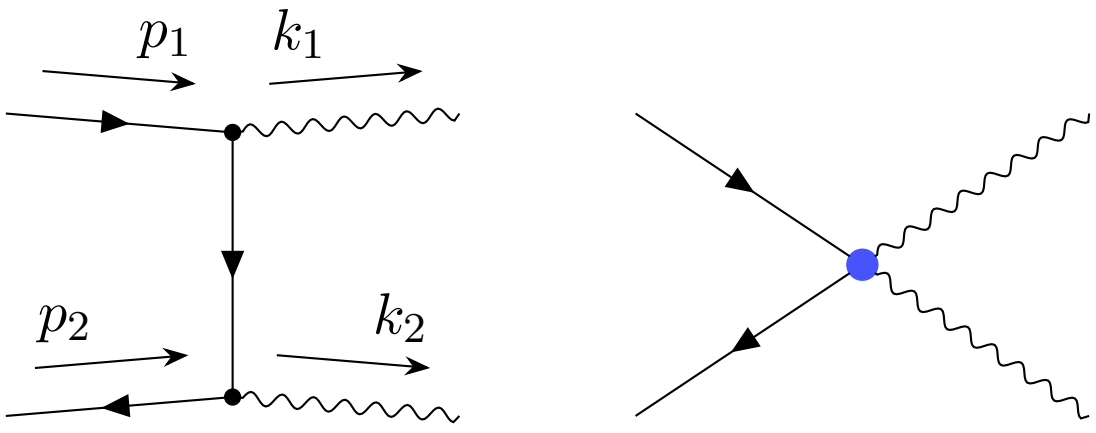
\begin{figure}[h]
    \centering
  \begin{equation*}
  \begin{gathered}
      \begin{tikzpicture}
\useasboundingbox (-1.7, -2) rectangle (1.7, 0.5);
\begin{feynman}[baseline=-1,small]
  \vertex (e1) at (-1.5, 0) ;
  \vertex (e2) at (-1.5,-2);
  \vertex[dot] (v1) at (0,-0.125) {};
    \vertex[dot] (v2) at (0,-1.875) {};
  \vertex (g1) at (1.5, 0);
  \vertex (g2) at (1.5,-2);
  \vertex (l1) at (-1,0);
  \vertex (l2) at (0,-1);
  \diagram* {
    (e1) -- [fermion, momentum=$p_1$] (v1) --[fermion] (v2) --[fermion,reversed momentum' = $p_2$] (e2),
    (v1) --[photon, momentum = $k_1$] (g1),
    (v2) --[photon, momentum=$k_2$](g2),
  };
\end{feynman}
\end{tikzpicture}
  \end{gathered}
  \qquad
          \begin{gathered}
        \begin{tikzpicture}
\useasboundingbox (-1.7, -2) rectangle (1.7, 0.5);
\begin{feynman}[baseline==1,small]
  \vertex (e1) at (-1.5, 0) ;
  \vertex (e2) at (-1.5,-2);
  \vertex[dim8square] (v1) at (0,-1) {};
  \vertex (g1) at (1.5, 0);
  \vertex (g2) at (1.5,-2);
  \diagram* {
    (e1) -- [fermion] (v1) --[fermion] (e2),
    (v1) --[photon] (g1),
    (v1) --[photon](g2),
  };
\end{feynman}
\end{tikzpicture}
    \end{gathered}
  \end{equation*}
    \caption{Leading order diagrams for $e^+e^-\to\gamma\gamma$ in the SMEFT. Black dots represent SM vertices, blue round dots represent dimension-eight vertices.}
    \label{FIG:LO_diags}
\end{figure}

The kinematics of the process is given by 
\begin{equation}
    e^-(p_1) \,e^+(p_2)\,\, \to\,\, \gamma(k_1) \,\gamma(k_2)\,,
\end{equation}
and we define $s=(p_1+p_2)^2$, $t=(p_1-k_1)^2$ and $u=(p_1-k_2)^2$ as  the usual Mandelstam variables. The differential cross section at tree-level is given by 
\begin{equation}
    \dd \sigma^{\rm LO}_{\rm SMEFT} = \left\{  \left|\Amp^{(4,0)}\right|^2+2\Re \left\{\Amp^{(4,0)\dagger}\Amp^{(8,0)}\right\}\right\} \dd \Phi_2\,,
\end{equation}
where $\dd \Phi_2$ is the 2-body phase space, including the incoming flux factor. The first term is the QED tree-level contribution, while the second gives the interference between the QED amplitude and the dim-8 LO diagram, which are depicted in the first and second panel of Figure~\ref{FIG:LO_diags}, respectively. We remark that $\Amp^{(6,0)} = 0$ in the chiral limit.
Dimension-eight operators generating contact $f\bar f \gamma \gamma (\gamma) $ vertices lie in the class $\psi^2 X^2 D$ (class 14 of Ref.~\cite{Murphy:2020rsh}), given by all possible gauge-invariant combinations of two isospin and/or hypercharge gauge tensors and a leptonic current, as detailed in Appendix~\ref{APP:FeynmanRules}. After SSB, they all generate the following two operators, one for each chirality, involving two electron fields and two electromagnetic field tensors
\begin{equation}
Q^{(8)}_{e^2 \gamma^2 D,\chi}=  i  \left(  \bar {e}_\chi\,  \gamma^\mu \overleftrightarrow{D} ^\nu e_\chi\right) F_{\mu\rho}F_\nu^{\rho}
\,,\label{EQ:LAGeegg}
\end{equation}
where $e_\chi = P_\chi e, \,\, \chi=L,R$ is the chiral electron field defined through the usual projectors $P_\chi = (1\mp \gamma_5)/2$. The WC appearing in front of the operator is a linear combination of the Murphy basis WCs, given by
\begin{equation}
    \begin{aligned}
        \bar C_{e^2\gamma^2 D,L}^{(8)}= -\frac{1}{2 M_Z^2}\biggl\{&\bar C_{l^2B^2D}[1,1] M_W^2+\bar C_{l^2W^2D}^{(1)}[1,1]\Delta M^2\\
        -&\bar C^{(2)}_{l^2WBD}[1,1] \Delta M M_W\biggr\}\, ,\\\
       \bar C_{e^2\gamma^2 D,R}^{(8)}= -\frac{1}{2 M_Z^2}\biggl\{& \bar C_{e^2B^2D}[1,1] M_W^2+\bar C_{e^2W^2D}[1,1] \Delta M^2\biggr\}\, ,
    \end{aligned}
    \label{EQ:dim8_combs}
\end{equation}
where $\Delta M = \sqrt{M_Z^2-M_W^2}$ and the apex on the r.h.s. WCs indicates the various combinations of a given $l^2X^2D$ operator. As they appear always in the same linear combination in every part of the amplitude, the calculation is not able to distinguish each dimension-eight operator. Moreover, the minus sign into the definition of $\bar C_{e^2\gamma^2 D,\chi}^{(8)}$ guarantees, due to positivity bounds~\cite{Gu:2020ldn}, that
\begin{equation}
    \bar C_{e^2\gamma^2 D,L}^{(8)} \geq 0\,, \qquad  \bar C_{e^2\gamma^2 D,R}^{(8)} \geq 0\,,
\end{equation}
resulting always in a constructive interference with the SM.
We can write the LO matrix element using the chiral projectors,
\begin{align}
    \Amp_{\chi}^{(4,0)} &= -i \, 4 \pi \alpha \,\bar v(p_2)\biggl\{\frac{1}{t}\slashed \epsilon_2^* (\slashed p_1 - \slashed k_1) \slashed \epsilon_1^*+(k_1\leftrightarrow k_2)\biggr\}P_\chi u(p_1)\,,\\
    \begin{split}
\mathcal{M}_{\chi}^{(8,0)} =& -i\, C_{e^2\gamma^2 D,\chi}^{(8)}\,\bar{v}(p_2)\Big\{
   2 (k_1 \cdot \epsilon_2^*)\big[(p_1 - p_2) \cdot \epsilon_1^*\big]\slashed{k}_2 \\
  & + \Big[-(t - u)(k_2 \cdot \epsilon_1^*) + s\big((p_2 - p_1) \cdot \epsilon_1^*\big)\Big]\slashed{\epsilon}_2^* \\
  & + \frac{1}{2}(t - u)(\epsilon_1^* \cdot \epsilon_2^*)(\slashed{k}_2 - \slashed{k}_1)
  + (k_1, \epsilon_1^* \leftrightarrow k_2, \epsilon_2^*)
\Big\} P_\chi u(p_1) \,.
    \end{split}
\end{align}
Since the QED vertex is helicity conserving in the massless limit, the values $\chi$ select the corresponding helicity amplitude, where the $L$ subscript indicates $e^+_Re^-_L$ initial state, $R$ stems for $e^+_Le^-_R$ helicity configuration, while the unpolarised case is recovered summing over $\chi$. 
Therefore, at LO the cross section  differential in the scattering angle $\theta$ of one of the two photons, with beam polarisation fractions $P_{e^\pm}$, reads
\begin{equation}
\begin{aligned}
      &\dv{\sigma^{\rm LO}_{\rm SMEFT}}{\cos\theta} =\frac{1}{64\pi s}\sum_{\chi = L,R}\frac{ (1- \lambda_\chi P_{e^+})(1+\lambda_\chi P_{e^-})}{4}\left\{ \left|\Amp_{\rm SM,\chi}^{(4,0)}\right|^2 + 2\Re{\Amp_{\rm SM,\chi}^{(4,0)\dagger}\Amp_{\rm EFT,\chi}^{(8,0)}}\right\}\\
      &=
   \sum_{\chi = L,R}   \frac{(1-\lambda_\chi P_{e^+})(1+\lambda_\chi P_{e^-})}{4}\frac{2\pi \alpha^2}{s}\frac{1+\beta^2\cos^2\theta}{1-\beta^2\cos^2\theta} \left\{1+\frac{s^2}{ \Lambda^4}\frac{\bar C^{(8)}_{e^2\gamma^2D,\chi}}{4\pi\alpha}(1-\beta^2\cos^2\theta)\right\}\, ,
   \label{EQ:LO_xsec_diff}
\end{aligned}
\end{equation}
where $\beta=\sqrt{1-\frac{4m_e^2}{s}}$ is the electron velocity, introduced to regularise the would-be collinear divergence, and $\lambda_L=-1,\lambda_R=1$. The cross section is logarithmically enhanced for $|\cos\theta|\to1$, having a minimum at $\pi/2$, where the two photons are back-to-back. On the other hand, the relative contribution of the dimension-eight EFT operators scales as (for $m_e\to 0$) $\sin^2\theta$, peaking at $\theta=\pi/2$. 
\subsection{NLO weak corrections}\label{SubSEC:WEAK}
At NLO, the process $e^+e^-\to\gamma\gamma$ can receive corrections from virtual weak bosons and fermions. Since the LO is neutral, weak corrections are gauge invariant separately from QED ones, and can be further split into neutral current (NC) contributions, where only $Z$ virtual bosons are present, fermionic contributions and diagram containing charged-current interactions mediated by $W^\pm$ bosons or Goldstones $G^\pm$ that we indicate as WW~\cite{Denner:1992qf}
\begin{equation}
\delta_{\rm weak}^{(d,1)}=\delta_{\rm NC}^{(d,1)}+\delta_{\rm f}^{(d,1)}+\delta_{\rm WW}^{(d,1)}\,.
    \label{eQ:deltaWeak}
\end{equation}
The differential cross section at one loop is given by the interference of virtual amplitudes with the Born one
\begin{equation}
\dd \sigma^{(d,1)}_{{\rm J},i}=2\Re{\Amp^{(4,0)\dagger}\left[\Amp_{V,i}^{(d,1)}\right]_{\rm J}}\,,
\label{EQ:deltaD}
\end{equation}
where $J={\rm weak},{\rm NC},{\rm WW},{\rm f}$ for the full weak corrections or their subsets, while $i$ labels the $i$-th EFT operators contribution if $d=6$.
We discuss the diagrams contributing to the virtual amplitude $\Amp^{(d,1)}_{V}$ in this Section, while the renormalisation procedure, and therefore the counterterms, are discussed in Section~\ref{SEC:renormalisation}. In the case of EFT relative deviations, it is useful to factor out the dependency on the ratio of WCs to the NP scale, as
\begin{equation}
\delta_{{\rm J},i}^{(6,1)}=\frac{\bar C_i^{(6)}}{ \Lambda^2}\, \bar\delta_{{\rm J},i}^{(6)}=\frac{\bar C_i^{(6)}}{ \Lambda^2}\frac{\dd \sigma_{{\rm J},i}^{(6,1)}}{\dd\sigma^{(4,0)}}
\label{eq:delta_EFT_6}\,,
\end{equation}
where we factored out the explicit WCs to NP scale ratio.
No collinear divergences to the initial state arise in weak corrections, therefore the electron mass can be safely neglected. 
However, weak corrections can give single (SL) and double (DL) Sudakov logarithmic corrections, proportional to $L_V = \log s/M_V^2$. Such corrections have been studied in detail in the literature~\cite{Ciafaloni:1998xg,Beccaria:1999fk,Ciafaloni:2000df,Ciafaloni:2000rp,Denner:2000jv,Denner:2001gw,Ciafaloni:2001vt}, showing that at very high energies $(\sqrt{s}=1~\rm{TeV})$ the DL and SL contributions are compensated by the logarithms arising from renormalisation. 
Finally, we recall that, since dimension-six operators are first appearing at NLO, no renormalisation scale $\mu^2$ dependence is present, as the renormalisation group evolution (RGE) would contribute at two loop level. For the calculation of Dirac traces involving $\gamma_5$ matrices, we use the Kreimer scheme as described in Appendix~\ref{APP:Kreimer}.
\subsubsection{Standard Model}
In the SM, the full set of diagrams entering $\Amp_V^{(4,1)}$ is represented in Fig.~\ref{FIG:diags_Weak}, where the columns are organised based on the number of points of one-particle-irreducible (1PI) diagrams contributing to the diagram. The first line shows the neutral-current corrections, in which only virtual $Z$ bosons and fermions are present. The three-point $s$-channel diagrams vanish: the $Z$ diagram, in the limit $m_e\to0$, due to the Landau-Yang theorem~\cite{Landau:1948kw,Yang:1950rg}, whilst the similar diagram with a virtual photon is identically zero due to the Furry theorem~\cite{Furry:1937zz}. Therefore, the triangular fermion loop does not contribute, $\delta_{\rm f}^{(d,1)}=0$ and this feature is common to EFT diagrams as well.
\input{sections/FIG_Weak}

In order to check the robustness of our code, we calculated the amplitudes in a generic $R_\xi$ gauge, distinguishing $\xi_Z,\xi_W$ and putting $\xi_{G^{0,\pm}}=\xi_{Z,W^\pm}$ and we verified the independency of the result on the arbitrary parameters $\xi_V$. Moreover, we cross-checked our calculation against the automated one provided by \textsc{Recola}~\cite{Actis_2013,Actis_2017}, finding perfect agreement in point-to-point evaluation of the matrix elements. The full analytical results in the SM have been computed in~\cite{Fujimoto:1986xb,Capdequi-Peyranere:1978gkj,Denner:1993ts}.
\subsubsection{Dimension-six EFT}
Weak couplings are shifted by $C_{\phi WB}$ and $C_{\phi D}$ at dimension six, therefore they enter at NLO by shifting all the SM couplings in diagrams of Fig.~\ref{FIG:diags_Weak}. Moreover, all vertices in those diagrams can be replaced by a single EFT vertex, in order to have a linear $\order{\Lambda^{-2}}$ interference, introducing the dependence on the $X^3,\psi^2\phi^2D$ operators classes. Anomalous triple gauge couplings are generated by $C_{W}$ and $C_{\widetilde{W}}$, whose corresponding operators 
\begin{equation}
    \begin{aligned}
  Q_W&=  \epsilon^{IJK} W_{\mu, I}^{\nu} W_{\nu,J }^\rho W_{\rho, K}^\mu\,, \\
     Q_{\widetilde{W}}&=  \epsilon^{IJK} \widetilde{W}_{\mu, I}^{\nu} W_{\nu,J }^\rho W_{\rho, K}^\mu \, ,  
    \end{aligned}
\end{equation}
modify the vertex and box diagrams of the SM, where $Q_{\widetilde{W}}$ is a CP-violating operator and, therefore, does not contribute to the process when we sum over photon polarisations. Higher-multiplicity vertices with five and six gauge bosons do not enter the process at one-loop level. 

Operators from the class $\psi^2 \phi^2 D$ contributing at NLO are
\begin{equation}
    \begin{aligned}
Q_{\phi l }^{(1)}&= \left(\phi^\dagger i \overleftrightarrow{D}_\mu \phi\right)\left(\bar l_p' \gamma^\mu l_r' \right)\,, \\
        Q_{\phi l }^{(3)}&= \left(\phi^\dagger i \overleftrightarrow{D}_\mu^I \phi\right)\left(\bar l_p'\tau^I \gamma^\mu l_r' \right)\,,\\
           Q_{\phi e }&= \left(\phi^\dagger i\overleftrightarrow{D}_\mu \phi\right)\left(\bar e_p' \gamma^\mu e_r' \right)\,,
    \end{aligned}
\end{equation}
which can either modify the $\ell \bar \ell Z$ vertex or generate new interactions. In fact, upon SSB, these operators generate a trilinear vertex when both Higgses acquire a vev $v$ and a weak field $Z_\mu$ is taken from the covariant derivative. Moreover, all possible combinations with photons, $W^\pm$ and $G^\pm$ can arise from the Higgs part of such operators, giving rise to entirely new vertices, as shown in the diagrams of Figure~\ref{FIG:diags_dim6}.
\input{sections/FIG_dim6}

The first three diagrams are in fact insertions of the lepton-Higgs-gauge vertices: the first gives a contribution proportional to $C_{\phi l}^{(1)}+C_{\phi e}$, the second to $C_{\phi l}^{(3)}$, while the third is proportional to the sum $C_{\phi l}^{(3)}-C_{\phi l}^{(1)}-C_{\phi e}$. It is interesting to notice that the first and third diagrams generate also a right-handed contribution even in the chiral limit. This can be understood as the involved vertices (see~\cite{Dedes:2017zog}) have a vector structure and couple with an external photon: all the other right-handed contributions with charged boson loops closing on the initial electron lines vanish. However, in the renormalised amplitude the right-handed contribution of the WW subset vanishes, as it is exactly cancelled by the counterterm, therefore preserving the $\mathrm{SU}(2)_L$ gauge symmetry. Diagrams with closed loop of four-fermion interactions vanish: each four-fermion vertex can be decomposed, omitting spin indices, as
\begin{equation}
\sum_{\chi,\chi'=L,R}  \left(C_{f_\chi f_{\chi'}}^S P_\chi P_{\chi'}+ C_{f_\chi f_{\chi'}}^V \gamma^\mu P_\chi \gamma_\mu P_{\chi'} + C_{f_\chi f_{\chi'}}^T \sigma^{\mu \nu} P_\chi \sigma_{\mu\nu}P_{\chi'}\right)\, ,
\end{equation}
where $C_{f_\chi f_{\chi'}}^{V,S,T}$ are combinations of WCs that give rise to a scalar, (axial-)vector and tensor coupling, respectively.
The vector part vanishes for the Landau-Yang theorem, while the axial-vector contribution is proportional to $(p_1+p_2)^\mu$, which,  contracted with the external massless current, vanishes. Moreover, the scalar and tensor contributions are proportional to $m_e\to 0$. 

The full set of WCs entering $\delta_{\rm weak}^{(6,1)}$ is therefore given by
\begin{equation}
 \mathcal{C}^{(6)}\equiv  \left\{ C_{\phi WB},\,C_{\phi D},\,C_{\phi e}[1,1],\,C_{\phi l}^{(1)}[1,1],\,C_{\phi l}^{(3)}[1,1],\, C_{W}\right\}\,,
\end{equation}
where the notation $[i,j]$ refers to the flavours of the leptons, which are always $i=j=1$ in our calculation, signaling the presence of two electrons or an $e$ and $\nu_e$ fields.
\subsection{NLO photonic corrections}\label{SubSEC:QED}
At NLO, only photonic corrections contribute to the QED subset, as vacuum polarisation and pair corrections only appear at NNLO, thus shifting the uncertainty due to hadronic vacuum polarisation at the next order~\cite{CarloniCalame:2019dom}. The NLO QED cross section is given by the sum of $e^+e^-\to 2\gamma$ with virtual corrections, which is infrared (IR) divergent, and the real process $e^+e^-\to3\gamma$, which contributes to the same order and cancels the IR divergence. We regularise IR divergences with a small photon mass $\lambda \to 0$ and we slice the phase space with an energy threshold $\Delta E = \epsilon \sqrt{s}/2$, with $\epsilon \ll 1$, separating virtual and real photon emissions. Therefore, we can write
\begin{equation}
    \dd \sigma_{\rm QED}^{(d,1)}= \dd\sigma^{(d,1)}_{2\gamma}+ \dd\sigma^{(d,1)}_{3\gamma}=\dd\sigma^{(d,1)}_{2\gamma}(\lambda)+ \dd\sigma^{(d,1)}_{3\gamma,S}(\lambda,\Delta E)+ \dd\sigma^{(d,1)}_{3\gamma,H}(\Delta E)\,,
\end{equation}
where the subscript $S$ labels the soft photons and $H$ the real resolved ones. The superscript $1$ on the $3\gamma$ cross section labels the additional power in $\alpha$ but the matrix elements are computed at leading order accuracy, so that the whole contribution is of order $\alpha^3$. The dependence on the unphysical $\lambda,\epsilon$ parameters drops out in the sum, provided they are small enough in order for linear terms to be negligible. We will discuss more in detail the slicing method in the SM in the subsequent section, whilst the generalisation to the EFT is obvious. As a general feature, QED corrections are expected to be dominant over weak ones, due to the presence of initial state collinear divergences. The latter are regularised with the electron mass $m_e\neq0$ wherever it is needed, giving a large contribution proportional to $L_\gamma= \log s/m_e^2$, which is a large number $24-29$ for the energies we will consider. Moreover, such logarithms are enhanced by soft emissions, that, in the  presence of experimental cuts, behave as $L_\gamma l_{\rm cut}$, where $l_{\rm cut}=\log s/E_{\rm cut}^2$.

We can write the differential cross section in terms of virtual and real matrix elements, respectively living in the $2$- and 3-body phase spaces, as
\begin{equation}
\begin{aligned}
\dd \sigma_{\rm QED}^{\rm NLO}&=\left[
\left|\Amp^{(4,0)}_{2\gamma}\right|^2+2\Re{\Amp^{(4,0)\dagger}\Amp^{(8,0)}}\right]\dd \Phi_{2}\\
&+2\Re{\left(\Amp^{(4,0)}+\Amp^{(8,0)}\right)^\dagger\left(\Amp_V^{(4,1)}+\Amp_V^{(8,1)}\right)}\dd \Phi_{2} \\
&+\left[
\left|\Amp^{(4,0)}_{3\gamma}\right|^2+2\Re{\Amp^{(4,0)\dagger}_{3\gamma}\Amp^{(8,0)}_{3\gamma}}\right][\dd \Phi_{3,S}+\dd\Phi_{3,H}]\,.
\end{aligned}
\label{EQ:NLO_QED_8}
\end{equation}
The cross section has to be intended as expanded at $\order{\Lambda^{-4}}$, so that all terms containing more than one dimension-eight amplitude are dropped. 

Before detailing the NLO calculation of photonic corrections, we stress that, in order to get a physical prediction for the $e^+e^-\to\gamma\gamma(\gamma)$ cross section, higher-order photon emissions must be resummed. This can be achieved  within the \textsc{BabaYaga@NLO} framework through a QED Parton Shower algorithm matched to the NLO calculation, as detailed in~\cite{Balossini:2008xr} for di-photon production.  
The same structure of the code applies directly also to the case under study. 

\subsubsection{Standard Model}
Before describing the dimension-eight correction, we detail the calculation in the SM, describing the cancellation of IR divergences. In Figure~\ref{FIG:diags_QED}, we show the three virtual diagrams and the real one, for the $t$ channel.
\input{sections/FIG_QED}

We can start analysing the real process, with kinematics
\begin{equation}
    e^-(p_1) e^+(p_2) \to \gamma(k_1) \gamma(k_2 ) \gamma(k)\,,
\end{equation}
where the momentum $k$ of the additional photon is integrated over its full phase space, defining two singular regions, the IR one which generates logarithms of the c.m. energy divided by the photon fictitious mass $L_S=\log s/\lambda^2$, and the collinear region whose singularity is regulated by the electron mass,  giving rise to $L_\gamma $. Due to the eikonal factorisation property, we can write the $2\to 3$ matrix element, in the limit of vanishing momentum $k\to0$, as the product of the $2\to2$ matrix elements times a universal factor taking into account the emission of a photon from each initial leg and their interference 
\begin{equation}
\left|\Amp_{3}^{(4,0)}\right|^2\dd \Phi_{3\gamma,S}=\frac{1}{2}\sum_{i,j=1}^2 \mathcal{I}_{ij}\left|\Amp_{2\gamma}^{(4,0)}\right|^2\dd \Phi_2=\mathcal{I}(\lambda,\Delta E)\left|\Amp_{2\gamma}^{(4,0)}\right|^2\dd \Phi_2\,.
\label{EQ:QED_SOFT}
\end{equation}
In the above formula, the sum runs over the initial-state charged legs with momentum $p_{i,j}$ and the phase space has been split in the $2\to2$ times the additional photon ones $\dd \Phi_3(k_1,k_2,k) = \dd \Phi_2(k_1,k_2)\dd^3 k /[(2\pi)^3 2k_0]$. Therefore, the eikonal integral runs from the fictitious photon mass used to regularised IR divergences, up to the phase space slicing parameter $\Delta E$, reading
\begin{equation}
    \mathcal{I}_{ij}=-\frac{\alpha}{2\pi^2}\int_{\lambda}^{\Delta E}\frac{\dd k_0}{k_0}\dd \Omega_k\,\eta_i\eta_j\,
 \frac{p_i\cdot p_j}{(p_i\cdot k)(p_j \cdot k)}k_0^2\,.
\end{equation}
where $\eta_{1}=-1$ and $\eta_2=1$. The analytical expression of the integrated functions can be found in~\cite{Denner:1991kt}. We can write the $\order{\Lambda^0}$ expansion of Eq.~\eqref{EQ:NLO_QED_8}, using Eq.~\eqref{EQ:QED_SOFT}, as 
\begin{equation}
   \dd \sigma_{\rm QED}^{(4,{\rm NLO})}= \dd\sigma_{2\gamma}^{(4,0)}\left(1+\frac{2\Re{\Amp^{(4,0)\dagger}\Amp_V^{(4,1)}(\lambda)}}{|\Amp^{(4,0)}|^2}+\mathcal{I}(\lambda,\Delta E)\right)+\dd \sigma_{3\gamma,H}^{(4)}(\Delta E)\,,
\end{equation}
where the subscript $2\gamma$ is intended. The soft-virtual correction is integrated over the $2\to2$ phase space, and can be written making the counterterm explicit, as
\begin{equation}
\dd \sigma_{SV}^{(4)}=    2\Re{\Amp^{(4,0)\dagger}\left(\Amp_{V,0}^{(4,1)}+\delta\Amp^{(4,1)} + \frac{1}{2}\mathcal{I}(\lambda,\Delta E)\Amp^{(4,0)}\right)}\dd\Phi_{2}\, ,
\end{equation}
where the actual meaning of $\delta \Amp$ and the renormalisation constants will be clarified in the next Section. The IR-dependent terms are given by the box diagrams and by the electron wave-function renormalisation, so that the IR cancellation has to be
\begin{equation}
    \left[\frac{1}{2}\mathcal{I}(\lambda,\Delta E)\Amp^{(4,0)}\right]_{\rm IR}= -\left[\Amp_{V,0}^{(4,1)}+\delta Z^e\Amp^{(4,0)}\right]_{\rm IR}\,.
\end{equation}
The IR divergence of the unrenormalised virtual amplitude also factorises over the Born $\delta_{V}\bigl|_{\rm IR}\Amp^{(4,0)}$, therefore we can explicitly list the IR-divergent parts of each term as
\begin{equation}
\begin{aligned}
     \frac{1}{2}\mathcal{I}(\lambda,\Delta E)\Bigr|_{\rm IR}&=\frac{1}{2}\Bigl[\mathcal{I}_{11}+\mathcal{I}_{22}+2\mathcal{I}_{12}\Bigr]_{\rm IR}\,,\\
     &=-\frac{\alpha}{2\pi}\left[\log\frac{4\Delta E^2}{\lambda^2}\left(1-\log\frac{s}{m_e^2}\right)\right]\,,\\
  \delta Z^e\Bigr|_{\rm IR}&=-\frac{\alpha}{2\pi}\log\frac{\lambda^2}{m_e^2}\\
\delta_{V}\Bigr|_{\rm IR}&=\frac{\alpha}{2\pi}\log\frac{\lambda^2}{m_e^2}\log\frac{s}{m_e^2}\,.
\end{aligned}
\label{EQ:IR_parts}
\end{equation}
Here, we have considered the unpolarised cross section but the cancellation works exactly in the same way for each helicity, as soft photons do not resolve the spin structure of the emitting particle. Some further comments are in order here. First, we can clearly identify that the unrenormalised virtual part of the amplitude cancels against the off-diagonal $\mathcal{I}_{12}$ contributions of the eikonal. This can be diagrammatically understood as the IR divergence comes from box diagrams, depicted in Fig.~\ref{FIG:diags_QED}. which join two different charged external legs, whose real counterpart is the interference of a soft photon emission from the $e^+$ with the emission of a soft photon from the $e^-$. On the other hand, diagonal contributions are cancelled by the wavefunction renormalisation of the electron, as they stand for the square of photon emission of each leg. The structure of such cancellations is completely independent of the underlying Born amplitude; therefore, the same has to happen in the case of QED corrections to dimension-eight operators. Physically, this statement can be translated into the fact that soft photons are not able to resolve the hard-scattering process, whether it is mediated by SM or EFT interactions.
\subsubsection{Dimension-eight EFT}
At dimension eight, the situation is slightly more complicated due to the presence of two different subsets of NLO corrections, as can be seen from the second line of Eq.~\eqref{EQ:NLO_QED_8} expanded at $\order{\Lambda^{-4}}$. For the virtual part, this amounts to consider the interference of NLO QED diagrams in the SM with the dimension-eight EFT amplitude at LO, plus the interference of the photonic virtual corrections represented in Fig.~\ref{FIG:diags_QED_dim8} with the SM tree-level, while the soft emission factorises over the two Born-level amplitudes interfered. Therefore, the soft+virtual cross section reads
\begin{equation}
\begin{aligned}
\dd \sigma_{SV,{\rm QED}}^{(8)}&=    2\Re{\Amp^{(8,0)\dagger}\left(\Amp_{V,0}^{(4,1)}(\lambda)+\delta\Amp^{(4,1)}(\lambda) + \frac{1}{2}\mathcal{I}(\lambda,\Delta E)\Amp^{(4,0)}\right)}\dd \Phi_2    \\
\,&+2\Re{\Amp^{(4,0)\dagger}\left(\Amp_{V,0}^{(8,1)}(\lambda)+\delta\Amp^{(8,1)}(\lambda) + \frac{1}{2}\mathcal{I}(\lambda,\Delta E)\Amp^{(8,0)}\right)} \dd \Phi_2\,,
\end{aligned}
\end{equation}
where to write the last term we used the fact that tree-level amplitudes are real up to a global phase. The IR cancellation of the first line works exactly as in QED, the IR-divergent part of the amplitude being exactly the same. For the photonic corrections to dimension-eight operators, the IR divergence of the virtual unrenormalised amplitude is given by the vertex diagram depicted in the first panel of Fig.~\ref{FIG:diags_QED_dim8}\input{sections/FIG_QED_dim8}, which again connects two on-shell electron lines.
We can easily see that, since the IR-divergent part of counterterm diagrams is the same in both sets, also the virtual amplitude has the same IR divergence, again encoded in the last line of Eq.~\eqref{EQ:IR_parts}. Real emission diagrams contain both photon emissions on top of the $2e2\gamma$ vertex, as well as the direct coupling of two electrons and three photons, whose Feynman rules are listed in Appendix~\ref{APP:FeynmanRules}. Therefore, the hard emission cross section is given by the interference of the SM $3\gamma$ amplitude with the EFT one
\begin{equation}
    \dd \sigma_{3\gamma,H}^{(8)}(\Delta E) = 2\Re{\Amp_{3\gamma}^{(4,0)\dagger}\Amp_{3\gamma}^{(8,0)}}\dd \Phi_{3,H}\,.
\end{equation}
We can write the relative deviation w.r.t the tree level cross section, associated to dimension-eight operators, as the sum of the tree-level contribution, the soft+virtual and the real one, in perfect analogy with standard QED,
\begin{equation}
    \delta_{\rm EFT}^{(8,{\rm NLO})}= \sum_{i\in \mathcal{C}^{(8)}}\frac{\bar C_i^{(8)}}{\Lambda^4} \delta_{\rm EFT,i}^{(8,\mathrm{NLO})} =  \sum_{i= \mathcal{C}^{(8)}}\frac{\bar C_i^{(8)}}{\Lambda^4}\frac{\left[ \dd\sigma_{\rm QED}^{(8,\mathrm{NLO})}\right]_J}{\dd \sigma^{\rm LO}_{\rm SM}}\,.\end{equation}

%% file: sections/FIG_Weak.tex
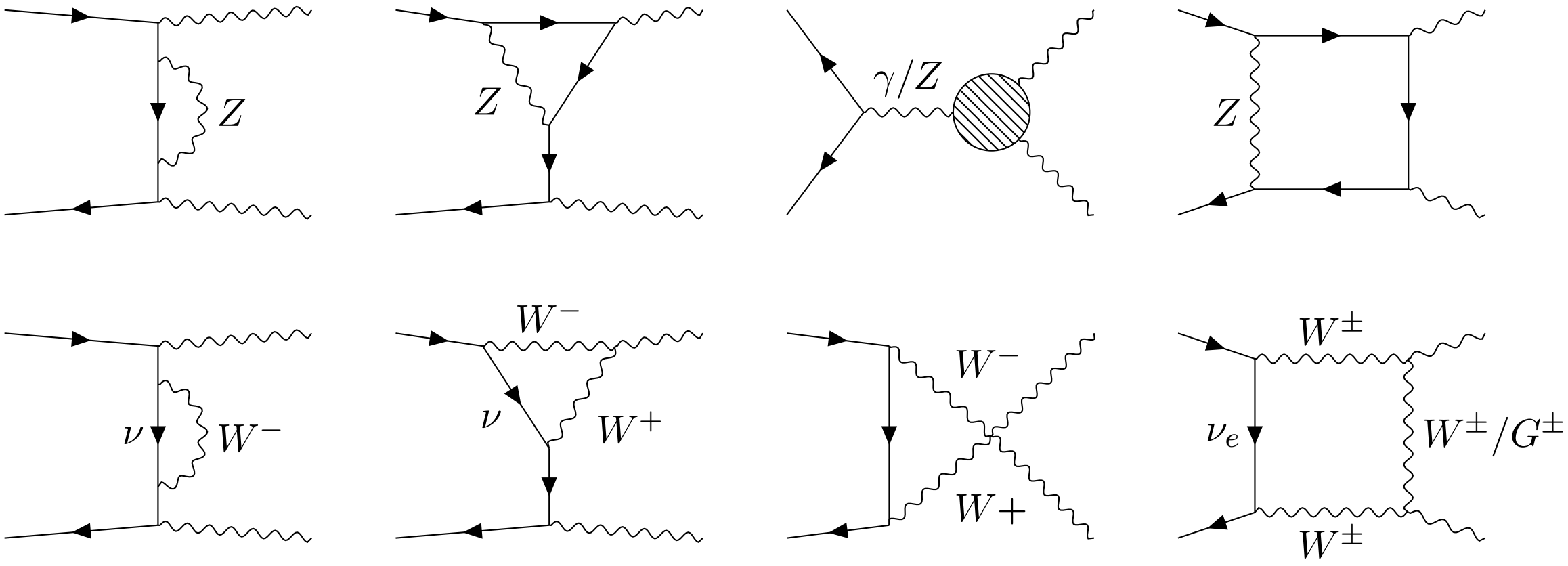
\begin{figure}[h]
\centering
\hspace{-6mm}
\begin{tabular}{cccc}
\begin{tikzpicture}
  \useasboundingbox (-1.7, -2.5) rectangle (1.7, 0.5);
  \begin{feynman}[baseline=-1,small]
  \vertex (e1) at (-1.5, 0) ;
  \vertex (e2) at (-1.5,-2);
  \vertex (v1) at (0,-0.125);
    \vertex (v2) at (0,-1.875);
  \vertex (g1) at (1.5, 0);
  \vertex (g2) at (1.5,-2);
  \vertex (l1) at (0,-0.5);
  \vertex (l2) at (0,-1.5);
  \diagram* {
    (e1) -- [fermion] (v1) --[fermion] (v2) --[fermion] (e2),
    (v1) --[photon] (g1),
    (v2) --[photon](g2),
    (l1) --[photon, half left,edge label = $Z$] (l2),
  };
\end{feynman}
\end{tikzpicture} &
\begin{tikzpicture}
  \useasboundingbox (-1.7, -2.5) rectangle (1.7, 0.5);
\begin{feynman}[baseline=v0.base,small]
  \vertex (e1) at (-1.5, 0) ;
  \vertex (e2) at (-1.5,-2);
    \vertex (v2) at (0,-1.875);
  \vertex (g1) at (1.5, 0);
  \vertex (g2) at (1.5,-2);
  \vertex (l1) at (-0.65,-0.125);
  \vertex (v1) at (0.65,-0.125);
  \vertex (l2) at (0,-1.125);
  \diagram* {
    (e1) -- [fermion] (l1)--[fermion](v1)
    --[fermion] (l2) --[fermion](v2) --[fermion,] (e2),
    (v1) --[photon] (g1),
    (v2) --[photon](g2),
    (l1) --[photon, edge label'=$Z$] (l2),
  };
\end{feynman}
\end{tikzpicture} & 
 \begin{tikzpicture}
  \useasboundingbox (-1.7, -2.5) rectangle (1.7, 0.5);\begin{feynman}[baseline==1,small]
  \vertex (e1) at (1.5, 0) ;
  \vertex (e2) at (1.5,-2);
  \vertex (v1) at (-0.75,-1);
  \vertex (g1) at (-1.5, 0);
  \vertex (g2) at (-1.5,-2);
  \vertex(l1) at (0.75,-0.25);
  \vertex(l2) at (0.75,-1.75);
  \vertex[blob,minimum size=0.75cm] (l3) at (0.5,-1) {};
  \diagram* {
    (e1) -- [photon] (l3)  --[photon] (e2),
    (v1) -- [photon,edge label=$\gamma/Z$] (l3),
    (v1) --[fermion] (g1),
    (v1) --[fermion](g2),
  };
\end{feynman}
\end{tikzpicture}&
\begin{tikzpicture}
\useasboundingbox (-1.7, -2.5) rectangle (1.7, 0.5);
\begin{feynman}[baseline=v0.base,small]
  \vertex (e1) at (-1.5, 0) ;
  \vertex (e2) at (-1.5,-2);
  \vertex (l1) at (-0.75,-0.25);
  \vertex (l2) at (-0.75,-1.75);
  \vertex (v1) at (0.75,-0.25);
  \vertex (v2) at (0.75,-1.75);
  \vertex (g1) at (1.5, 0);
  \vertex (g2) at (1.5,-2);
  \diagram* {
    (e1) -- [fermion]  (l1) --[fermion](v1) --[fermion] (v2) --[fermion] (l2) --[fermion] (e2),
    (v1) --[photon] (g1),
    (v2) --[photon](g2),
    (l1) --[photon, edge label'=$Z$] (l2),
  };
\end{feynman}
\end{tikzpicture} 
\\
\begin{tikzpicture}
  \useasboundingbox (-1.7, -2.5) rectangle (1.7, 0.5);
\begin{feynman}[baseline=-1,small]
  \vertex (e1) at (-1.5, 0) ;
  \vertex (e2) at (-1.5,-2);
  \vertex (v1) at (0,-0.125);
    \vertex (v2) at (0,-1.875);
  \vertex (g1) at (1.5, 0);
  \vertex (g2) at (1.5,-2);
  \vertex (l1) at (0,-0.5);
  \vertex (l2) at (0,-1.5);
  \diagram* {
    (e1) -- [fermion] (v1) --[fermion,edge label' = $\nu$] (v2) --[fermion] (e2),
    (v1) --[photon] (g1),
    (v2) --[photon](g2),
    (l1) --[photon, half left, edge label = $W^-$] (l2),
  };
\end{feynman}
\end{tikzpicture}&

\begin{tikzpicture}
  \useasboundingbox (-1.7, -2.5) rectangle (1.7, 0.5);
\begin{feynman}[baseline=v0.base,small]
  \vertex (e1) at (-1.5, 0) ;
  \vertex (e2) at (-1.5,-2);
    \vertex (v2) at (0,-1.875);
  \vertex (g1) at (1.5, 0);
  \vertex (g2) at (1.5,-2);
  \vertex (l1) at (-0.65,-0.125);
  \vertex (v1) at (0.65,-0.125);
  \vertex (l2) at (0,-1.125);
  \diagram* {
    (e1) -- [fermion] (l1)--[photon,edge label = $W^-$](v1)
    --[photon, edge label = $W^+$] (l2) --[fermion](v2) --[fermion,] (e2),
    (v1) --[photon] (g1),
    (v2) --[photon](g2),
    (l1) --[fermion, edge label'=$\nu$] (l2),
  };
\end{feynman}
\end{tikzpicture}&
 \begin{tikzpicture}
  \useasboundingbox (-1.7, -2.5) rectangle (1.7, 0.5);\begin{feynman}[baseline==1,small]
  \vertex (e1) at (-1.5, 0) ;
  \vertex (e2) at (-1.5,-2);
  \vertex (v1) at (0.5,-1);
  \vertex (g1) at (1.5, 0);
  \vertex (g2) at (1.5,-2);
  \vertex(l1) at (-0.5,-0.125);
  \vertex(l2) at (-0.5,-1.875);
  \diagram* {
    (e1) -- [fermion] (l1) --[fermion] (l2) --[fermion] (e2),
    (v1) --[photon] (g1),
    (v1) --[photon](g2),
    (l1) --[photon,edge label = $W^-$] (v1) --[photon,edge label =$W+$] (l2),
  };
\end{feynman}
\end{tikzpicture}&
\begin{tikzpicture}  \useasboundingbox (-1.7, -2.5) rectangle (1.7, 0.5);
\begin{feynman}[baseline=v0.base,small]
  \vertex (e1) at (-1.5, 0) ;
  \vertex (e2) at (-1.5,-2);
  \vertex (l1) at (-0.75,-0.25);
  \vertex (l2) at (-0.75,-1.75);
  \vertex (v1) at (0.75,-0.25);
  \vertex (v2) at (0.75,-1.75);
  \vertex (g1) at (1.5, 0);
  \vertex (g2) at (1.5,-2);
  \diagram* {
    (e1) -- [fermion]  (l1) --[photon,edge label=$W^\pm$](v1) --[photon,edge label=$W^\pm/G^{\pm}$] (v2) --[photon,edge label=$W^\pm$] (l2) --[fermion] (e2),
    (v1) --[photon] (g1),
    (v2) --[photon](g2),
    (l1) --[fermion,edge label'=$\nu_e$] (l2),
  };
\end{feynman}
\end{tikzpicture}
     \end{tabular}
\caption{Diagrams contributing to $e^+e^-\to\gamma\gamma$ in the Standard Model up to NLO. Only the $t$-channel is shown, the swapping of the two photons for the $u$-channel is intended.}
\label{FIG:diags_Weak}
\end{figure}

%% file: sections/FIG_dim6.tex
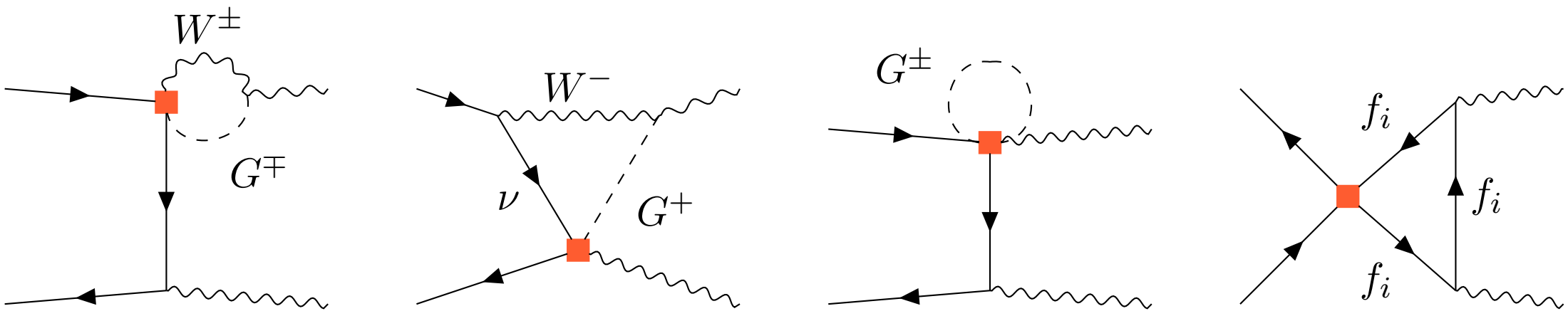
\begin{figure}[h]
\centering
\begin{tabular}{cccc}
\begin{tikzpicture}
  \useasboundingbox (-1.7, -2.5) rectangle (1.7, 0.5);
\begin{feynman}[baseline=-1,small]
  \vertex (e1) at (-1.5, 0) ;
  \vertex (e2) at (-1.5,-2);
\vertex (k1) at (0.75, -0.0625);
  \vertex[dim6]  (v1) at (0,-0.125) {};
    \vertex (v2) at (0,-1.875);
  \vertex (g1) at (1.5, 0);
  \vertex (g2) at (1.5,-2);
  \vertex (l1) at (0,-0.5);
  \vertex (l2) at (0,-1.5);
  \diagram* {
  (k1) -- [scalar, half left,edge label = $G^\mp$] (v1) --[photon, half left, edge label = $W^\pm$] (k1),
    (e1) -- [fermion] (v1),
    (v1) --[fermion] (v2) --[fermion] (e2),
    (k1) --[photon] (g1),
    (v2) --[photon](g2)
  };
\end{feynman}
\end{tikzpicture}& 
 \begin{tikzpicture}
  \useasboundingbox (-1.7, -2.5) rectangle (1.7, 0.5);
\begin{feynman}[baseline=v0.base,small]
  \vertex (e1) at (-1.5, 0) ;
  \vertex (e2) at (-1.5,-2);
    \vertex[dim6] (v2) at (0,-1.5) {};
  \vertex (g1) at (1.5, 0);
  \vertex (g2) at (1.5,-2);
  \vertex (l1) at (-0.75,-0.25);
  \vertex (v1) at (0.75,-0.25);
  \diagram* {
    (e1) -- [fermion] (l1)--[photon, edge label = $W^-$ ](v1) --[scalar, edge label = $G^+$](v2) --[fermion,] (e2),
    (v1) --[photon] (g1),
    (v2) --[photon](g2),
    (l1) --[fermion, edge label'=$\nu$] (v2),
  };
\end{feynman}
\end{tikzpicture}&
\begin{tikzpicture}
\useasboundingbox (-1.7, -2.5) rectangle (1.7, 0.5);
\begin{feynman}[baseline=-1,small]
  \vertex (e1) at (-1.5, -0.375) ;
  \vertex (e2) at (-1.5,-2);
  \vertex[dim6] (v1) at (0,-0.5){};
    \vertex (v2) at (0,-1.875);
  \vertex (g1) at (1.5, -0.375);
  \vertex (g2) at (1.5,-2);
  \vertex (l1) at (0,-1);
  \vertex (l2) at (-0.0,0.25);
  \diagram* {
    (e1) -- [fermion] (v1) --[fermion] (v2) --[fermion] (e2),
    (v1) --[photon] (g1),
    (v2) --[photon](g2),
    (v1) --[scalar,half left, edge label = $G^\pm$](l2) --[scalar, half left](v1),
  };
\end{feynman}
\end{tikzpicture}&
 \begin{tikzpicture}
  \useasboundingbox (-1.7, -2.5) rectangle (1.7, 0.5);\begin{feynman}[baseline==1,small]
  \vertex (e1) at (1.5, 0) ;
  \vertex (e2) at (1.5,-2);
  \vertex[dim6] (v1) at (-0.5,-1) {};
  \vertex (g1) at (-1.5, 0);
  \vertex (g2) at (-1.5,-2);
  \vertex(l1) at (0.5,-0.125);
  \vertex(l2) at (0.5,-1.875);
  \diagram* {
    (e1) -- [photon] (l1) --[anti fermion, edge label = $f_i$] (l2) --[photon] (e2),
    (v1) --[fermion] (g1),
    (v1) --[anti fermion](g2),
    (l1) --[fermion,edge label'=$f_i$] (v1) --[fermion,edge label' =$f_i$] (l2),
  };
\end{feynman}
\end{tikzpicture} 
     \end{tabular}
\caption{One-loop topologies generated by dimension-six EFT operator. Fermions in the four-fermion operators loop can either be leptons $\ell_i$ or quarks $q_i$. The filled square represents a dimension-six EFT vertex.}
\label{FIG:diags_dim6}
\end{figure}

%% file: sections/FIG_QED.tex
\begin{figure}[h]
\centering
\begin{tabular}{cccc}
\begin{tikzpicture}
  \useasboundingbox (-1.7, -2) rectangle (1.7, 0.5);
  \begin{feynman}[baseline=-1,small]
  \vertex (e1) at (-1.5, 0) ;
  \vertex (e2) at (-1.5,-2) ;
  \vertex[dot] (v1) at (0,-0.125) {};
    \vertex[dot] (v2) at (0,-1.875) {};
  \vertex (g1) at (1.5, 0);
  \vertex (g2) at (1.5,-2);
  \vertex[dot] (l1) at (0,-0.5) {};
  \vertex[dot] (l2) at (0,-1.5) {};
  \diagram* {
    (e1) -- [fermion] (v1) --[fermion] (v2) --[fermion] (e2),
    (v1) --[photon] (g1),
    (v2) --[photon](g2),
    (l1) --[photon, half left,edge label = $\gamma$] (l2),
  };
\end{feynman}
\end{tikzpicture}& 
 \begin{tikzpicture}
  \useasboundingbox (-1.7, -2) rectangle (1.7, 0.5);
\begin{feynman}[baseline=v0.base,small]
  \vertex (e1) at (-1.5, 0) ;
  \vertex (e2) at (-1.5,-2);
    \vertex[dot] (v2) at (0,-1.875) {};
  \vertex (g1) at (1.5, 0);
  \vertex (g2) at (1.5,-2);
  \vertex[dot] (l1) at (-0.65,-0.125) {};
  \vertex[dot] (v1) at (0.65,-0.125) {};
  \vertex[dot] (l2) at (0,-1.125) {};
  \diagram* {
    (e1) -- [fermion] (l1)--[fermion](v1)
    --[fermion] (l2) --[fermion](v2) --[fermion,] (e2),
    (v1) --[photon] (g1),
    (v2) --[photon](g2),
    (l1) --[photon, edge label'=$\gamma$] (l2),
  };
\end{feynman}
\end{tikzpicture}&
\begin{tikzpicture}
\useasboundingbox (-1.7, -2) rectangle (1.7, 0.5);
\begin{feynman}[baseline=v0.base,small]
  \vertex (e1) at (-1.5, 0) ;
  \vertex (e2) at (-1.5,-2);
  \vertex[dot] (l1) at (-0.75,-0.25) {};
  \vertex[dot] (l2) at (-0.75,-1.75) {};
  \vertex[dot] (v1) at (0.75,-0.25){};
  \vertex[dot] (v2) at (0.75,-1.75){};
  \vertex (g1)  at (1.5, 0);
  \vertex (g2) at (1.5,-2);
  \diagram* {
    (e1) -- [fermion]  (l1) --[fermion](v1) --[fermion] (v2) --[fermion] (l2) --[fermion] (e2),
    (v1) --[photon] (g1),
    (v2) --[photon](g2),
    (l1) --[photon, edge label'=$\gamma$] (l2),
  };
\end{feynman}
\end{tikzpicture}&
\begin{tikzpicture}
  \useasboundingbox (-1.7, -2) rectangle (1.7, 0.5);
  \begin{feynman}[baseline=-1,small]
  \vertex (e1) at (-1.5, -0.25);
  \vertex (e2) at (-1.5, -2);
  \vertex[dot] (v1) at (-0.75, -0.375) {};
  \vertex[dot] (v2) at (0, -1.875) {};
  \vertex (g1) at (0.5, 0) {$\gamma$};
  \vertex (g2) at (1.5, -2);
  \vertex[dot] (l1) at (0, -0.5) {};
  \vertex (l2) at (1.5, -0.25);
  \diagram* {
    (e1) -- [fermion] (v1) --[fermion] (l1) --[fermion] (v2) --[fermion] (e2),
    (v1) --[photon, momentum=$k$] (g1),
    (v2) --[photon] (g2),
    (l1) --[photon] (l2),
  };
  \end{feynman}
\end{tikzpicture} 
\end{tabular}
\caption{Diagrams contributing to $e^+e^-\to\gamma\gamma$ in $d=4$ QED up to NLO. Only the $t$-channel is shown, the swapping of the two photons for the $u$-channel is intended, as well as attaching the real photon to both initial-state legs.}
\label{FIG:diags_QED}
\end{figure}
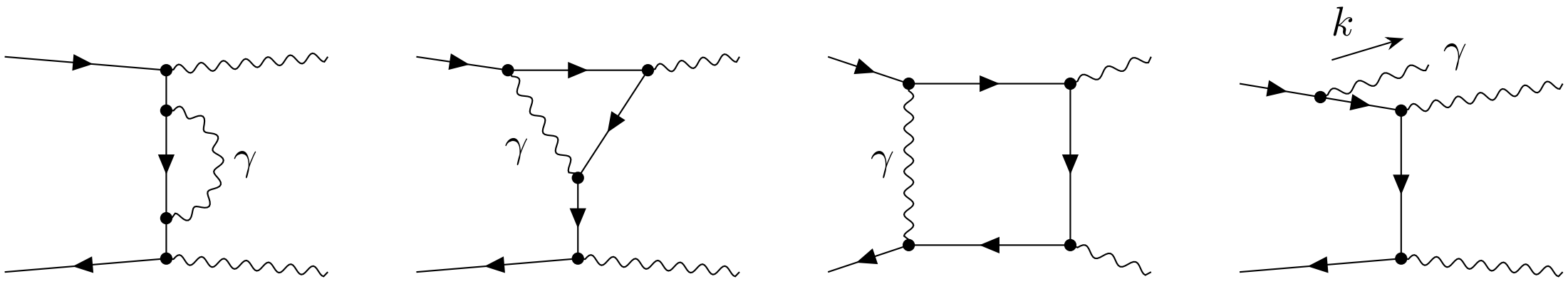

%% file: sections/FIG_QED_dim8.tex
\begin{figure}[h]
\centering
\begin{tabular}{cccc}
 \begin{tikzpicture}
  \useasboundingbox (-1.7, -2) rectangle (1.7, 0.5);\begin{feynman}[baseline==1,small]
  \vertex (e1) at (-1.5, 0) ;
  \vertex (e2) at (-1.5,-2);
  \vertex[dim8square] (v1) at (0.5,-1) {};
  \vertex (g1) at (1.5, 0);
  \vertex (g2) at (1.5,-2);
  \vertex[dot] (l1) at (-0.5,-0.125) {};
  \vertex[dot] (l2) at (-0.5,-1.875) {};
  \diagram* {
    (e1) -- [fermion] (l1) --[photon, edge label= $\gamma$] (l2) --[fermion] (e2),
    (v1) --[photon] (g1),
    (v1) --[photon](g2),
    (l1) --[fermion] (v1) --[fermion] (l2),
  };
\end{feynman}
\end{tikzpicture}& 
 \begin{tikzpicture}
  \useasboundingbox (-1.7, -2) rectangle (1.7, 0.5);
\begin{feynman}[baseline=v0.base,small]
  \vertex (e1) at (-1.5, 0) ;
  \vertex (e2) at (-1.5,-2);
    \vertex[dim8square] (v2) at (0,-1.5) {};
  \vertex (g1) at (1.5, 0);
  \vertex (g2) at (1.5,-2);
  \vertex[dot] (l1) at (-0.75,-0.25) {};
  \vertex[dot] (v1) at (0.75,-0.25) {};
  \diagram* {
    (e1) -- [fermion] (l1)--[fermion](v1) --[fermion](v2) --[fermion,] (e2),
    (v1) --[photon] (g1),
    (v2) --[photon](g2),
    (l1) --[photon, edge label'=$\gamma$] (v2),
  };
\end{feynman}
\end{tikzpicture}&
\begin{tikzpicture}
  \useasboundingbox (-1.7, -2) rectangle (1.7, 0.5);
  \begin{feynman}[baseline=-1,small]
  \vertex (e1) at (-1.5, 0);
  \vertex (e2) at (-1.5, -2);
  \vertex (q1) at (-0.75,-0.5);
  \vertex (q2) at (0.0,0);
  \vertex[dim8square] (v1) at (0, -1) {};
  \vertex (g1) at (1.5, 0);
  \vertex (g2) at (1.5, -2);
  \diagram* {
    (e1) -- [fermion] (v1) --[fermion] (e2),
    (v1) --[photon] (g1),
    (v1) --[photon] (g2),
    (q1) --[photon, edge label = $\gamma$] (q2),
  };
  \end{feynman}
\end{tikzpicture} &
\begin{tikzpicture}
  \useasboundingbox (-1.7, -2) rectangle (1.7, 0.5);
  \begin{feynman}[baseline=-1,small]
  \vertex (e1) at (-1.5, 0);
  \vertex (e2) at (-1.5, -2);
  \vertex[dim8square] (v1) at (0, -1) {};
  \vertex (g1) at (1.5, 0);
  \vertex (g2) at (1.5, -2);
  \vertex(q2) at( 1.5,-1);
  \diagram* {
    (e1) -- [fermion] (v1) --[fermion] (e2),
    (v1) --[photon] (g1),
    (v1) --[photon] (g2),
    (v1) --[photon,  edge label = $\gamma$] (q2),
  };
  \end{feynman}
\end{tikzpicture}
\end{tabular}
\caption{Virtual (first two) and real (latter two) diagrams involving dimension-eight vertices in QED.}
\label{FIG:diags_QED_dim8}
\end{figure}
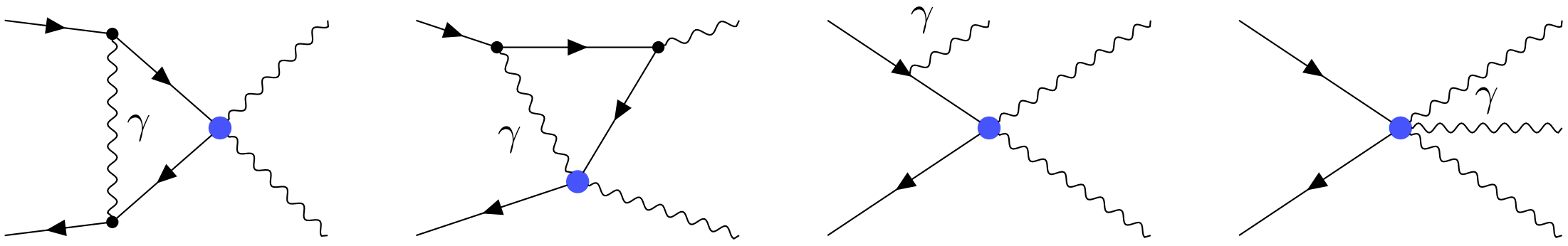

%% file: sections/renormalisation.tex
In this Section, we describe the renormalisation procedure used to eliminate ultraviolet (UV) divergences in the SMEFT, which arise from the calculation of virtual amplitudes. The renormalisation allows to reabsorb UV divergences in finite counterterms for the fields and couplings of the SM, shifted by the EFT, as well as for the Wilson Coefficients of effective operators. In our input scheme, the parameters $\{\alpha,M_Z,M_W\}$ are also well-defined physical quantities, that can be used to fix the renormalisation point by requiring that such observables have the same physical meaning at any order in the perturbation theory: this defines the on-shell (OS) renormalisation scheme.  On the other hand, WCs are just effective parameters and cannot be directly related to physical observables: in this case, the appropriate choice is the $\overline{\rm MS}$ scheme, in which just UV poles and constants are removed by counterterms. Hence, we will use a mixed OS-$\overline{\rm MS}$ renormalisation scheme, as done for example in~\cite{Cullen:2019nnr,Asteriadis:2024xts,Bellafronte:2026mhp}.

At NLO, the fields and couplings appearing in the LO amplitude should be interpreted as the bare ones, so that the amplitude splits into the renormalised and counterterm (CT) ones
\begin{equation}
    \Amp_{0}^{(d,0)}\to \Amp^{(d,0)}+ \delta \Amp^{(d,1)}\,,
\end{equation}
where the subscript $0$ indicates bare quantities. The amplitude $\delta \Amp^{(d,1)} $ has the same form of the tree-level one, with the interaction vertices replaced by their counterterms, therefore being a correction of one order higher. In order to calculate the process at $\order{\alpha^3}$, it is sufficient to renormalise only quantities appearing already at the LO, $i.e.$ the electric charge, the photon and electron fields and the dimension-eight WCs. In addition, we should also consider the $\gamma-Z$ mixing entering the QED vertex at NLO by writing down also the bare $Z$ boson field. We can write the following relations by means of multiplicative renormalisation that relates the bare and renormalised quantities with a $\delta Z_I\ll1$ perturbative factor that reabsorbs divergences, closely following the approach of~\cite{Denner:1991kt}
\begin{equation}
\begin{aligned}
        A_0^\mu &= \left(1+\frac{1}{2}\delta Z_{AA}\right)A^\mu +\frac{1}{2}\delta Z_{AZ}Z^\mu\,,\\
         Z_0^\mu &= \left(1+\frac{1}{2}\delta Z_{ZZ}\right)Z^\mu +\frac{1}{2}\delta Z_{ZA}A^\mu\,,\\
       e_{\chi,0}&=\left(1+\frac{1}{2}\delta Z^e_\chi\right)e_\chi \,,\\
       \bar e_0 &=(1+\delta Z_e)\, \bar e\,,\\
       \bar C^{(8)}_{i,0}&=\bar C_i^{(8)}+\delta\bar C_i^{(8)}\,,
\end{aligned}
\label{EQ:Bare}
\end{equation}
where the renormalisation constants have been expanded at NLO $Z_I=1+\delta Z_I$, $\delta Z_I$ being an $\order{\alpha}$ quantity.
Due to the presence of effective operators, we can split the counterterms as
\begin{equation}
    \delta Z_I =\delta Z _I^{(4)}+\frac{1}{\Lambda^2}\delta Z _I^{(6)}+\frac{1}{\Lambda^4}\delta Z _I^{(8)}\,,
\end{equation}
where the $d$-dimensional part receives contribution by the corresponding self energy. 
\subsection{Fields}
In order to renormalise the electron and photon fields, we have to consider the renormalised two-point 1PI in terms of the unrenormalised self energies and counterterms. Due to the one-loop mixing, we also have to consider the mixed self energies of a photon going into a $Z$ boson. The expressions of the 1PI are
\begin{align}
\hspace{-5mm}    \hat{\Gamma}_{\mu\nu}^{AA}(k) &= -i g_{\mu\nu}k^2-i\left(g_{\mu\nu}-\frac{k_\mu k_\nu}{k^2}\right)\left( \Sigma_{T,0}^{AA}(k^2)+k^2\delta Z_{AA}\right)+ \hat\Gamma_{L,\mu\nu}^{AA}(k) \,,\\
\hspace{-5mm}    \hat{\Gamma}_{\mu\nu}^{AZ}(k) &= -i\left(g_{\mu\nu}-\frac{k_\mu k_\nu}{k^2}\right)\left(\Sigma_{T,0}^{AZ}(k^2)+k^2 \frac{1}{2}\delta Z_{AZ}+(k^2-M_Z^2)\frac{1}{2}\delta Z_{ZA}\right)+\hat \Gamma_{L,\mu\nu}^{AZ}(k)\,,\\
 \hspace{-5mm}  \hat\Gamma^e (p) &= i(\slashed{p}-m_e) + i\sum_{\chi = L,R}\left[\slashed{p}\,P_\chi \, \Sigma^e_{\chi,0}(p^2) + m_e P_\chi \,\Sigma_{S,0}^e+ \delta Z^e_\chi (\slashed{p}-m_e)P_\chi \right]-\delta  m_e\,,
\end{align}
where we do not explicit the longitudinal part of gauge bosons two-point functions as they do not play a role. The OS renormalisation conditions require that the zero of the renormalised 1PI is on the mass shell of the corresponding particles, and that the $\gamma-Z$ mixing vanishes at $k^2=0,M_Z^2$.

Hence, we find the following relations for the fields counterterms 
\begin{align}
   \delta Z_{AA}&= -\pdv{\Sigma_{T,0}^{AA}(k^2)}{k^2}\biggr|_{k^2=0}\,,\quad\qquad \delta Z_{ZA}= 2\frac{\Sigma_{T,0}^{AZ}(0)}{M_Z^2}\,,\\
   \delta Z_{\chi}^e &= -\Re\Sigma^e_{\chi,0}(m_e^2)-m_e^2 \pdv{}{p^2}\Re \left[\Sigma_{\chi,0}^e(p^2)+\Sigma_{\chi',0}^e(p^2)+2\Sigma_{S,0}^e(p^2)\right]_{p^2=m_e^2}\,,\\
   \delta m_e &= \frac{m_e}{2}\left(\Sigma_{L,0}^e(m_e^2)+\Sigma_{R,0}^e(m_e^2)+2\Sigma_{S,0}^e(m_e^2)\right)\,,
\end{align}
where the electron mass counterterms vanishes in the massless limit, and the field counterterms receives contributions only from the chiral part of the self energy. We will use the massive counterterms only in the QED part, while keeping $m_e\to 0$ in the NLO dimension-six renormalisation. 
Each bare self energy can be diagrammatically expanded in terms of the SM and EFT ones as follows
    \begin{align}
        \Sigma^{AA}(k^2)& =
        \begin{gathered}
        \begin{tikzpicture}
  \useasboundingbox (-1.2, -0.85) rectangle (1.2, 1);\begin{feynman}[baseline==1,small]
 \vertex(v1) at (-1,0);
 \vertex(v2) at(1,0);
 \vertex[dot] (l1) at (-0.4,0) {};
 \vertex[dot](l2) at (0.4,0){};
  \diagram* {
    (v1) --[photon] (l1);
    (l2) --[photon] (v2);
    (l1) --[fermion,half left,looseness=1.70,edge label = $f_i$] (l2)  --[fermion,half left,looseness=1.7,edge label = $\bar f_i$] (l1);
  };
\end{feynman}
\end{tikzpicture} 
        \end{gathered}
        +
      \begin{gathered}
        \begin{tikzpicture}
  \useasboundingbox (-1.2, -0.85) rectangle (1.2, 1);\begin{feynman}[baseline==1,small]
 \vertex(v1) at (-1,0);
 \vertex(v2) at(1,0);
 \vertex[dot] (l1) at (-0.4,0){};
 \vertex[dot] (l2) at (0.4,0){};
  \diagram* {
    (v1) --[photon] (l1);
    (l2) --[photon] (v2);
    (l1) --[photon,half left,looseness=1.7,edge label = $W^\pm/Z/\gamma$] (l2)  --[photon,looseness=1.7,half left,edge label = $W^\pm/G^\pm$] (l1);
  };
\end{feynman}
\end{tikzpicture} 
        \end{gathered}
        +
          \begin{gathered}
        \begin{tikzpicture}
  \useasboundingbox (-1.2, -0.85) rectangle (1.2, 1);\begin{feynman}[baseline==1,small]
 \vertex(v1) at (-1,0);
 \vertex(v2) at(1,0);
 \vertex(l1) at (0,0);
  \draw[scalar] (l1) ++(0,0.4) circle (0.4cm);
  \diagram* {
    (v1) --[photon] (l1)--[photon] (v2);
  };
  \node[dim6] at (l1) {};
  \node at ($(l1)+(0,1.15)$) {$G^\pm$};
\end{feynman}
\end{tikzpicture} 
        \end{gathered}
        +
                \begin{gathered}
        \begin{tikzpicture}
  \useasboundingbox (-1.2, -0.85) rectangle (1.2, 1);\begin{feynman}[baseline==1,small]
 \vertex(v1) at (-1,0);
 \vertex(v2) at(1,0);
 \vertex(l1) at (0,0);
  \draw[photon] (l1) ++(0,0.4) circle (0.4cm);
  \diagram* {
    (v1) --[photon] (l1)--[photon] (v2);
  };
  \node[dim6] at (l1) {};
  \node at ($(l1)+(0,1.15)$) {$W^\pm$};
\end{feynman}
\end{tikzpicture} 
        \end{gathered}
        +
             \begin{gathered}
        \begin{tikzpicture}
  \useasboundingbox (-1.2, -0.85) rectangle (1.2, 1);\begin{feynman}[baseline==1,small]
 \vertex(v1) at (-1,0);
 \vertex(v2) at(1,0);
 \vertex(l1) at (0,0);
  \draw[fermion] (l1) ++(0,0.4) circle (0.4cm);
  \diagram* {
    (v1) --[photon] (l1)--[photon] (v2);
  };
  \node[dim8square] at (l1) {};
  \node at ($(l1)+(0,1.15)$) {$f_i$};
\end{feynman}
\end{tikzpicture} 
        \end{gathered}\\
        \Sigma^{AZ}(k^2) &=
        \begin{gathered}
        \begin{tikzpicture}
  \useasboundingbox (-1.2, -0.85) rectangle (1.2, 1);\begin{feynman}[baseline==1,small]
 \vertex(v1) at (-1,0);
 \vertex(v2) at(1,0);
 \vertex[dot](l1) at (-0.4,0){};
 \vertex[dot](l2) at (0.4,0){};
  \diagram* {
    (v1) --[photon,edge label=$\gamma$] (l1);
    (l2) --[photon,edge label=$Z$] (v2);
    (l1) --[fermion,half left,looseness=1.7,edge label = $f_i$] (l2)  --[fermion,half left,looseness=1.7,edge label = $\bar f_i$] (l1);
  };
\end{feynman}
\end{tikzpicture} 
        \end{gathered}
        +
      \begin{gathered}
        \begin{tikzpicture}
  \useasboundingbox (-1.2, -0.85) rectangle (1.2, 1);\begin{feynman}[baseline==1,small]
 \vertex(v1) at (-1,0);
 \vertex(v2) at(1,0);
 \vertex[dot] (l1) at (-0.4,0) {};
 \vertex[dot] (l2) at (0.4,0) {};
  \diagram* {
    (v1) --[photon] (l1);
    (l2) --[photon] (v2);
    (l1) --[photon,half left,edge label = $W^\pm/G^\pm$] (l2)  --[photon,half left,edge label = $W^\pm/G^\pm$] (l1);
  };
\end{feynman}
\end{tikzpicture} 
        \end{gathered}
        +
          \begin{gathered}
        \begin{tikzpicture}
  \useasboundingbox (-1.2, -0.85) rectangle (1.2, 1);\begin{feynman}[baseline==1,small]
 \vertex(v1) at (-1,0);
 \vertex(v2) at(1,0);
 \vertex(l1) at (0,0);
  \draw[scalar] (l1) ++(0,0.4) circle (0.4cm);
  \diagram* {
    (v1) --[photon] (l1)--[photon] (v2);
  };
  \node[dim6] at (l1) {};
  \node at ($(l1)+(0,1.15)$) {$G^\pm$};
\end{feynman}
\end{tikzpicture} 
        \end{gathered}
        +
                \begin{gathered}
        \begin{tikzpicture}
  \useasboundingbox (-1.2, -0.85) rectangle (1.2, 1);\begin{feynman}[baseline==1,small]
 \vertex(v1) at (-1,0);
 \vertex(v2) at(1,0);
 \vertex(l1) at (0,0);
  \draw[photon] (l1) ++(0,0.4) circle (0.4cm);
  \diagram* {
    (v1) --[photon] (l1)--[photon] (v2);
  };
  \node[dim6] at (l1) {};
  \node at ($(l1)+(0,1.15)$) {$W^\pm$};
\end{feynman}
\end{tikzpicture} 
        \end{gathered}\\
        \Sigma_e(k^2) &=
        \begin{gathered}
        \begin{tikzpicture}
  \useasboundingbox (-1.2, -0.85) rectangle (1.2, 1);
  \begin{feynman}[baseline==1,small]
 \vertex(v1) at (-1,0);
 \vertex(v2) at(1,0);
 \vertex[dot] (l1) at (-0.5,0) {};
 \vertex[dot] (l2) at (0.5,0) {};
  \diagram* {
    (v1) --[fermion] (l1) --[fermion,edge label'=$(\nu)$] (l2) --[fermion] (v2);
    (l1) --[photon,half left,edge label = $\gamma/Z/(W)$] (l2);
  };
\end{feynman}
\end{tikzpicture} 
        \end{gathered}
        +
        \begin{gathered}
        \begin{tikzpicture}
  \useasboundingbox (-1.2, -0.85) rectangle (1.2, 1);
  \begin{feynman}[baseline==1,small]
 \vertex(v1) at (-1,0);
 \vertex(v2) at(1,0);
 \vertex[dot] (l1) at (-0.5,0) {};
 \vertex[dot] (l2) at (0.5,0) {};
  \diagram* {
    (v1) --[fermion] (l1) --[fermion,edge label'=$(\nu)$] (l2) --[fermion] (v2);
    (l1) --[scalar,half left,edge label = $G^0(G^\pm)$] (l2);
  };
\end{feynman}
\end{tikzpicture} 
        \end{gathered}
        +
          \begin{gathered}
        \begin{tikzpicture}
  \useasboundingbox (-1.2, -0.85) rectangle (1.2, 1);
  \begin{feynman}[baseline==1,small]
 \vertex(v1) at (-1,0);
 \vertex[dot](v2) at(1,0) {};
 \vertex[dot] (l1) at (0,0){};
  \draw[scalar] (l1) ++(0,0.4) circle (0.4cm);
  \diagram* {
    (v1) --[fermion] (l1)--[fermion] (v2);
  };
  \node[dim6] at (l1) {};
  \node at ($(l1)+(0,1.15)$) {$G^\pm$};
\end{feynman}
\end{tikzpicture} 
        \end{gathered}
        +
                \begin{gathered}
        \begin{tikzpicture}
  \useasboundingbox (-1.2, -0.85) rectangle (1.2, 1);
  \begin{feynman}[baseline==1,small]
 \vertex(v1) at (-1,0);
 \vertex(v2) at(1,0);
 \vertex(l1) at (0,0);
  \draw[photon] (l1) ++(0,0.4) circle (0.4cm);
  \diagram* {
    (v1) --[fermion] (l1)--[fermion] (v2);
  };
  \node[dim6] at (l1) {};
  \node at ($(l1)+(0,1.15)$) {$W^\pm$};
\end{feynman}
\end{tikzpicture} 
        \end{gathered}
        +
             \begin{gathered}
        \begin{tikzpicture}
  \useasboundingbox (-1.2, -0.85) rectangle (1.2, 1);
  \begin{feynman}[baseline==1,small]
 \vertex(v1) at (-1,0);
 \vertex(v2) at(1,0);
 \vertex(l1) at (0,0);
  \draw[photon] (l1) ++(0,0.4) circle (0.4cm);
  \diagram* {
    (v1) --[fermion] (l1)--[fermion] (v2);
  };
  \node[dim8square] at (l1) {};
  \node at ($(l1)+(0,1.15)$) {$\gamma$};
\end{feynman}
\end{tikzpicture} 
\label{EQ:el_self_energy_diags}
        \end{gathered}
    \end{align}
  In the massless limit, the CTs exactly factorise over the born amplitude, so that $\delta \Amp^{(d,1)}_{0}=(1+\delta Z_I)\Amp^{(d,0)}$ for each parameter $I$. 
\subsection{Electric charge}
 As in the SM, we require the electric charge in the SMEFT to be defined as the coupling of the Thomson scattering at all orders, $i.e.$ corrections to the $f\bar f\gamma$ vertex should vanish. This means that, writing the renormalised 3-point function as
\begin{equation}
    \Gamma^\mu_{\rm SMEFT}(p,p')=i\bar e \gamma^\mu \left[-Q_f + \, \mathcal{V}_{\rm SMEFT}(p,p')\right]_{p^2=p^{\prime 2}=m_e^2}=-i\bar e \gamma^\mu Q_f\,,
    \label{EQ:ren_vertex}
\end{equation}
the SMEFT vertex corrections $\mathcal{V}_{\rm SMEFT}(p,p')$ must vanish for on-shell fermions (where we take the limit $m_e\to0$ whenever possible) at zero momentum transfer. We can split $\mathcal{V}$ in the virtual corrections and counterterms $\mathcal{V}=V+\delta V$. As shown in Fig.~\ref{FIG:VERTEX}, the renormalised three-point function receives counterterms for the renormalisation of the charge, the external legs and also the $\gamma-Z$ mixing, as at NLO the virtual photon can convert into a $Z$ boson which couples to the fermions.
\input{sections/FIG_vertex}
The vertex counterterm $\delta V$ is found by substituting the expressions of the bare quantities of Eq.~\eqref{EQ:Bare} in the fermionic part of the SMEFT Lagrangian 
\begin{equation}
    \Lag_{f,\chi, 0}=i  \bar \psi_{\chi,0} \gamma_\mu \bar{D}_{{\rm EW},0}^\mu \psi_{\chi,0}
\end{equation}
and by collecting all counterterms that multiply the electromagnetic interaction $ \bar \psi_\chi \gamma^\mu A_\mu \psi_\chi$. We can then distinguish between the left- and right-handed vertex by inserting the projectors $\mathbbm{1}=P_L+P_R$ in Eq.~\eqref{EQ:ren_vertex}, obtaining, up to $\order{\Lambda^{-2}}$
\begin{equation}
V_\chi + \delta V_{\chi}=V_\chi -Q_f\left(\delta Z_e +\frac{1}{2}\delta Z_{AA}+\delta Z_{\chi}^f \right)+ \kappa_{\chi}^{(4)}\frac{1}{2}\delta Z_{ZA}+\frac{\kappa_{\chi}^{(6)}}{\Lambda^2}\frac{1}{2}\delta Z_{ZA}^{(4)}\,.
\label{EQ:vertex_counterterm}
\end{equation}
The couplings to the mixing can be split in a charge-dependent and -independent part as
\begin{equation}
    \kappa_\chi^{(d)}=Q_f  \kappa^{(d),Q_f} + \Delta \kappa_\chi^{(d)} \,,
\end{equation}
where the charge-dependent part is the same for $\chi = L,R$
\begin{equation}
    \kappa^{(4),Q_f}= \frac{\Delta M}{M_W} \,,\quad\qquad  \kappa^{(6),Q_f}=-\frac{\Delta M M_W}{4\pi \alpha}\bar C_{\phi D}\,,
\end{equation}
while the charge-independent contributions read
\begin{equation}
    \begin{alignedat}{1}
    \Delta  \kappa_L^{(4)}&= \frac{M_Z^2}{2M_W\Delta M }\,,\\
    \Delta \kappa_L^{(6)}&=\frac{M_W}{2\pi\alpha}\left[(\bar C_{\phi l}^{(1)}+\bar C_{\phi l}^{(3)})\Delta M+ \bar C_{\phi WB}M_W +\bar C_{\phi D}\frac{2M_W^2-M_Z^2}{4\Delta M}\right]\,,\\
       \Delta\kappa_R^{(4)}&=0\,,\\
    \Delta   \kappa_R^{(6)}&=\frac{\Delta M M_W}{2\pi\alpha}\bar C_{\phi e}\,,
    \end{alignedat}
\end{equation}
where we have defined $\Delta M=\sqrt{M_Z^2-M_W^2}$ as in~\cite{Dedes:2023zws},
We do not include the $\gamma-Z$ mixing beyond dimension six, as we include only photonic $d=8$ operators in our calculation.

Our goal is to find an expression of the electric charge renormalisation constant $\delta Z_e$ in terms of field counterterms, as to write the renormalised $f\bar f \gamma$ vertex in the SMEFT. In the SM, this is done by means of Ward identities (WI) connected with the $\mathrm{SU}(2)_L\times \mathrm{U}(1)_Y$ gauge invariance, as done in~\cite{Denner:1991kt}. As it was first noted in~\cite{Cullen:2019nnr}, a straightforward generalisation of the SM WI, by replacing SM couplings with EFT ones, would lead to an inconsistent result.

We can proceed by gauge-invariant subsets, first considering the QED (neutral currents behave exactly in the same way) and then charged-current virtual contributions. 
If we restrict only to virtual photonic contributions, $\delta Z_{ZA}=0$, as no $\gamma\gamma Z$ coupling exists, even in the EFT, due to $\mathrm{U}(1)_{em}$ gauge invariance. Moreover, the vertex correction obeys the WI 
\begin{equation}
\label{EQ:WI}
    V_\chi - Q_f \delta Z^f_\chi = 0\,.
\end{equation}In fact, in the SM the coefficient multiplying $\delta Z_{ZA}$ in the WI is proportional to $\kappa_R^{(4)}/Q_f$, which would lead to a charge-dependent WI if adding also $\Delta \kappa_R^{(6)}$ which is of course non physical. In order to show the correct result, we can separate the calculation in gauge-invariant subsets. In QED and NC, the $\gamma-Z$ mixing vanishes, as no virtual quanta of the $A$ and $Z$ fields can contribute to it and the fermionic virtual part vanishes. Moreover, the WI of Eq.~\eqref{EQ:WI} holds, so that we have
\begin{equation}
    \delta Z_e\bigr|_{\rm QED}= -\frac{1}{2}\delta Z_{AA}\,.
\end{equation}
This is true also for dimension-eight operators: the photonic contribution to $\Sigma_e$ vanishes, as the closed loop in the last diagram of Eq.~\eqref{EQ:el_self_energy_diags} is scaleless as well as the corresponding vertex correction is zero at vanishing momentum transfer. 

In the full EW model, the charged currents change the WI as they contribute to the $\gamma-Z$ mixing. We can isolate the charge-depending vertex correction as we did for $\kappa_\chi$, using the fact that $Q_f = Q_{f'}+2T_3$, where $f'$ is the isospin counterpart of the fermion $f$, and rewrite Eq.~\eqref{EQ:vertex_counterterm} as
\begin{equation}
    - Q_f\left(\delta Z_e + \frac{1}{2}\delta Z_{AA}+\delta Z_\chi - V_\chi^{Q_f} - \kappa^{Q_f}\frac{1}{2}\delta Z_{ZA}\right) + \Delta V_\chi + \Delta \kappa_\chi \frac{1}{2}\delta Z_{ZA}=0\,.
\end{equation}
We specify the above condition for $\chi = R$, noticing that the electron self energy identically vanishes, also in the EFT. Moreover, there is no dependency of the vertex correction on the electric charge through the isospin. The last piece has to vanish, as $\Delta^{(4)}_R=0$ and the vertex correction at dimension six has a right-handed contribution coming from diagrams in which the photon couples with a $W^\pm$ and a Goldstone $G^\mp$
\begin{equation}
\Delta V_{R}^{(6)}= - \left(\frac{M_W}{2\pi\alpha}C_{\phi e}\Delta M\right) \frac{1}{2}\delta Z_{ZA}^{(4)}\,,
\end{equation}
which we verified upon direct computation. Finally, the Ward Identity (WI) for the electric charge reads
\begin{equation}
    \delta Z_e = -\frac{1}{2}\delta Z_{AA} +\kappa^{Q_f}  \frac{1}{2}\delta Z_{ZA}=  -\frac{1}{2}\delta Z_{AA} +\frac{\Delta M}{M_W}\left(1-C_{\phi D}\frac{M_W^2}{4\pi\alpha}\right)\frac{1}{2}\delta Z_{ZA}\,,
    \label{EQ:WI_SMEFT}  
\end{equation}
which is valid for any $Q_f$.
This somewhat unsatisfactory result obtained by an explicit calculation is reconciled by a first-principles derivation using the approach of~\cite{Dittmaier:2021loa}, that finds the following relation, valid in any theory with a SSB pattern coherent with the SM,
\begin{equation}
    \delta Z_e = -\frac{1}{2}\delta Z_{AA} - \frac{1}{2}\sum_k\frac{R_{BZ_k}}{R_{BA}}\delta Z_{ZA}\,.
    \label{EQ:WI_Ditt}
\end{equation}
Applying this formula to the SMEFT, which has the same gauge group of the SM $G_{\rm SMEFT}=G_{\rm SM}$ but with shifted gauge couplings, is equivalent to take the ratio of the $R$ matrix elements of the $\gamma-Z$ rotation in Eq.~\eqref{EQ:ZArotation}
\begin{equation}
 -   \frac{R_{BZ}}{R_{BA}}=  \frac{\bar s_W + \frac{\epsilon }{2}\bar{c}_W  }{\bar{c}_W-\frac{\epsilon }{2}\bar{s}_W }= \kappa^{Q_f}\,,
\end{equation}
which, when plugged in Eq~\eqref{EQ:WI_Ditt} and expanded at $\order{\Lambda^{-2}}$, coincides with the expression of Eq.~\eqref{EQ:WI_SMEFT}. We stress that this relation is valid at all perturbative orders, in any $R_\xi$ gauge and at any order in the $\Lambda^{-n}$ expansions. This result is equivalently obtained by explicitly retaining the rotation matrix elements $R_{ij}$ in the SMEFT counterterm Lagrangian, for which the $Q_f$ proportional part reads
\begin{equation}
    \frac{\kappa^{Q_f}}{\bar e}= \frac{\kappa^{Q_f}}{\bar g' R_{BA}}=-\frac{R_{BZ}}{R_{BA}}\,.
\end{equation}
\subsection{Wilson coefficients}
We conclude this Section with the discussion of WCs renormalisation, which is carried out in the $\overline{\rm {MS}}$ scheme. In our computation, since we are only calculating QED corrections to the dimension-eight coefficients appearing at LO, it is sufficient to write
\begin{equation}
   \delta \bar C^{(8)}_i =   -\frac{1}{2}\left(\frac{\bar \mu^{2\epsilon_{\rm UV}}}{\epsilon_{\rm UV}}\right) \frac{\gamma_{i,\mathrm{QED}}^{(8)}}{16 \pi^2}\bar C_{i}^{(8)}\,,
\end{equation}
where the renormalisation scale absorbs the usual factors $\bar\mu^2=\mu^2 e^{\gamma_E}/(4\pi)$, and the anomalous QED dimension $\gamma_{i}^{(8),{\rm QED}}$ is obtained by calculating the UV poles of the NLO QED diagrams. Taking the generic form of the operator, we can write the renormalised dimension-8 Lagrangian after SSB as
\begin{equation}
  \delta \Lag_{e^2 \gamma^2 D,\chi}^{(8)}=  \frac{\bar C_{\chi,0}^{(8)}}{\Lambda^4}\left(\frac{\delta \bar C^{(8)}_{\chi}}{\bar C^{(8)}_{\chi}}+\delta Z_{\chi}^e+\delta Z_{AA}\right)Q^{(8)}_{e^2 \gamma^2 D,\chi}\,.
\end{equation}
Here, the electron wavefunction counterterm contains only the diagram with a virtual photon, as we are considering QED corrections only. On the other hand, we consider only fermionic contributions to the photon wavefunction counterterm, as we are not calculating the full EW corrections. With these assumptions, we can write the photon wavefunction renormalisation as 
\begin{equation}
    \delta Z_{AA}= -\frac{\alpha}{3\pi}\sum_{f\in \{\ell,q\}} Q_f^2 N_c\left[\frac{1}{\epsilon_{\rm UV}}-\gamma_E + \log {4\pi}-\log\frac{m_f^2}{\mu^2}\right]\,,
\end{equation}
where the sum runs over leptons $\ell=e,\mu,\tau$ and quarks $q=d,u,c,s,b,t$, while $N_c=3$ is the number of colours. For the light quarks, we use effective masses in order to reproduce the hadronic running $\Delta \alpha_{\rm had}^{(5)}(M_Z)$. Hence, the anomalous dimension for the WCs can be obtained by imposing that the sum of the UV poles of the unrenormalised umplitude and the counterterm ones vanish  
\begin{equation}
 \Amp^{(4,0)\dagger}   \left\{\Amp_{V,\chi}^{(8,1)}\Bigr|_{\rm UV}+ \left[\frac{\delta \bar C^{(8)}_{\chi}}{\bar C^{(8)}_{\chi}} + \delta Z_{\chi}^{e}+ \delta Z_{AA}\right]_{\rm UV} \Amp_{\chi}^{(8,0)}\right\}_{\rm QED}=0\,,
 \label{EQ:CTeq0}
\end{equation}
which is a gauge-invariant definition of $\delta \bar C^{(8)}_{i}$.
The UV poles are given by the following coefficients
\begin{equation}
   \delta_{{\rm QED},V,\chi}^{(8,1)}\biggr|_{\rm UV}=-\frac{7\alpha}{4\pi}\frac{1}{\epsilon_{\rm UV}}\,,\qquad \delta Z_{{\rm QED},\chi}^{e}\biggr|_{\rm UV}=-\frac{\alpha}{4 \pi}\frac{1}{\epsilon_{\rm UV}}\,, \qquad\delta Z_{{{\rm QED}},AA}\biggr|_{\rm UV}=-\frac{8}{3}\frac{\alpha}{ \pi}\frac{1}{\epsilon_{\rm UV}}\,,
\end{equation}
from which, isolating the UV part of Eq.~\eqref{EQ:CTeq0}, we can calculate the anomalous dimension as
\begin{equation}
\gamma^{(8)}_{\chi,\rm{QED}}= 32\pi^2\epsilon_{\rm UV}\left[ \delta_{V,\chi}^{(8,1)}+ \delta Z_{\chi}^{e}+\delta Z_{AA}\right]_{\rm QED, UV}=-\frac{32}{3}14\pi\alpha\,,
\end{equation}
which will therefore depend on the number of active fermion flavours in the photon wavefunction counterterm. Therefore, the WC counterterm is given by
\begin{equation}
       \delta \bar C^{(8)}_i =   \frac{14}{3}\left(\frac{\bar \mu^{2\epsilon_{\rm UV}}}{\epsilon_{\rm UV}}\right) \frac{\alpha}{\pi}\bar C_{i}^{(8)}\,.
\end{equation}

%% file: sections/FIG_vertex.tex
\begin{figure}[h]
\centering
\begin{tabular}{cccccc}
 \begin{tikzpicture}
  \useasboundingbox (-1, -2) rectangle (1, 0);\begin{feynman}[baseline==1,small]
  \vertex (e1) at (1.5, 0) ;
  \vertex (e2) at (1.5,-2);
  \vertex (v1) at (-1,-1);
  \vertex (g1) at (-1.5, 0);
  \vertex (g2) at (-1.5,-2);
  \vertex(l1) at (0.75,-0.25);
  \vertex(l2) at (0.75,-1.75);
  \vertex(l3) at (0,-1);
  \diagram* {
    (l1) --[fermion] (l3) --[fermion] (l2),
    (v1)--[photon] (l3),
  };
\end{feynman}
\end{tikzpicture} &
 \begin{tikzpicture}
  \useasboundingbox (-1, -2) rectangle (1, 0);\begin{feynman}[baseline==1,small]
  \vertex (e1) at (1.5, 0) ;
  \vertex (e2) at (1.5,-2);
  \vertex (v1) at (-1,-1);
  \vertex (g1) at (-1.5, 0);
  \vertex (g2) at (-1.5,-2);
  \vertex(l1) at (0.75,-0.25);
  \vertex(l2) at (0.75,-1.75);
  \vertex[blob](l3) at (0,-1) {};
  \diagram* {
    (l1) --[fermion] (l3) --[fermion] (l2),
    (v1)--[photon] (l3),
  };
\end{feynman}
\end{tikzpicture} &
 \begin{tikzpicture}
  \useasboundingbox (-1, -2) rectangle (1, 0);\begin{feynman}[baseline==1,small]
  \vertex (e1) at (1.5, 0) ;
  \vertex (e2) at (1.5,-2);
  \vertex (v1) at (-1,-1);
  \vertex (g1) at (-1.5, 0);
  \vertex (g2) at (-1.5,-2);
  \vertex(l1) at (0.75,-0.25);
  \vertex(l2) at (0.75,-1.75);
  \vertex[crossed dot] (l3) at (0,-1) {};
  \diagram* {
    (l1) --[fermion] (l3) --[fermion] (l2),
    (v1)--[photon] (l3),
  };
\end{feynman}
\end{tikzpicture} &
 \begin{tikzpicture}
  \useasboundingbox (-1, -2) rectangle (1, 0);\begin{feynman}[baseline==1,small]
  \vertex (e1) at (1.5, 0) ;
  \vertex (e2) at (1.5,-2);
  \vertex (v1) at (-1,-1);
  \vertex (g1) at (-1.5, 0);
  \vertex (g2) at (-1.5,-2);
  \vertex(l1) at (0.75,-0.25);
  \vertex(l2) at (0.75,-1.75);
  \vertex(l3) at (0,-1);
  \vertex[crossed dot](l4) at (-0.5,-1) {};
  \diagram* {
    (l1) --[fermion] (l3) --[fermion] (l2),
    (v1)--[photon] (l4) --[photon] (l3),
  };
\end{feynman}
\end{tikzpicture} &
\begin{tikzpicture}
  \useasboundingbox (-1, -2) rectangle (1, 0);\begin{feynman}[baseline==1,small]
  \vertex (e1) at (1.5, 0) ;
  \vertex (e2) at (1.5,-2);
  \vertex (v1) at (-1,-1);
  \vertex (g1) at (-1.5, 0);
  \vertex (g2) at (-1.5,-2);
  \vertex(l1) at (0.75,-0.25);
  \vertex(l2) at (0.75,-1.75);
  \vertex[crossed dot](l4) at (0.375,-0.625) {};
  \vertex(l3) at (0,-1);
  \diagram* {
    (l1) --[fermion] (l4),
    (l3) --[fermion] (l2),
    (l4) --[fermion] (l3),
    (v1)--[photon]  (l3),
  };
\end{feynman}
\end{tikzpicture} &
 \begin{tikzpicture}
  \useasboundingbox (-1, -2) rectangle (1, 0);\begin{feynman}[baseline==1,small]
  \vertex (e1) at (1.5, 0) ;
  \vertex (e2) at (1.5,-2);
  \vertex (v1) at (-1,-1);
  \vertex (g1) at (-1.5, 0);
  \vertex (g2) at (-1.5,-2);
  \vertex(l1) at (0.75,-0.25);
  \vertex(l2) at (0.75,-1.75);
  \vertex(l3) at (0,-1);
  \vertex[crossed dot](l4) at (-0.5,-1) {};
  \diagram* {
    (l1) --[fermion] (l3) --[fermion] (l2),
    (v1)--[photon,edge label=$\gamma$] (l4)--[photon,edge label = $Z$] (l3),
  };
\end{feynman}
\end{tikzpicture} \\[5pt]
$\displaystyle -Q_f$ & 
$\displaystyle + V$ & 
$\displaystyle -Q_f \delta Z_e$ & 
$\displaystyle -Q_f\frac{1}{2}\delta Z_{AA}$ & 
$\displaystyle -Q_f \delta Z_\chi^e$ & 
$\displaystyle + \kappa_\chi\frac{1}{2}\delta Z_{ZA}$ \\

\end{tabular}
\caption{Diagrammatic representation of the renormalised three-point function. Below each diagram, we write the contribution to $\Gamma^{\mu}_{\rm SMEFT}(p,p')$, where we have factored out the $i\bar e\gamma^\mu$ structure.}
\label{FIG:VERTEX}
\end{figure}

%% file: sections/numerical.tex
In this Section, we show the numerical impact of SMEFT NLO Electroweak corrections to diphoton production obtained with the Monte Carlo event generator \textsc{BabaYaga@NLO}, in which the calculation has been implemented. We first discuss the input parameters used in the simulations in Section~\ref{Sec:num_input}. In the following Section, we briefly discuss how we construct the $\chi^2$ to fit WCs. Numerical results for future colliders are presented in Sections~\ref{SEC:num_FCC} and ~\ref{SEC:num_ILC}, for the FCC-ee and LCF respectively.
\subsection{Input parameters}\label{Sec:num_input}
As stated in Sec.~\ref{SEC:EW}, we use as input parameters the electromagnetic coupling at zero momentum transfer, the $Z$ and $W$ masses and the fermion masses. We take all fermions to be massless, with the exception of the top quark and the electron, wherever $m_e$ is needed to regularise collinear divergences. The numerical values employed in the simulations are listed in the following
\begin{equation}
    \begin{aligned}
        \alpha(0)    &= 1/137.03599908\,,  & \qquad m_e    &= 0.511~{\rm MeV}\,, \\
        M_Z^{\rm exp} &= 91.1876~{\rm GeV} \,, & \qquad m_\mu  &= 105.658~{\rm MeV}\,,  \\
        M_W^{\rm exp} &= 80.362~{\rm GeV} \,, & \qquad m_\tau &= 1.7769~{\rm GeV} \,.
    \end{aligned}
\end{equation}
The following effective light-quark and top masses are used for the calculation of $\delta Z_{AA}(\mu^2)$, 
\begin{equation}
    \begin{alignedat}{2}
        m_u^{\rm eff}&=0.3~{\rm GeV}\,, \qquad &&m_d^{\rm eff}=0.3~{\rm GeV} \,,\\
        m_s^{\rm eff}&=0.45~{\rm GeV} \,, \qquad && m_c^{\rm eff}=1.5~{\rm{GeV}} \,,\\
         m_b^{\rm eff}&=4~{\rm GeV}\,,  \qquad &&m_t= 172.69~\rm{GeV} \,,
    \end{alignedat}
\end{equation}
so that the hadronic running calculated with such inputs $\Delta \alpha_{{\rm had}}^{(5),\rm eff}(M_Z)\approx 0.0276$ (see, for example, the definition in~\cite{Denner:1991kt}) is compatible with the value obtained via dispersion relations. A more refined treatment would require the introduction of the measured $\Delta \alpha_{{\rm had}}^{(5),\rm exp}(M_Z)$ in the renormalisation of dimension-eight operators: however, the difference with the effective masses approach would be beyond the aimed precision. In the rest of the calculation, all light quark masses are neglected. The renormalisation scale is set as $\mu^2=s$.

In the next Sections, we will study the sensitivity of the $e^+e^-\to\gamma\gamma$ process to effective operators at future colliders, focusing on luminosity measurements at FCC-ee and exploiting beam polarisations at future high-energy linear colliders. We checked that EFT operators are completely negligible in the BELLE-II setup, $i.e.$ in the acceptance of $\theta_{\rm CM}\in [37,143]^\circ$, $E_\gamma\geq 2~{\mathrm{GeV}}$. 
\subsection{Fitting strategy}
In order to study the sensitivity to EFT operators we will fix the absolute value of WCs to unity and the NP scale to a value such that the expansion parameter is small 
\begin{equation}
\left|\bar C_i^{(d)}\right|\left(\frac{\sqrt{s}}{\Lambda}\right)^{d-4} < 1\,.
\end{equation}
Specifically, we distinguish two New Physics scenarios depending on the c.o.m energy, namely
\begin{equation}
    \Lambda = \begin{cases}
        1~{\rm TeV } \qquad \sqrt{s}\in[85,370]~{\rm GeV}\\
        2~{\rm TeV}\qquad \sqrt{s} \in [500,1000]~{\rm GeV}\,.
    \end{cases}
\end{equation}
When we are interested in calculating bounds on Wilson Coefficients, we can either do an individual fit, $i.e.$ setting all others coefficients to zero, or combined, by varying simultaneously all coefficients. In order to do this, we construct a chi-squared variable over the differential bins in the scattering angle $\theta$, factoring out the $\bar C_i^{(d)}/\Lambda^{(d-4)}$ ratio, as follows
\begin{equation}
    \chi^2 = \frac{1}{\Lambda^{(d-4)}}\frac{1}{\Lambda^{d'-4}}\sum_{i,j}\sum_{\alpha,\beta} \bar{C}^{(d)}_i \,\bar K ^{(d)}_{i,\alpha}\,\Sigma_{\alpha\beta}^{-1}\,\bar K^{(d')}_{j,\beta} \,\bar{C}^{(d')}_j= \sum_{i,j}\bar{C}^{(d)}_i \,V_{ij}\,\bar{C}^{(d')}_j \,,
\end{equation}
where we define $\bar K_{i,\alpha}^{(d)}$ as the differential deviation due to the $i$-th coefficient in the $\alpha$-th angular bin, normalised to the full NLO EW in the SM
\begin{equation}
    \bar K_{i,\alpha}^{(d)} =\frac{\dd\sigma_i^{(d,1)}}{\dd \theta_\alpha} \left(\frac{\dd\sigma_{\mathrm{EW}}^{(4,\rm NLO)}}{\dd \theta_\alpha}\right)^{-1}\,.
\end{equation}
We choose to normalise to the full NLO EW cross section in the SM to better take into account the shape, mostly modified by QED corrections. We take the inverse of the covariance matrix as diagonal, redistributing the relative precision goal on the cross section $\delta_{\rm exp}$, which is given by the design reports of future colliders~\footnote{This is somehow equivalent to consider the integrated luminosity of future machines. However, we refer to the precision target as it is motivated by physics needs, and it is less design-dependent than the integrated luminosity. Moreover, this gives us a gauge of the error budget for NP contaminations.}, over all bin according to 
\begin{equation}
\Sigma_{\alpha\beta}^{-1}=\delta_{\alpha\beta}\,\delta^{-2}_{\beta,\rm exp}\,, \qquad \delta_{\beta,\mathrm{exp}} = \frac{\delta_{\mathrm{exp}}}{\sqrt{f_\beta}}\,, \qquad f_\beta = \frac{1}{\sigma_{\mathrm {EW}}^{(4,\mathrm{NLO})} }\frac{\dd\sigma_{\mathrm{EW}}^{(4,\rm NLO)}}{\dd \theta_\beta}\Delta \theta_\beta\,,
\label{EQ:err_Bin}
\end{equation} 
so that the total absolute error is correctly reproduced $\sigma^{-1}(\sum_\alpha \dd\sigma_\alpha^2 \delta_{\mathrm{exp}}^2 /f_\alpha)^{1/2}=\delta_{\rm exp}$. In the case of individual fits, we compute the 95\% confidence interval (CL) as
\begin{equation}
\left|\bar C_i\right|_\mathrm{ind}=\sqrt{ 3.84 (V_{ii})^{-1}}\quad (95\%\, \, \textrm{CL})\,.
 \label{EQ:individual_fit}
\end{equation}
We will also consider the 2D parameter variation, the allowed area when two WCs are varied and the others are set to zero
\begin{equation}
    \chi^2\left(\bar C_i,\bar C_j\right)= V_{ii} \bar C_i^2 + V_{jj} \bar C_j^2 + 2 V_{ij} \bar C_i \bar C_j\leq 5.99\quad (95\%\,\, \textrm{CL}) \,.
\end{equation} Finally, marginalised bounds are obtained by constraining a single WCs while minimising over the others, therefore the expression for each WC is given by
\begin{equation}
 \left|   \bar C_i\right|_{\mathrm{marg}} =\sqrt{3.84\left( V^{-1}\right)_{ii}}\quad (95\% \,\, \mathrm{CL})
\end{equation}
which is in general less stringent than the individual one, as $(V^{-1})_{ii} \geq 1/V_{ii}$.
\subsection{FCC-ee}\label{SEC:num_FCC}
The FCC-ee experiment at CERN~\cite{FCC:2025jtd,FCC:2025lpp,FCC:2025uan} is designed to run at energies ranging from the $M_Z$ to $2m_t$ with the aim to study with unprecedented precision the Electroweak and Higgs sectors of the SM, as well as the top quark properties. In this context, the $e^+e^-\to\gamma\gamma$ process can be measured with very high precision, reaching at $\sqrt{s}=M_Z$ an expected $2\times 10^{-5}$ relative error~\cite{Dam_2025}, in particular in the context of luminosity measurements. At the $WW$ threshold a relative precision of $10^{-4}$ on luminosity is required in order to minimise the error on the $W$ boson mass and width. Moreover, at $\sqrt{s}=240,365~\rm{GeV}$ the statistics would allow measurements with $10^{-4}$ and $10^{-3}$ precision respectively. Hence, FCC-ee offer the highest-ever precision in diphoton production measurements, allowing us to answer to two complementary questions: what is the level of contamination of EFT operators to the $\gamma\gamma$ cross section, given the present bounds on WCs, and at which level the effective interactions can be constrained, given the high precision at which the process will be measured. We can therefore define the FCC-ee Scenario according to Table~\ref{TAB:FCC_scenario}, where we require the photons to have a minimum energy in order to be tagged. We consider the minimum angle to be $20^\circ$, which is the usual fiducial reference acceptance, even if latest work suggests that also $\theta_{\rm min}=15^\circ$ could be experimentally feasible~\cite{Dam_2025}. 
\begin{table}[h]
    \centering
    \begin{tabular}{rccc}
\toprule
    $\sqrt{s}~ [\mathrm{GeV}]$   & $[\theta_{\rm min},\theta_{\rm max}]$ & $E_\gamma^{\rm min}$&$\delta \sigma$  \\
     \midrule
         91 & \multirow{4}{*}{[20,160]} & \multirow{4}{*}{$\frac{\sqrt{s}}{4}$} & $10^{-5}$ \\ 
         160 &  & & $10^{-4}$\\
         240 & & & $10^{-4}$\\
         365 & & & $10^{-3}$\\
         \bottomrule
     \end{tabular}
    \caption{Input values for energy, angular range and minimum photon energy for the FCC-ee scenario. The last column shows the precision on diphoton cross section measurements at each energy.}
    \label{TAB:FCC_scenario}
\end{table}
\subsubsection{Energy scan and angular distribution}
\begin{figure}[h]
    \centering
    \includegraphics[width=\linewidth]{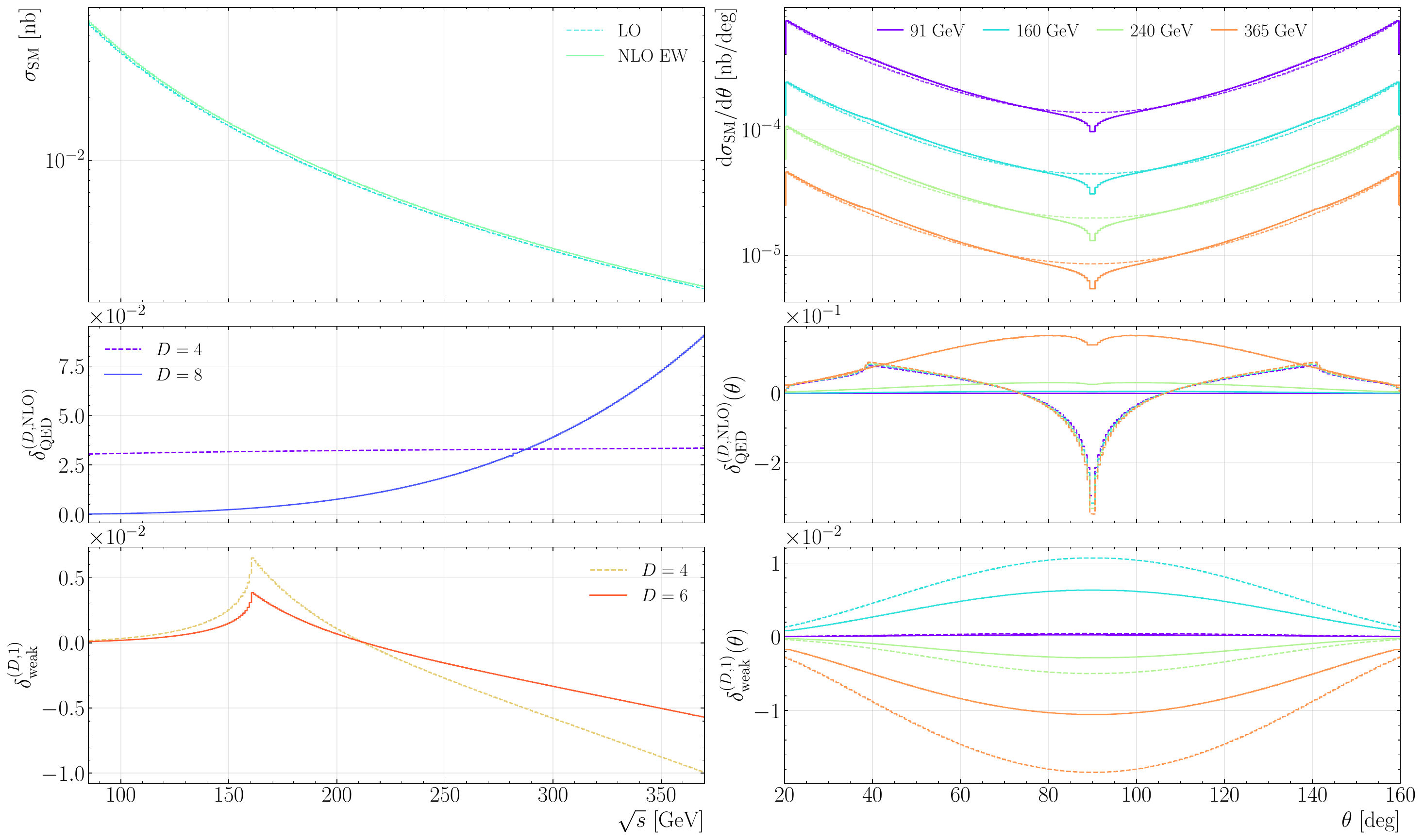}
    \caption{To the left, the integrated cross section in the FCC-ee energy range. In the upper panel, the absolute LO and NLO EW cross seections are shown. In the middle panel, the relative QED corrections for $d=4,8$. In the lower panel the weak corrections for $d=4,6$. In the right panels, the differential cross sections in the scattering angle of the most energetic  photon are shown.}
    \label{fig:FCC_SCAN}
\end{figure}

\begin{figure}
    \centering
    \includegraphics[width=\linewidth]{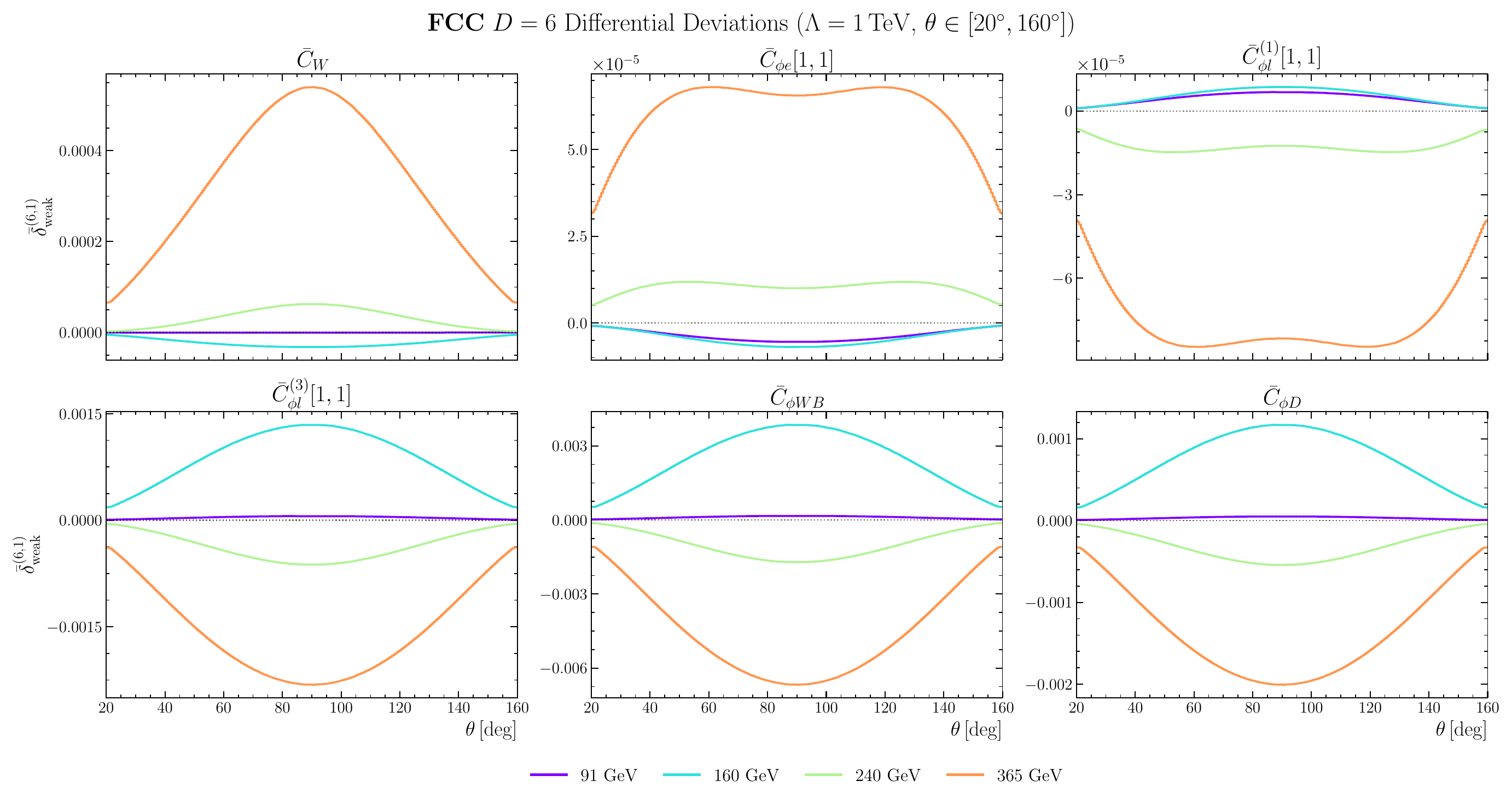}
    \caption{Differential contribution, normalised to the SM LO, of each dimension-six coefficient as a function of the scattering angle, for the four FCC-ee running c.m. energies.}
    \label{fig:D_6_diff}
\end{figure}

\begin{figure}
    \centering
    \includegraphics[width=0.7\linewidth]{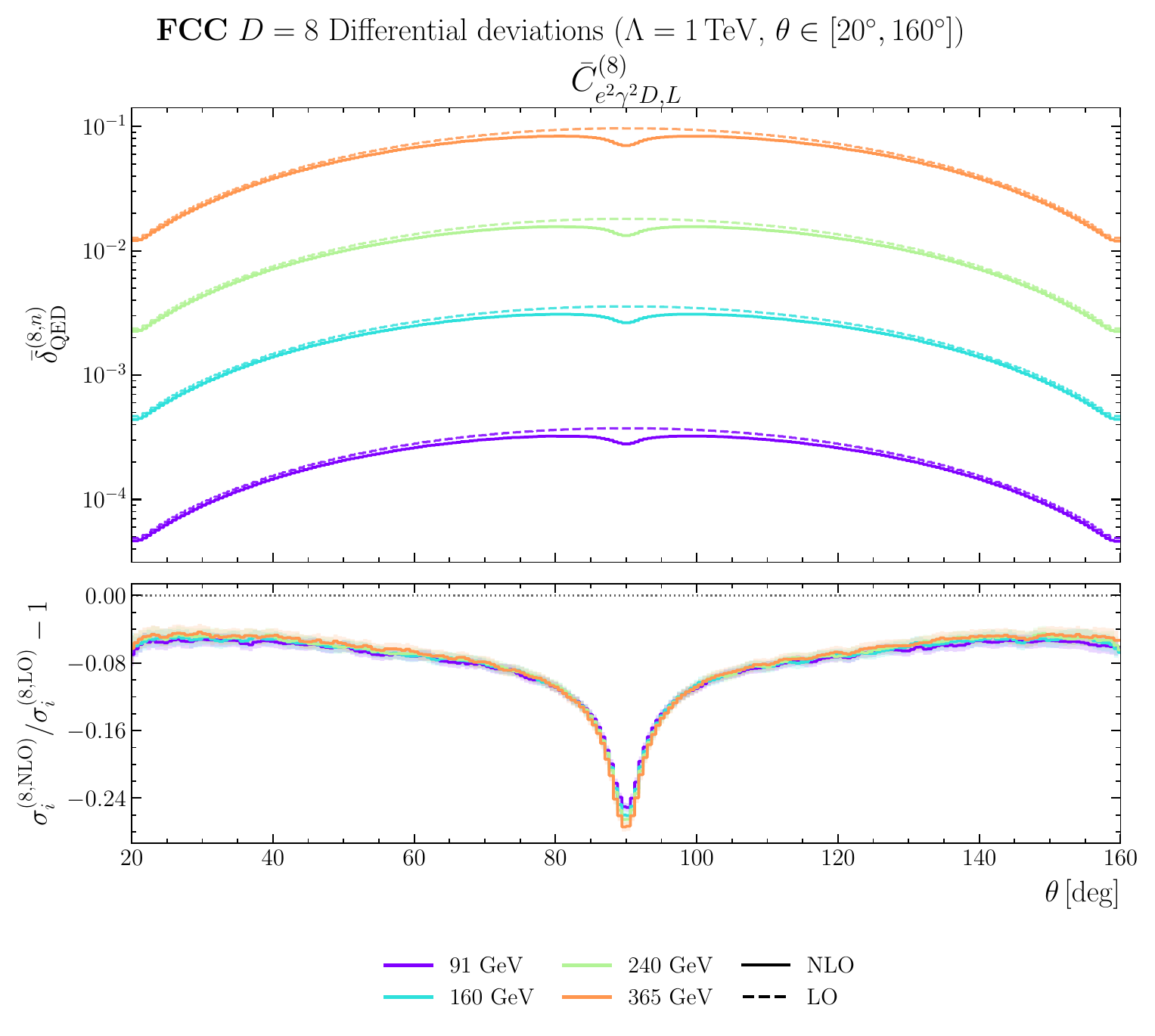}
    \caption{Differential deviations for $d=8$ effective operators. In the upper panel, we show the ratio between the EFT cross section and the SM LO, the solid line is the NLO while the dashed the LO. In the lower panel, the ratio between the dimension-eight contribution at NLO to the LO.}
    \label{fig:D_8_diff}
\end{figure}

We start discussing the energy dependence of the cross sections at different orders in the double $(d,n)$ expansion, in the energy range at which FCC-ee will likely operate, $\sqrt{s}=85~\rm{GeV}$ to $\sqrt{s}=370~\rm{GeV}$, where we included also the sub-peak runs necessary to the determination of $\alpha(M_Z)$~\cite{Janot:2015gjr,Riembau:2025ppc}. As we can see from the second panel on the left of Figure~\ref{fig:FCC_SCAN}, SM QED corrections are at the level of 3\% at the $Z$-peak, with a mild growth towards higher energies. On the other hand, NLO $d=8$ corrections in QED grow monotonically with energy, reaching the same level of SM ones for $\sqrt{s}=280~\rm{GeV}$. The lower-left panel shows the weak corrections, which grow until the $WW$ threshold and then drop: this can be easily understood as for $\sqrt{s}\geq 2M_W$ the correction develops Sudakov logarithms which are negative and, around $\sqrt{s}=210~\rm{GeV}$, win over the non-logarithmic part, resulting in negative weak corrections. The effective $d=6$ corrections, here assuming all WCs equal to one, behave  in the same way and are around a factor of 2 smaller than the SM ones. This behaviour is due to the fact that the bulk of the EFT contribution is given by shifts of the $Z$ and $W$ couplings, resulting in a deviation $\bar C_i v^2/\Lambda^2$, which is amplified by the presence of multiple WCs set to 1 and $\order{1}$ numerical factors in the Feynman rules. On the right panel of Figure~\ref{fig:FCC_SCAN} we show the differential distributions for each perturbative order. We notice that, conversely to the SM QED relative differential deviations which have almost the same size independently of the energy, $d=8$ QED corrections grow with energy, while being unchanged in shape, reaching the level of $20\%$ in the central region of the detector for $\sqrt{s}=365~\rm{GeV}$. Also at the differential level, weak corrections behave in the same way both in the SM and EFT, growing as $\sin^2\theta$ relative to the LO.
In Table~\ref{tab:xsec_sum_FCC} we give the integrated cross sections at NLO, so that the total cross section can be obtained by the sum of every piece.
\begin{table}[htbp]
\centering
\begin{tabular}{rrrrrrr}
\toprule
$\sqrt{s}$ [GeV] & $\sigma_{\rm QED}^{(4,\mathrm{NLO})}$ & $\sigma_{\mathrm{weak}}^{(4,1)}$ & $\sigma_{\mathrm{weak}}^{(6,1)}$ & $\sigma_{\mathrm{QED}}^{(8,\mathrm{NLO})}$ \\
\midrule
91 & $4.10 \times 10^{-2}$ & $9.13 \times 10^{-6}$ & $5.40 \times 10^{-6}$ &  $1.31 \times 10^{-5}$ \\
160  & $1.33 \times 10^{-2}$ & $6.75 \times 10^{-5}$ & $3.99 \times 10^{-5}$& $4.06 \times 10^{-5}$ \\
240 & $5.91 \times 10^{-3}$ & $-1.18 \times 10^{-5}$ & $-6.67 \times 10^{-6}$  & $9.16 \times 10^{-5}$ \\
365 & $2.56 \times 10^{-3}$ & $-2.39 \times 10^{-5}$ & $-1.37 \times 10^{-5}$  & $2.12 \times 10^{-4}$ \\
\bottomrule
\end{tabular}
\caption{Integrated cross sections for FCC at $\Lambda = 1\;\mathrm{TeV}$ summing over all WCs set to one $\bar C_i=1$. For each row, summing over the columns give the total cross section at the desired $d$ and order. Cross sections given in nb.}
\label{tab:xsec_sum_FCC}
\end{table}
It is interesting also to see what is the differential distribution of each involved WC. In the case of $d=6$ contributions, shown in Figure~\ref{fig:D_6_diff}, we see that $\bar C_{\phi l}^{(3)}[1,1],\bar C_{\phi WB},\bar C_{\phi D}$ have almost the same exact shape but an overall factor. Therefore, we cannot expect to gain independent information about all three coefficients with differential measurements of this process, as their deviation will always be proportional. The same happens for $\bar C_{\phi e}[1,1]$ and $\bar C_{\phi l}^{(1)}[1,1]$, with a relative minus sign but same differential behaviour. The only coefficient which behaves slightly differently from the others, being more peaked around $\theta=\pi/2$,  is the triple gauge coupling $\bar C_W$. We expect therefore, that the $e^+e^-\to\gamma\gamma$ process can give independent information on at most 3 WCs.
The dimension-eight corrections are given by two coefficients which enter exactly in the same way in the cross section, therefore in Figure~\ref{fig:D_8_diff} we show only one of them. In the upper panel we show the differential cross section both at LO and NLO normalised to the SM tree level. In the lower panel, instead, we show the $K$ factor between the NLO and LO at $d=8$, showing that, as for standard QED corrections, the relative effect of photonic corrections is independent of  the energy and peaked at $\theta=\pi/2$, yielding a negative correction of $-22\%$ in this bin, comparable with the QED ones shown in the second panel to the right of Figure~\ref{fig:FCC_SCAN}.
\subsubsection{Sensitivity to WCs}
In this subsection, we show the sensitivity of the $e^+e^-\to\gamma\gamma$ process at FCC-ee, considering both single and two-dimensional parameters fits in the assumption of luminosity being measured with an alternative process, such as the SABS, for which NP contribution must have been constrained independently. With this assumption, we can use the differential and integrated cross sections for the $\gamma\gamma$ process to constrain WCs. 

\begin{figure}
    \centering
    \includegraphics[width=\linewidth]{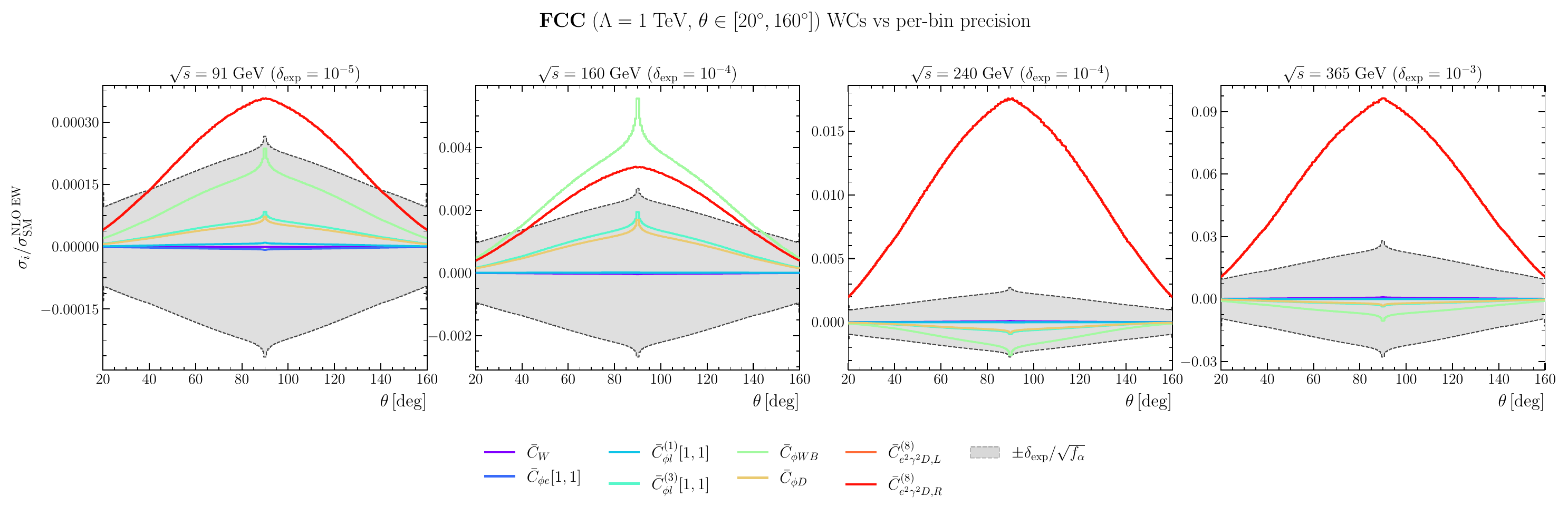}
    \caption{EFT operators relative deviation compared with the per-bin precision at FCC. The grey band represents the 1$\sigma$ error while coloured lines are the WCs contribution normalised to the NLO EW cross section in the SM.}
    \label{fig:WCsvsPrec}
\end{figure}

At first, we compare the expected experimental error, computed as in Eq.~\eqref{EQ:err_Bin}, with the relative differential deviation due to each WCs setting $|\bar C_i|=1$. From Figure~\ref{fig:WCsvsPrec}, we can directly see that WCs whose curves exceed the error band can be constrained at a level smaller than 1. We clearly see that the process is most sensitive to dimension-eight operators with the exception of $\sqrt{s}=160~\rm{GeV}$, at which the sensitivity to $\bar C_{\phi WB}$ is maximum. 

\begin{figure}[h]
    \centering
    \includegraphics[width=\linewidth]{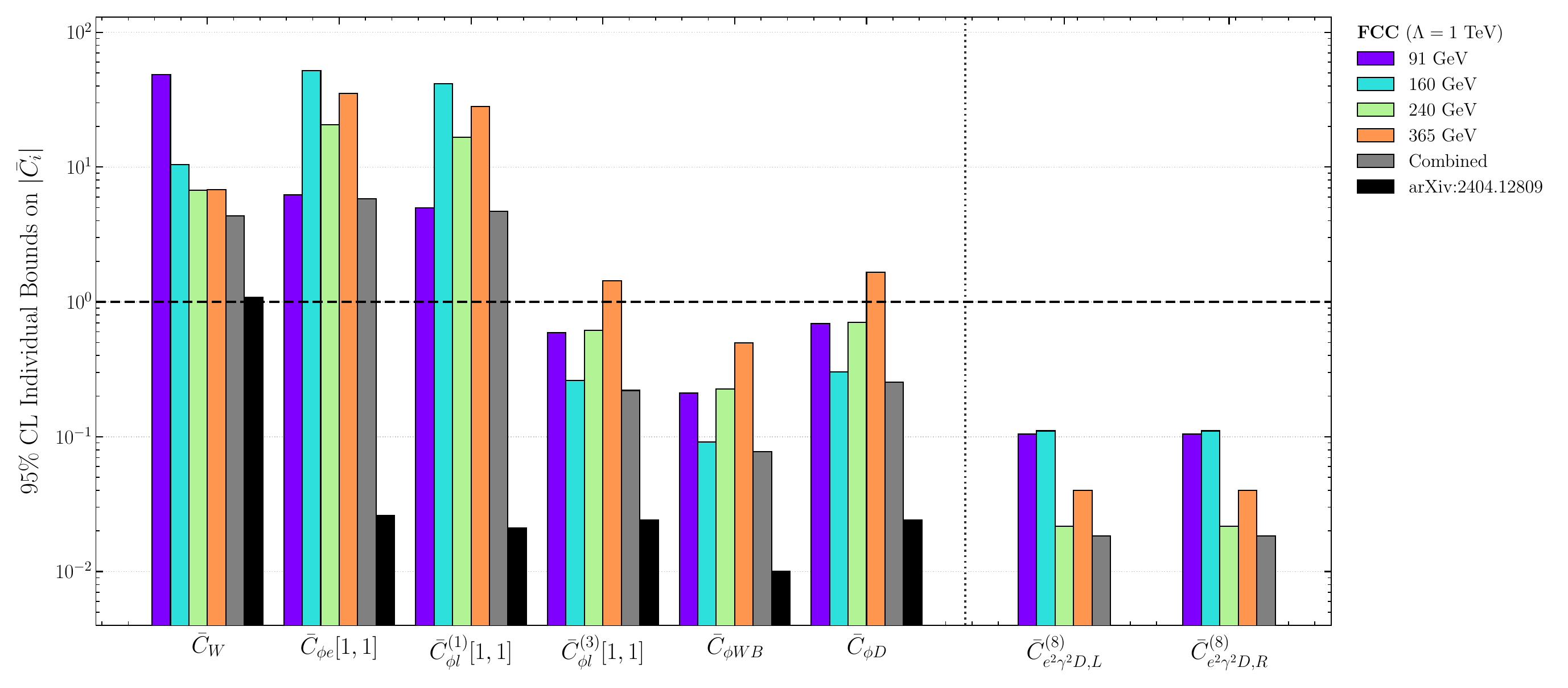}
    \caption{Individual bounds on the absolute value of WCs at 95\% CL in the hypothesis of a measurements at $\delta\sigma(\sqrt{s})$ precision, as in Table~\ref{TAB:FCC_scenario}. The grey bar is the combined bound obtained by all four runs, while the black bar shows the length of the $\order{\Lambda^{-2}}$ individual bound interval of Table 3.4 of Ref~\cite{Celada:2024mcf}.}
    \label{fig:FCC_single}
\end{figure}

In Figure~\ref{fig:FCC_single} the single-parameter fit, using the procedure of Eq.~\ref{EQ:individual_fit}, for each of the dimension six and eight coefficients is shown, varying the c.m. energy and expected precision as given in Tab.~\ref{TAB:FCC_scenario}. The results are obtained for unpolarised cross sections and compared to existing individual bounds taken from Ref.~\cite{Celada:2024mcf}\footnote{The bounds on WCs from the global fit of this reference are obtained in the $\{G_\mu,M_Z,M_W\}$ input scheme. Therefore, they do not compare directly to our bounds, as in~\cite{Celada:2024mcf} some coefficients -- such as $C_{\phi l}^{(3)}[1,1]$ -- appear everywhere in theoretical predictions as shift of $G_\mu$. The differences in a would-be $\{\alpha,M_Z,M_W\}$ global fit are expected to be small for a large enough number of observables, while individual bounds can have $\order{1}$ differences.}. 
As expected, bounds on coefficients modifying EW input parameters are most constrained $\bar C_{\phi WB},\bar C_{\phi D},\bar C_{\phi l}^{(3)}[1,1]$. The right-handed NC coefficient $\bar C_{\phi e}[1,1]$ and the triple gauge couplings $\bar C_W$ are not constrained under the unity, manifesting the lower sensitivity of $\gamma\gamma$ to such interactions.  Bounds obtained on dimension-eight WCs are very stringent, due to their energy dependence. The most constraining run in this case is given by the run at $\sqrt{s}=240~\rm{GeV}$, due to the high expected precision $\delta_{\mathrm{exp}}=10^{-4}$ as well as the dependence $\frac{1}{4\pi\alpha}(240/1000)^4\simeq 3\times 10^{-2}$.
\begin{figure}[ht]
    \centering
    \includegraphics[width=\linewidth]{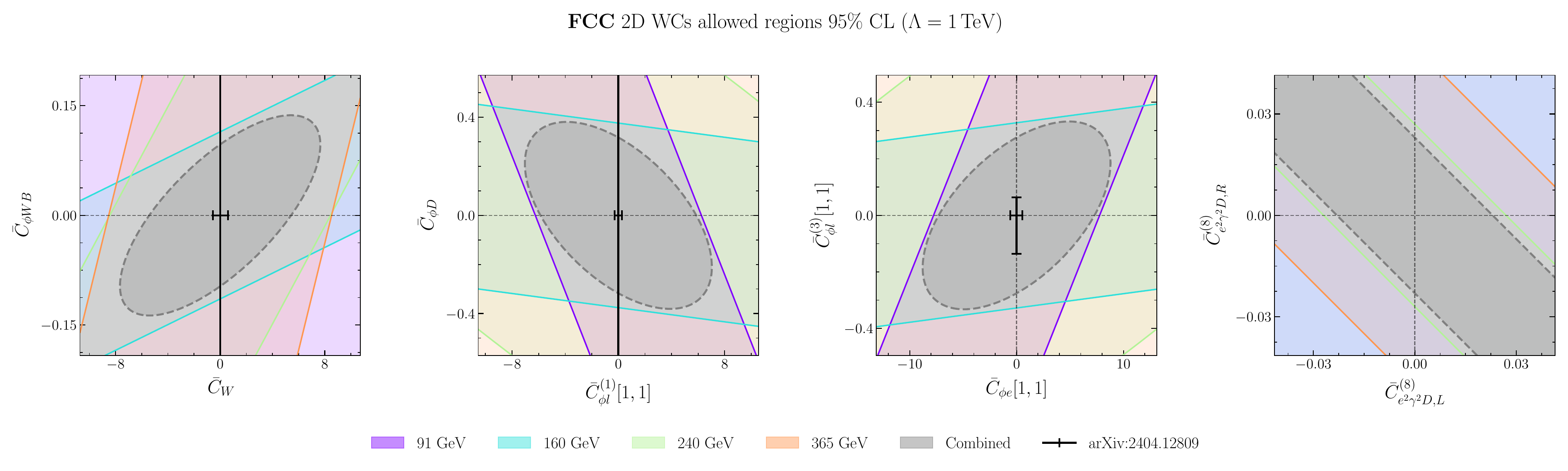}
    \caption{2D contours for selected pairs of WCs at 95\% CL. The grey area is the combination of the four runs of FCC-ee, compared with the black intervals taken from the marginalised $\order{\Lambda^{-2}}$ column of Table 3.4 of Ref~\cite{Celada:2024mcf}.}
    \label{fig:FCC_2D}
\end{figure}

In Figure~\ref{fig:FCC_2D} we show the 2D contours for three pairs of dimension-six WCs whose bounds are closer to the literature ones. The dimension-eight coefficients are kept separate, in order not to mix the $\Lambda^{-n}$ order in the fit, but one could in principle also find four pairs that close the fit. The full corner plots are shown in Appendix~\ref{APP:Numbers}. Because they contribute in the same exact way to the unpolarised cross section, the dim-8 operators have a flat direction: the only way to break such a flat direction is to use beam polarisation, as we will see in the next Section. We stress that the 2D plots are obtained by setting to zero all the other coefficients but are compared with the marginalised bounds of the global fit~\cite{Celada:2024mcf}. This comparison has the sole purpose of a reference range, but it is not a one-to-one comparison.

In Table~\ref{tab:wc_contributions_FCC_SMLO} we show the integrated contribution of each WC for FCC-ee energies. For all dimension-six WCs, we observe a sign flip, as already noticed previously when surpassing the $WW$ threshold. Dimension-eight coefficients grow monotonically with the energy, reaching values up to $10\%$ at the $t\bar t$ threshold.
\begin{table}[htbp]
\centering
\setlength{\aboverulesep}{0pt}
\setlength{\belowrulesep}{0pt}
\renewcommand{\arraystretch}{1.25}
\begin{tabular}{clrrrr}
\toprule
Dim. & WC & $91\;\mathrm{GeV}$ & $160\;\mathrm{GeV}$ & $240\;\mathrm{GeV}$ & $365\;\mathrm{GeV}$ \\
\midrule
\multirow{7}{*}{$6$} & $\bar C_{W}$ & $-3.73 \times 10^{-7}$ & $-1.70 \times 10^{-5}$ & $2.14 \times 10^{-5}$ & $2.42 \times 10^{-4}$ \\
  & $\bar C_{\phi e}[1,1]$ & $-2.80 \times 10^{-6}$ & $-3.26 \times 10^{-6}$ & $9.54 \times 10^{-6}$ & $5.57 \times 10^{-5}$ \\
  & $\bar C_{\phi l}^{(1)}[1,1]$ & $3.48 \times 10^{-6}$ & $4.06 \times 10^{-6}$ & $-1.19 \times 10^{-5}$ & $-6.93 \times 10^{-5}$ \\
  & $\bar C_{\phi l}^{(3)}[1,1]$ & $2.91 \times 10^{-5}$ & $6.58 \times 10^{-4}$ & $-2.59 \times 10^{-4}$ & $-1.22 \times 10^{-3}$ \\
  & $\bar C_{\phi W B}$ & $8.15 \times 10^{-5}$ & $1.89 \times 10^{-3}$ & $-7.00 \times 10^{-4}$ & $-3.49 \times 10^{-3}$ \\
  & $\bar C_{\phi D}$ & $2.48 \times 10^{-5}$ & $5.73 \times 10^{-4}$ & $-2.24 \times 10^{-4}$ & $-1.05 \times 10^{-3}$ \\
\cmidrule{2-6}
\rowcolor{d6red!15}
\cellcolor{white} & Total $(\bar C_i^{(6)}=1)$ & $1.36 \times 10^{-4}$ & $3.10 \times 10^{-3}$ & $-1.16 \times 10^{-3}$ & $-5.53 \times 10^{-3}$ \\
\midrule
\multirow{3}{*}{$8$} & $\bar C_{e^2\gamma^2 D,L}^{(8)}$ & $1.65 \times 10^{-4}$ & $1.58 \times 10^{-3}$ & $8.00 \times 10^{-3}$ & $4.28 \times 10^{-2}$ \\
  & $\bar C_{e^2\gamma^2 D,R}^{(8)}$ & $1.65 \times 10^{-4}$ & $1.58 \times 10^{-3}$ & $8.00 \times 10^{-3}$ & $4.28 \times 10^{-2}$ \\
\cmidrule{2-6}
\rowcolor{d8blue!15}
\cellcolor{white} & Total $(\bar C_i^{(8)}=1)$ & $3.30 \times 10^{-4}$ & $3.16 \times 10^{-3}$ & $1.60 \times 10^{-2}$ & $8.56 \times 10^{-2}$ \\
\midrule
\rowcolor{gray!20}
\cellcolor{white} 6+8 & Total $(\bar C_i^{(D)}=1)$ & $4.65 \times 10^{-4}$ & $6.26 \times 10^{-3}$ & $1.48 \times 10^{-2}$ & $8.01 \times 10^{-2}$ \\
\bottomrule
\end{tabular}
\caption{Relative EFT deviation w.r.t. the SM LO $\bar\delta^{(d,1)}_i$ for the FCC-ee setup, $\Lambda = 1\;\mathrm{TeV}$.}
\label{tab:wc_contributions_FCC_SMLO}
\end{table}
\subsubsection{Luminosity measurements}
In this Section, we want to flip the argument and check at which level, given the present knowledge on WCs bounds, effective operators contaminate the $e^+e^-\to\gamma\gamma$ cross section.

We recall that at lepton colliders luminosity is measured through a reference process, following the relation
\begin{equation}
    L = \int \mathcal{L}\, \dd t = \frac{1}{\epsilon}\frac{N_0}{ \sigma_0^{\mathrm{th}}}\,,
\end{equation}
where $N_0$ is the number of observed events for such a process, $\epsilon$ the experimental acceptance and $\sigma_0^{\mathrm{th}}$ the theoretical cross section. Therefore, in order to keep the relative error on luminosity small, the statistics of such process must be very high to ensure $\delta N_0 \ll 1$ and the process should be known very precisely on the theory side $\delta \sigma_0^{\rm th}\ll 1$. At FCC-ee, the available statistics will be so high to allow precision luminosity measurements, as shown in the last column of Table~\ref{TAB:FCC_scenario}. We can imagine to further split the theoretical error as
\begin{equation}
    \delta \sigma_0^{\mathrm{th}} = \sqrt{(\delta \sigma_0^{\mathrm{SM}})^2 + (\delta \sigma_0^{\mathrm{param}})^2 +(\delta \sigma_0^{\mathrm{BSM}})^2}\,,
\end{equation}
where the first term is the error associated to missing higher-order corrections in the SM, the second is due to the parametric uncertainty of inputs, such as $\alpha,M_W,M_Z,m_t$ and the last is the uncertainty due to unknown degrees of freedom that can contribute to the cross section. The path to reach $\delta\sigma_0^{\mathrm{SM}}<10^{-5}$ at the $Z$-pole is clear, requiring full NNLO QED and NLO EW corrections at least. Steps towards this goal have been made in the literature~\cite{Stotsky:2026tma,Engel:2025fmp,CarloniCalame:2019dom} and more are needed. The parametric uncertainty in this context is mostly due to hadronic effects, namely the hadronic vacuum polarisation (HVP)~\cite{Jegerlehner:2017zsb,Davier:2019can,Keshavarzi:2019abf} and the hadronic light-by-light scattering (HLbL)~\cite{Colangelo:2015ama,Colangelo:2017fiz,Aoyama:2020ynm,Aliberti:2025beg}, both entering at two-loop level.
 However, as it was shown in~\cite{CarloniCalame:2019dom}, the uncertainty due to the HVP appears first at two-loop level and it is under control.

We therefore focus, based on the results of the NLO SMEFT calculation, on the last term $\delta\sigma_0^{\mathrm{BSM}}$. In order to have a gauge of the total EFT deviation, we can sum over all contributions of Table~\ref{tab:wc_contributions_FCC_SMLO}, setting $|\bar C_i|=1$, which shows a contamination at the level of $10^{-4}$ at $\sqrt{s}=M_Z$ and higher for the other energies. This is a naive overestimation of the effect for two reasons: the first is that almost every coefficient has been already constrained to values smaller than one in global fits; moreover, the values obtained from fits come with a correlation matrix, meaning that coefficients should be varied within their CL when computing predictions.
In order to do this, we shall convert our predictions from the $\{\alpha,M_Z,M_W\}$ to the $\{G_\mu,M_Z,M_W\}$ scheme in which global fits are usually done. However, as shown also in the numerical results of~\cite{Brivio_2017,Biekotter:2023xle}, the scheme dependence of marginalised WCs is mild, being at the level of some per-cent. We can therefore estimate in a more precise way the actual level of contamination of effective interactions by generating MC replicas of the prediction varying each WC as a Gaussian centred about the mean of the $95\%$ confidence interval, with standard deviation given by 
\begin{equation}
    \mu_i^{(6)} = \frac{1}{2}\left(\bar C_{i,\mathrm{min}}^{(6)}+\bar C_{i,\mathrm{max}}^{(6)}\right)\, , \qquad 1.96 \Delta_i^{(6)} =  \frac{1}{2}\left(\bar C_{i,\mathrm{max}}^{(6)}-\bar C_{i,\mathrm{min}}^{(6)}\right)\,.
\end{equation}
So that the vector built from dimension-six coefficients is distributed as
\begin{equation}
    \vec{C}^{(6)} \sim \mathcal{N}(\vec \mu^{(6)}, \Sigma^{(6)}) \, , \qquad \Sigma^{(6)}_{ij} = \Delta_i^{(6)} \rho_{ij} \Delta_j^{(6)}\,,
\end{equation}
where the correlation matrix $\rho$ is taken from SMEFiT3.0~\cite{Celada:2024mcf}. We report our results in Table~\ref{TAB:FCC_WCS_prop}, where the correlated intervals are systematically tighter than the uncorrelated ($\rho_{ij}=\delta_{ij})$ ones, owing to cancellations among WCs. 
\begin{table}[h]
\centering
\begin{tabular}{rcc}
\toprule
$\sqrt{s}$ [GeV] & 95\% CL (corr.) & 95\% CL (uncorr.) \\
\midrule
91 & $[-1.5,\; 1.4] \times 10^{-5}$ & $[-5.1,\;4.9] \times 10^{-5}$ \\
160 & $[-3.8,\;3.4] \times 10^{-4}$ & $[-1.2,\;1.1] \times 10^{-3}$ \\
240 & $[-1.1,\;1.3] \times 10^{-4}$ & $[-4.3,\; 4.4] \times 10^{-4}$ \\
365 & $[-6.7,\;7.3] \times 10^{-4}$ & $[-2.1,\;2.2] \times 10^{-3}$ \\
\bottomrule
\end{tabular}
\caption{Relative deviations w.r.t. the SM LO using marginalised bounds from Ref~\cite{Celada:2024mcf} for FCC-ee energies. The first column assumes correlated WCs with the correlation matrix as obtained from the global fit. In the right column WCs are uncorrelated.}
\label{TAB:FCC_WCS_prop}
\end{table}
The correlated results show a possible contamination at the edge with the luminosity precision goal, requiring a strategy to reduce such uncertainty. Moreover, dimension-eight coefficients are not constrained by any measurements, representing an additional contamination at the $10^{-4}$ level and higher, as it can be seen from the second to last row of Table~\ref{tab:wc_contributions_FCC_SMLO}. A possible strategy to reduce the contamination is not to consider the full acceptance $\theta\in [20^\circ,160^\circ]$ which integrates the bulk of EFT cross section which is peaked around $\theta=90^\circ$. One can rather consider a $\theta_{\mathrm{cut}}$ such that the luminosity is measured in the range $[\theta_{\rm min},\theta_{\rm cut}] \cup [180^\circ-\theta_{\mathrm{cut}},180^\circ-\theta_{\mathrm{min}}]$.
\begin{figure}
    \centering
    \includegraphics[width=\linewidth]{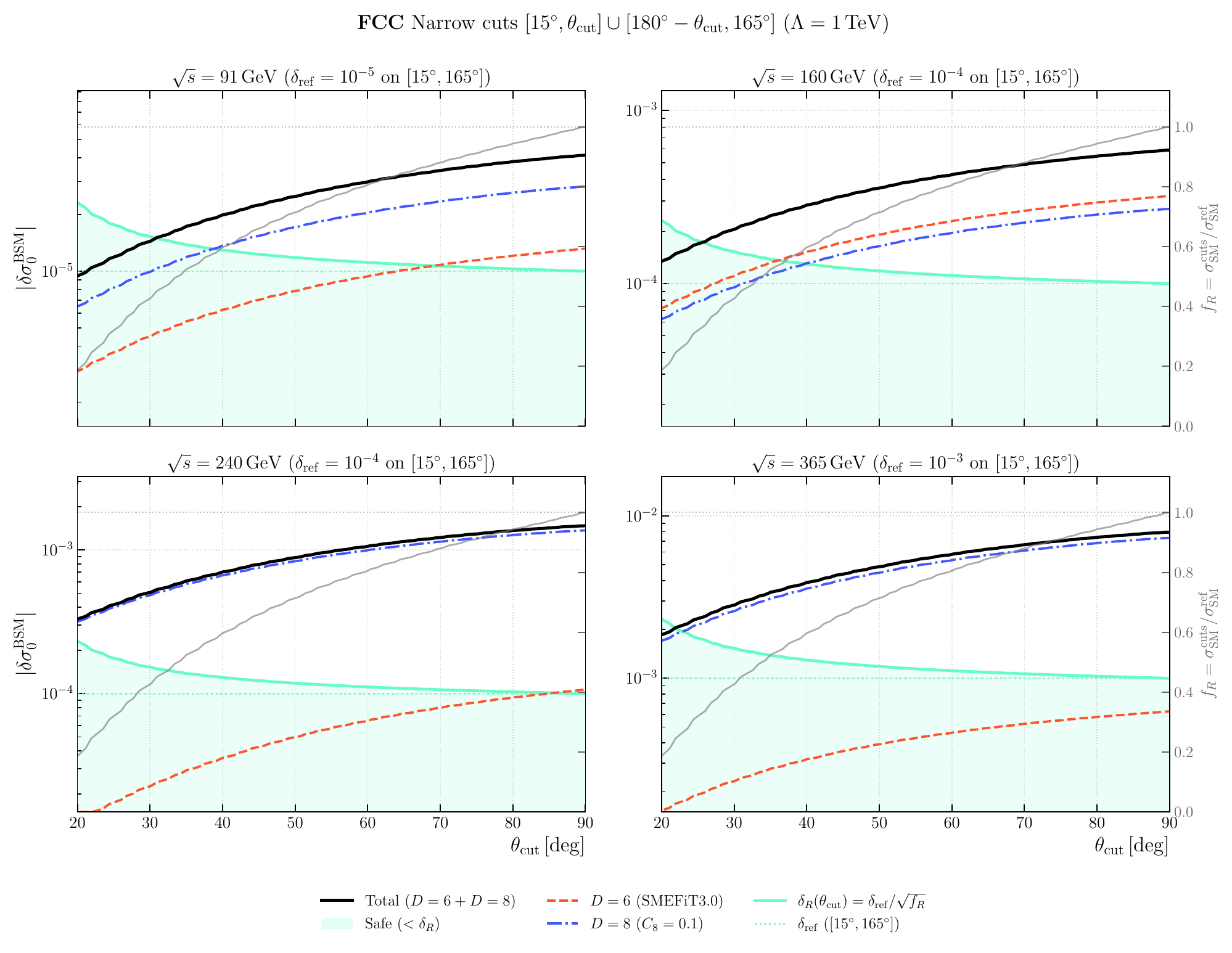}
    \caption{Relative deviation of EFT operators as a function of an angular cut $\theta_{\mathrm{cut}}$, considering the range $[15^\circ,\theta_{\rm cut}] \cup [180^\circ -\theta_{\rm cut},165^\circ].$ The solid green line shows the degradation of the relative error, assuming $\delta_{\rm ref}$ in the full angular range, while the shaded green area shows the \textit{safe} region in which $\delta\sigma_0^{\rm BSM}\leq \delta_{\rm ref}/\sqrt{f_R}$. We use the marginalised bounds from Ref~\cite{Celada:2024mcf} for $d=6$ operators and propagate them with the correlation matrix, while we assume $|\bar C_i^{(8)}|=0.1$. The grey curve shows the fraction of the cross section in the sliced angular range corresponding to $\theta_{\mathrm{cut}}$.}
    \label{fig:lumi_thcut}
\end{figure}
In Figure~\ref{fig:lumi_thcut} we show the EFT contribution by varying the angle $\theta_\mathrm{cut}$. We consider as reference angular range $\theta_{\mathrm{min}}=15^\circ$, as proposed by recent luminosity studies~\cite{blondel_2023_v47k3-arh69,Dam_2025}, which, due to the logarithmic behaviour at the corners of the phasespace, enhances the SM contribution thus reducing the NP effect. We estimate the $d=6$ contribution using the SMEFiT3.0 marginalised bounds with correlation, and we plot the \textit{worst} bound, $i.e.$ the one farther from zero. We assume $|C_i^{(8)}|=0.1$, a reasonable perturbative assumption in absence of experimental bounds. We can see that choosing $\theta_{\rm cut}=30^\circ$ at $\sqrt{s}=91~\rm{GeV}$ renders the EFT contribution, under our assumptions, smaller than the precision degraded in the cut range. At all energies, the $d=6$ contribution can be kept under the precision goal for a proper choice of the angular region considered in luminosity measurements. On the other hand, independent bounds on $d=8$ coefficients are needed in order to keep their effect safely below the precision target.
\subsection{High energy polarised beams}\label{SEC:num_ILC}
\begin{figure}
    \centering
    \includegraphics[width=\linewidth]{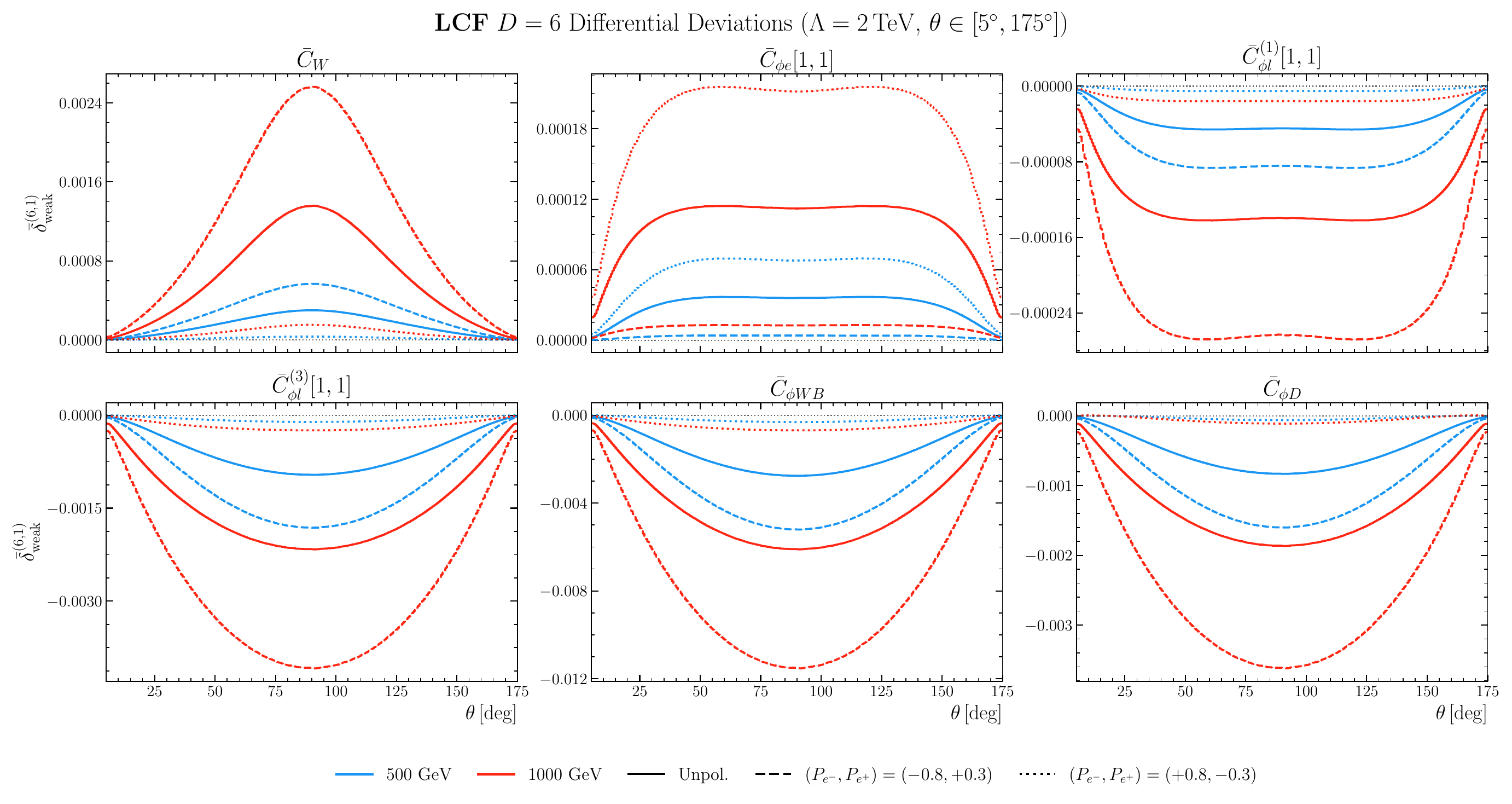}
    \caption{Differential $d=6$ deviations for LCF scenario. The solid line is the unpolarised relative deviation, while the dashed and dotted are the mostly left- and right-handed electron polarisations, respectively.}
    \label{fig:LCF_pol_diff}
\end{figure}

\begin{figure}
    \centering
    \includegraphics[width=\linewidth]{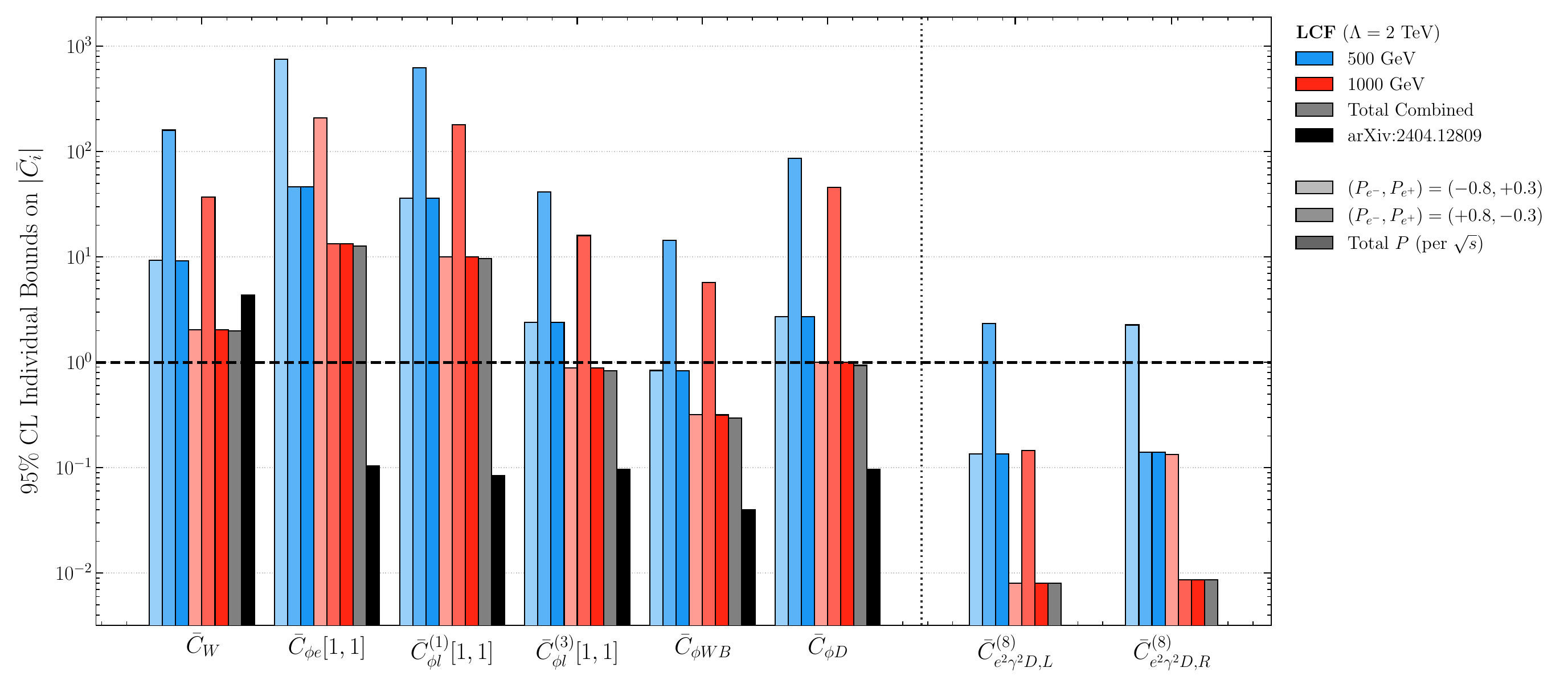}
    \caption{Individual 95\% CL bounds on WCs in the LCF scenario. For each energy, the first lighter bar represents the bound for $P=(-0.8,0.3)$, the second bar is the bound for flipped signs of the polarisation. The full coloured bars are the combinations of both polarisations. The grey bar represents the combination of both energies, compared with the black literature bar rescaled for $\Lambda=2~\rm{TeV}$.}
    \label{fig:LCF_individual}
\end{figure}

\begin{figure}
    \centering
    \includegraphics[width=\linewidth]{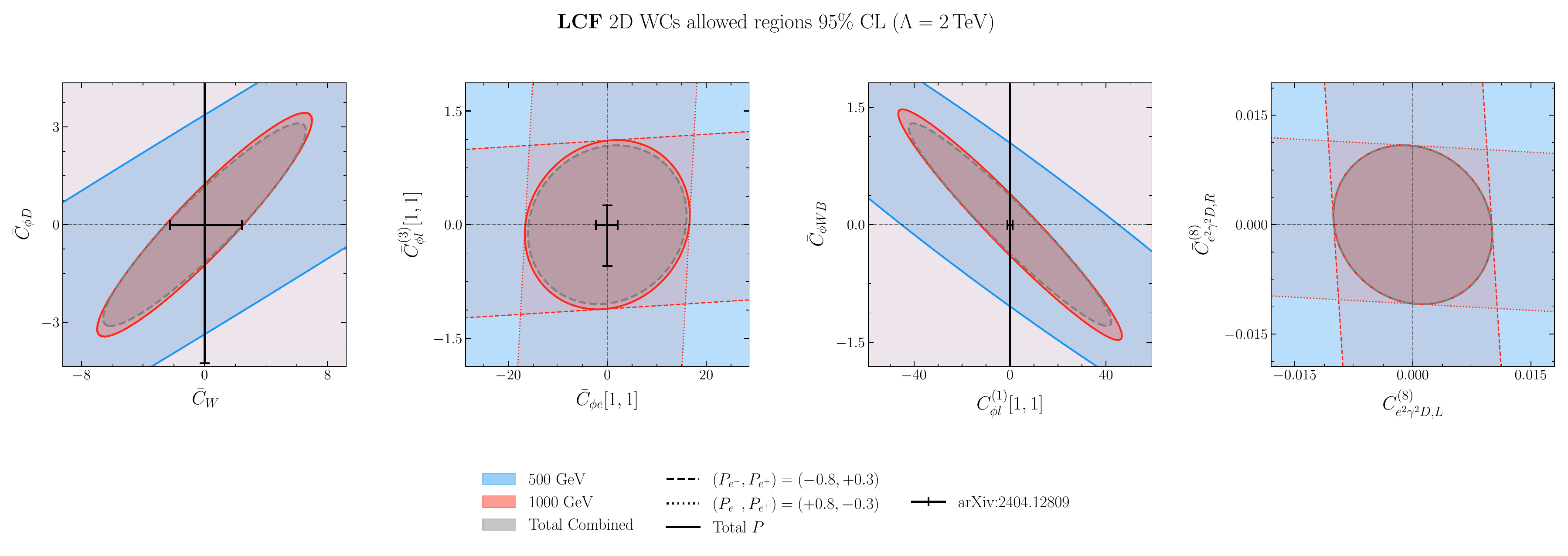}
\caption{Allowed region for two WCs at a time, setting the others to zero. Colours and conventions as in Figure~\ref{fig:LCF_individual}. The literature bounds are marginalised.}
    \label{fig:LCF_2D}
\end{figure}

In an alternative scenario, a future linear collider featuring beam polarisations could be expected to run at higher energies. The Linear Collider Facility (LCF)~\cite{LinearCollider:2025lya} is planned at c.m. energies of $250,550~\rm GeV$, with the hypothesis of reaching up to $1~\rm TeV$. As we already considered the $240~\rm GeV$ scenario at high precision, we will refer as LCF to the scenario in Table~\ref{TAB:LCF_scenario}, where we also consider the electron beam to be polarised at $80\%$, while the positron beam at $30\%$.
\begin{table}[h]
    \centering
    \begin{tabular}{rcccc}
\toprule
    $\sqrt{s}~ [\mathrm{GeV}]$   & $[\theta_{\rm min},\theta_{\rm max}]$ & $E_\gamma^{\rm min}$&$\delta \sigma$ & $P=(|P_{e^-}|,|P_{e^+}|)$ \\
     \midrule
         500 & \multirow{2}{*}{[5,175]} & \multirow{2}{*}{$\frac{\sqrt{s}}{4}$} & \multirow{2}{*}{$10^{-3}$} &\multirow{2}{*}{$(0.8,0.3)$} \\ 
         1000 &  & & \\
         \bottomrule
     \end{tabular}
    \caption{LCF scenario, with the absolute value of longitudinal beam polarisation fractions in the last column.}
    \label{TAB:LCF_scenario}
\end{table}
It is interesting to see what are the polarisation contributing most to $d=6$ operators which is nevertheless trivial for dimension-eight operators. As shown in Figure~\ref{fig:LCF_pol_diff}, for all coefficients but $\bar C_{\phi e}[1,1]$ the left-handed polarisation gives the bigger contribution. This is easily understood due to the chiral nature of weak corrections, while the operator associated to $\bar C_{\phi e}$ is purely right-handed, contributing only to the vector part of the $Z$-boson coupling with electrons. 
In Figure~\ref{fig:LCF_individual} we show the results for individual fits obtained in the LCF scenario, where $\Lambda=2~\rm{TeV}$. We observe that the constraining power is similar to the FCC-ee case. 
We show the 2D allowed regions in Figure~\ref{fig:LCF_2D}, where the $\bar C_{\phi D}$ and $C_{\phi WB}$ coefficients are more constrained than the marginalised bounds of the literature. Moreover, the presence of polarisations allows to simultaneously fit $C_{e^2\gamma^2 D,L}$ and $C_{e^2\gamma^2 D,R}$.
To conclude this Section, we also give the integrated deviations, normalised to the SM LO, in Table~\ref{tab:wc_contributions_LCF_SMLO_th5_175}.
\begin{table}[htbp]
\centering
\setlength{\aboverulesep}{0pt}
\setlength{\belowrulesep}{0pt}
\renewcommand{\arraystretch}{1.25}
\resizebox{\textwidth}{!}{%
\begin{tabular}{clrrrrrr}
\toprule
 &  & \multicolumn{3}{c}{$500\;\mathrm{GeV}$} & \multicolumn{3}{c}{$1000\;\mathrm{GeV}$} \\
\cmidrule(lr){3-5} \cmidrule(lr){6-8}
Dim. & WC & Unpol. & $(-0.8,+0.3)$ & $(+0.8,-0.3)$ & Unpol. & $(-0.8,+0.3)$ & $(+0.8,-0.3)$ \\
\midrule
\multirow{7}{*}{$6$} & $\bar C_{W}$ & $7.05 \times 10^{-5}$ & $1.33 \times 10^{-4}$ & $7.96 \times 10^{-6}$ & $2.92 \times 10^{-4}$ & $5.52 \times 10^{-4}$ & $3.30 \times 10^{-5}$ \\
  & $\bar C_{\phi e}[1,1]$ & $1.93 \times 10^{-5}$ & $2.18 \times 10^{-6}$ & $3.65 \times 10^{-5}$ & $7.24 \times 10^{-5}$ & $8.18 \times 10^{-6}$ & $1.37 \times 10^{-4}$ \\
  & $\bar C_{\phi l}^{(1)}[1,1]$ & $-2.41 \times 10^{-5}$ & $-4.54 \times 10^{-5}$ & $-2.72 \times 10^{-6}$ & $-9.01 \times 10^{-5}$ & $-1.70 \times 10^{-4}$ & $-1.02 \times 10^{-5}$ \\
  & $\bar C_{\phi l}^{(3)}[1,1]$ & $-3.08 \times 10^{-4}$ & $-5.81 \times 10^{-4}$ & $-3.48 \times 10^{-5}$ & $-8.90 \times 10^{-4}$ & $-1.68 \times 10^{-3}$ & $-1.01 \times 10^{-4}$ \\
  & $\bar C_{\phi W B}$ & $-8.76 \times 10^{-4}$ & $-1.65 \times 10^{-3}$ & $-9.90 \times 10^{-5}$ & $-2.48 \times 10^{-3}$ & $-4.68 \times 10^{-3}$ & $-2.80 \times 10^{-4}$ \\
  & $\bar C_{\phi D}$ & $-2.65 \times 10^{-4}$ & $-5.17 \times 10^{-4}$ & $-1.27 \times 10^{-5}$ & $-7.62 \times 10^{-4}$ & $-1.50 \times 10^{-3}$ & $-2.18 \times 10^{-5}$ \\
\cmidrule{2-8}
\rowcolor{d6red!15}
\cellcolor{white} & Total $(\bar C_i^{(6)}=1)$ & $-1.38 \times 10^{-3}$ & $-2.66 \times 10^{-3}$ & $-1.05 \times 10^{-4}$ & $-3.86 \times 10^{-3}$ & $-7.48 \times 10^{-3}$ & $-2.43 \times 10^{-4}$ \\
\midrule
\multirow{3}{*}{$8$} & $\bar C_{e^2\gamma^2 D,L}^{(8)}$ & $4.96 \times 10^{-3}$ & $9.37 \times 10^{-3}$ & $5.61 \times 10^{-4}$ & $7.95 \times 10^{-2}$ & $1.50 \times 10^{-1}$ & $8.99 \times 10^{-3}$ \\
  & $\bar C_{e^2\gamma^2 D,R}^{(8)}$ & $4.96 \times 10^{-3}$ & $5.61 \times 10^{-4}$ & $9.37 \times 10^{-3}$ & $7.96 \times 10^{-2}$ & $9.00 \times 10^{-3}$ & $1.50 \times 10^{-1}$ \\
\cmidrule{2-8}
\rowcolor{d8blue!15}
\cellcolor{white} & Total $(\bar C_i^{(8)}=1)$ & $9.93 \times 10^{-3}$ & $9.93 \times 10^{-3}$ & $9.93 \times 10^{-3}$ & $1.59 \times 10^{-1}$ & $1.59 \times 10^{-1}$ & $1.59 \times 10^{-1}$ \\
\midrule
\rowcolor{gray!20}
\cellcolor{white} 6+8 & Total $(\bar C_i^{(D)}=1)$ & $8.54 \times 10^{-3}$ & $7.26 \times 10^{-3}$ & $9.82 \times 10^{-3}$ & $1.55 \times 10^{-1}$ & $1.52 \times 10^{-1}$ & $1.59 \times 10^{-1}$ \\
\bottomrule
\end{tabular}}
\caption{Relative EFT deviation w.r.t. the SM LO $\bar\delta^{(d,1)}_i$ for the LCF setup ($\theta \in [5^\circ, 175^\circ]$), $\Lambda = 2\;\mathrm{TeV}$.}
\label{tab:wc_contributions_LCF_SMLO_th5_175}
\end{table}
All the results are given both with and without polarisations. For the $d=8$ coefficients, the polarisation factor is cancelled in the ratio between the EFT and LO cross sections, when summed over the left- and right-handed contributions. 

%% file: sections/conclusions.tex
In this work we have performed an analysis of the New Physics contribution to the $e^+e^-\to\gamma\gamma$ process at future colliders. Driven by the very high precision achievable at the FCC-ee, we estimate both the sensitivity of the diphoton production to NP as well as possible BSM contributions using existing bounds on unknown interactions. The answer to these two complementary questions is given in the context of the Standard Model Effective Field Theory. The process is sensitive to dimension-six SMEFT operators at NLO EW and to dimension-eight operators at LO in QED. We therefore performed the first full calculation of NLO EW corrections in the SMEFT to $\gamma\gamma$ final state at electron-positron colliders, as well as the first estimation of the contributions of dimension-eight operators at NLO in QED. We described in detail the calculation, splitting NLO corrections in gauge-invariant subsets and explaining where each operator enters. Then, we also formulated the renormalisation of the first-principle electric charge in the SMEFT, relying on previous results in the literature and checked against explicit calculation. The calculation, implemented in the Monte Carlo generator \textsc{BabaYaga@NLO}, has been used to study the effect of SMEFT operators mainly in the FCC-ee scenario, as well as in a hypothetical linear collider scenario featuring longitudinal beam polarisations. We have shown results for single-parameter fits of Wilson Coefficients comparing them with existing bounds in the literature. Moreover, 2D allowed regions from $\chi^2$ fits have been presented and compared with marginalised bounds. The $e^+e^-\to\gamma\gamma$ process offers a unique constraining power for dimension-eight operators, thanks to the foreseen precision at which it can be measured, while showing a similar sensitivity to dimension-six operators with respect to the literature. However, if used for luminosity measurements, the $d=8$ operators can represent irreducible contamination if not independently constrained by means of other observables, while the effect of the $d=6$ operators can be mitigated by considering two angular slices away from the central region of the detector, where the contribution of NP is higher. 

The implementation of the process in \textsc{BabaYaga@NLO} offers a realistic fully differential tool to perform SMEFT fits. The QED Parton Shower, that we didn't consider in this work, can be directly matched with NLO SMEFT unpolarised calculation. Further developments would require a simultaneous analysis of the Small angle Bhabha scattering and diphoton production at FCC-ee to further investigate which process offers the least NP contamination, or whether a combination of the two can reduce such effects. We leave this exploration to future work.

%% file: sections/appendixFeynman.tex
In this Appendix we briefly list all the dimension-eight operators included in our calculation and the resulting Feynman rules.
The explicit expression of operators of the class $\psi^2X^2D$ entering the $e^+e^-\to 2\gamma,3\gamma$ calculation, from the class 14~\footnote{The others operators contain antisymmetric contractions of the gauge tensors, therefore cannot generate two-photon interactions, as the combination $F_{\mu\rho}F_\nu^\rho$ is symmetric.} of Ref.~\cite{Murphy:2020rsh}, is given by
\begin{equation}
    \begin{aligned}
Q_{l^2W^2D}^{(1)} &= i(\bar{l}_p\gamma^\mu \overleftrightarrow{D}^\nu l_r)W_{\mu\rho}^I W_\nu^{I\rho} \\
    Q_{l^2B^2D} &= i(\bar{l}_p\gamma^\mu \overleftrightarrow{D}^\nu l_r)B_{\mu\rho} B_\nu^\rho \\
   Q_{l^2WBD}^{(2)} &= i(\bar{l}_p\gamma^\mu \tau^I \overleftrightarrow{D}^\nu l_r)(B_{\mu\rho} W_\nu^{I\rho} + B_{\nu\rho} W_\mu^{I\rho}) \\
Q_{l^2WBD}^{(4)} &= i(\bar{l}_p\gamma^\mu \tau^I \overleftrightarrow{D}^\nu l_r)(B_{\mu\rho} 
 \widetilde{W}_\nu^{I\rho} + B_{\nu\rho} \widetilde{W}_\mu^{I\rho})\,,
\end{aligned}
\end{equation}
for the left-handed electron current, while for the right-handed one the set of operators is 
\begin{equation}
    \begin{aligned}
      Q_{e^2W^2D} &= i(\bar{e}_p\gamma^\mu \overleftrightarrow{D}^\nu e_r)W_{\mu\rho}^I W_\nu^{I\rho} \\
    Q_{e^2B^2D} &= i(\bar{e}_p\gamma^\mu \overleftrightarrow{D}^\nu e_r)B_{\mu\rho} B_\nu^\rho \,,
    \end{aligned}
\end{equation}
each with their associated WC. In order to generate only photonic interactions after SSB, we restrict the $W-B$ rotation and covariant derivative to
\begin{equation}
    W_{\mu\nu}\to R_{WA}F_{\mu\nu}, \qquad B_{\mu\nu}\to R_{BA}F_{\mu\nu}, \qquad D^\mu = \partial^\mu + i\bar e \, Q_f\,A^\mu
\end{equation}
where $F_{\mu\nu}=\partial_\mu A_\nu - \partial_\nu A_\mu$ is the electromagnetic tensor and $R_{ij}$ are the matrix elements of the rotation in Eq.~\eqref{EQ:ZArotation}, that reduce to the SM couplings $R_{WA}=s_W$ and $R_{BA}=c_W$ as they are already multiplying $\Lambda^{-4}$. The generated operators are given by
\begin{equation}
\begin{aligned}
     Q_{l^2 \gamma^2 D}^{(8)}&=i    (  \bar {l}\,  \gamma^\mu \overleftrightarrow{D} ^\nu l) F_{\mu\rho}F_\nu^{\rho} \, ,\\
  Q_{e^2 \gamma^2 D}^{(8)}&=i    (  \bar {e}\,  \gamma^\mu \overleftrightarrow{D} ^\nu e) F_{\mu\rho}F_\nu^{\rho} \, ,
\end{aligned}
\end{equation}
to which we associate new WCs, $C_{l^2\gamma^2 D}$ and $C_{e^2\gamma^2 D}$, given by the combinations of Eq.~\eqref{EQ:dim8_combs}. We notice that the operator $Q_{l^2WBD}^{(4)}$ does not contribute, as in the on-shell limit it generates a different operator, suppressed by $m_e/\sqrt{s}$. When we plug in the QED part of the field strength tensor, such operator generates $2e2\gamma$ and $2e3\gamma$ interactions. In the following, we give the Feynman rules for the two vertices, with the momenta flowing as in the diagrams
\begin{align}
    \begin{gathered}
        \begin{tikzpicture}
        \useasboundingbox (-1.3, -2) rectangle (1.3, 0.5);
        \begin{feynman}[baseline=1,small]
          \vertex (e1) at (-1, 0) ;
          \vertex (e2) at (-1,-2);
          \vertex[dim8square] (v1) at (0,-1) {};
          \vertex (g1) at (1, 0) {$\mu$};
          \vertex (g2) at (1,-2) {$\nu$};
          \diagram* {
            (e1) -- [fermion, momentum' = $p_1$] (v1) --[fermion, reversed momentum = $p_2$] (e2),
            (v1) --[photon, momentum = $k_1$] (g1),
            (v1) --[photon, momentum = $k_2$](g2),
          };
        \end{feynman}
        \end{tikzpicture}
    \end{gathered}
    &\quad=
    \begin{aligned}
         -2i C_{e^2\gamma^2 D,\chi}^{(8)}\biggl\{&g^{\mu\nu}\left[(\slashed{k_1}k_2+\slashed{k_2}k_1)\cdot(p_2-p_1) \right]\\
         &-\gamma^\mu \left[(p_1-p_2)^\nu(k_1\cdot k_2) +k_1^\nu k_2\cdot(p_2-p_1 )\right]\\
         &-\gamma^\nu \left[(p_1-p_2)^\mu(k_1\cdot k_2) +k_2^\mu k_1\cdot(p_2-p_1 )\right]\\
         &+ \slashed{k_1}k_2^\mu (p_1-p_2)^\nu+\slashed{k_2}k_1^\nu (p_1-p_2)^\mu\biggr\}P_\chi\,,
    \end{aligned}
\end{align}
\begin{align}
    \begin{gathered}
        \begin{tikzpicture}
        \useasboundingbox  (-1.5, -2) rectangle (1.5, 2);
        \begin{feynman}[baseline=1, small]
          \vertex[dim8square] (v1) at (0, 0) {};
          \vertex (e1) at (144:1.5);
          \vertex (e2) at (216:1.5);
          \vertex (g3) at (72:1.5);
          \vertex (g1) at (0:1.5);
          \vertex (g2) at (288:1.5);
          \diagram* {
            (e1) -- [fermion, momentum' = $p_1$] (v1) -- [fermion, reversed momentum = $p_2$] (e2),
            (v1) -- [photon, momentum = $k_1$] (g3),
            (v1) -- [photon, momentum = $k_2$] (g1),
            (v1) -- [photon, momentum = $k_3$] (g2),
          };
        \end{feynman}
        \end{tikzpicture}
    \end{gathered}
    &\quad=
    \begin{aligned}
        -4i C_{e^2\gamma^2D,\chi}^{(8)}\sqrt{4 \pi \alpha} \Bigg\{
        & \gamma^\mu \Big[ -g^{\nu\rho} (k_1 \cdot k_2 + k_1 \cdot k_3) + k_1^\nu k_2^\rho + k_1^\rho k_3^\nu \Big] \\
        + \;& \gamma^\nu \Big[ -g^{\mu\rho} (k_1 \cdot k_2 + k_2 \cdot k_3) + k_1^\rho k_2^\mu + k_2^\rho k_3^\mu \Big] \\
        + \;& \gamma^\rho \Big[ -g^{\mu\nu} (k_1 \cdot k_3 + k_2 \cdot k_3) + k_1^\nu k_3^\mu + k_2^\mu k_3^\nu \Big] \\
        + \;& \slashed{k}_1 \Big[ g^{\nu\rho}(k_2^\mu + k_3^\mu) - g^{\mu\nu}k_2^\rho - g^{\mu\rho}k_3^\nu \Big] \\
        + \;& \slashed{k}_2 \Big[ g^{\mu\rho}(k_1^\nu + k_3^\nu) - g^{\mu\nu}k_1^\rho - g^{\nu\rho}k_3^\mu \Big] \\
        + \;& \slashed{k}_3 \Big[ g^{\mu\nu}(k_1^\rho + k_2^\rho) - g^{\mu\rho}k_1^\nu - g^{\nu\rho}k_2^\mu \Big]
        \Bigg\} P_\chi\,.
    \end{aligned}
\end{align}
 The above Feynman rules have been obtained by implementing the dimension-eight operators in \textsc{FeynRules}, adding them to the \textsc{SmeftFR} package.

%% file: sections/appendix_Kreimer.tex
Chiral vertices within the SM and EFT involve the presence of $\gamma_5$ matrices within one-loop calculation, therefore asking for choosing a scheme to treat the fifth Dirac matrix in $D=4-2\epsilon_{\rm{UV}}$ dimensions. In this work, we employ the Kreimer scheme~\cite{KREIMER199059,Korner:1991sx,Kreimer:1993bh}, which preserves the anticommutation property while giving up the cyclicity of the trace. The following relations hold 
\begin{equation}
    \{\gamma^\mu,\gamma^\nu\}=2g^{\mu\nu}\,,\qquad \{\gamma^\mu,\gamma_5\}=0 \,,\qquad \gamma_5^2=\mathbbm{1}_4\,, \qquad g^\mu_\mu = D \,,
\end{equation}
while for the traces involving a single $\gamma_5$ we have the following properties
\begin{equation}
\begin{aligned}
        \Tr{\gamma_{\mu_1}\dots \gamma_{\mu_{2n-1}}\gamma_5} =& 0\,,\\
          \Tr{\gamma_{\mu_1}\dots \gamma_{\mu_{2n}}\gamma_5}=& \Tr{\gamma_{\mu_{2n}}\dots \gamma_{\mu_{1}}\gamma_5}\,,\\
          =&4i \sum_{\rm perm }(-1)^{\sigma(\rm perm)}\epsilon_{\mu_{i_{n+1}}\mu_{i_{n+2}}\mu_{j_{n+1}}\mu_{j_{n+2}}} \times \\
          &g_{\mu_{i_1}\mu_{j_2}}\dots g_{\mu_{i_{n+1}}\mu_{j_{n+2}}}\,.
\end{aligned}
\label{EQ:gamma_5_traces}
\end{equation}
In our calculation we will encounter diagrams with up to three $\gamma_5$ inside traces. Even numbers of gammas can be brought back in the form of $\gamma_5$-less traces by anticommutation. On the other hand, a reading point common to all diagrams should be chosen for traces involving three $\gamma_5$, which would mean choosing always the same vertex to start traces with. In order to have an algorithmic way to implement Kreimer's scheme, we average over all possible reading points, $i.e.$ in the case of generic Dirac structures $\Gamma_{I}=\prod_{i=1}^{n_I} \gamma_{\mu_i}$ with $I=1,\dots,4$
\begin{equation}
\begin{aligned}
    \Tr{\Gamma_{1}\,\gamma_5\, \Gamma_{2} \,\gamma_5 \,\Gamma_{3} \,\gamma_5\, \Gamma_{4}} =\frac{1}{3}\Bigl(&\Tr{\gamma_5\, \Gamma_{2} \,\gamma_5 \,\Gamma_{3}\, \gamma_5
\,\Gamma_{4}\,\Gamma_{1}} \\
+&\Tr{\gamma_5\, \Gamma_{3} \,\gamma_5 \,\Gamma_{4}\,\Gamma_{1}\,\gamma_5\,\Gamma_{2} } \\
  +&\Tr{\gamma_5\, \Gamma_{4}\,\Gamma_{1} \,\gamma_5 \,\Gamma_{2}\,\gamma_5\,\Gamma_{3} }  \Bigr)\,,
    \end{aligned}
\end{equation}
where one can use the anticommutation on the r.h.s. and bring the traces to the single-$\gamma_5$ form of Eq.~\eqref{EQ:gamma_5_traces}. In summary, we apply the mean over reading points for traces with $n=3$ $\gamma_5$ matrices, then we apply canonical $D$-dimensional algebraic relations inside the traces and finally evaluate ordered traces in $D=4$ dimensions.

%% file: sections/appendixNumbers.tex
In the following Figures we show all possible 2D allowed regions for the $\chi^2$ fit, for both FCC and LCF setups. 
 
\begin{figure}
    \centering
    \includegraphics[width=\linewidth]{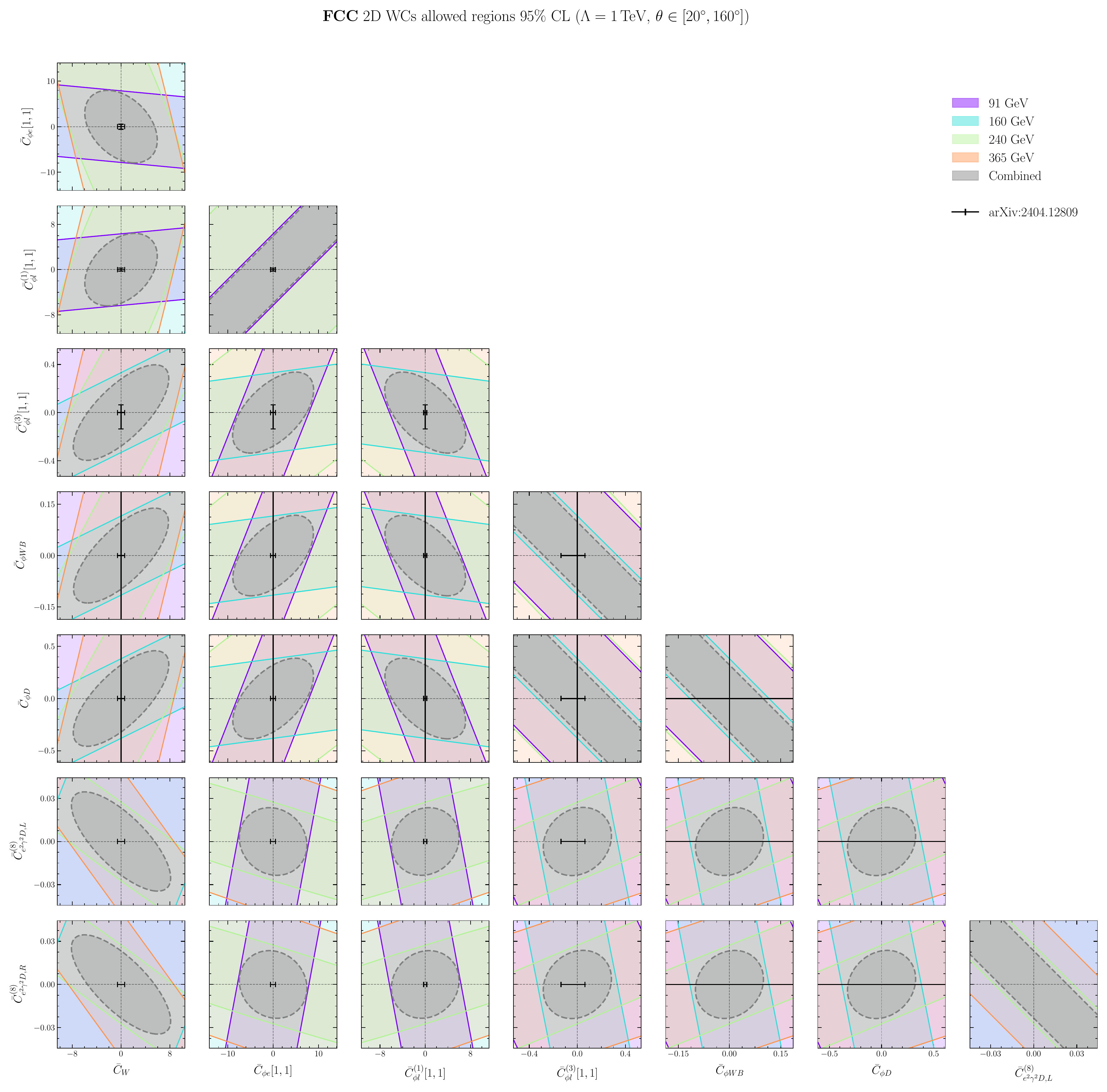}
    \caption{2D allowed regions for pairs of WCs $\bar C_i,\bar C_j)$ listed on the axis, while setting all others to zero $\bar C_k=0, \,\, k\neq i,j$, in the FCC setup. The black bars represent the marginalised bounds of Ref.~\cite{Celada:2024mcf}.}
    \label{fig:FCC_corner}
\end{figure}
\begin{figure}
    \centering
    \includegraphics[width=\linewidth]{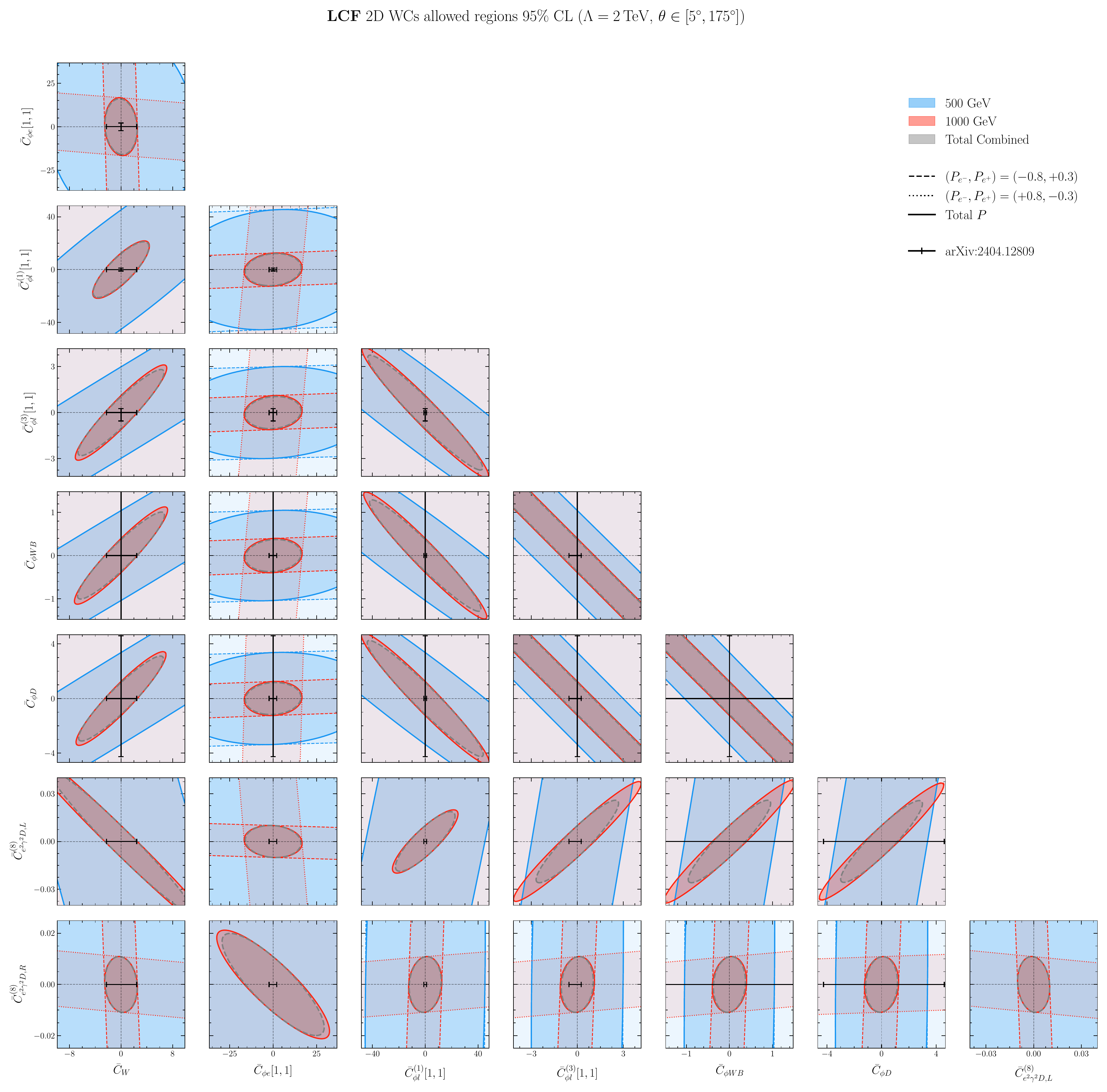}
    \caption{The same as Fig.~\ref{fig:FCC_corner}, for the LCF setup.}
    \label{fig:placeholder}
\end{figure}